\RequirePackage{fix-cm}
\documentclass{svjour3}
\smartqed

\usepackage{graphicx}
\usepackage{physics2,derivative,amsmath,amssymb,cancel,color,mathrsfs}
\usephysicsmodule{ab}
\usepackage{geometry}
\usepackage{hyperref}
\usepackage{cite}
\numberwithin{equation}{section}
\DeclareMathOperator{\order}{\mathcal O}

\DeclareMathOperator{\im}{im}

\definecolor{darkgreen}{RGB}{0,153,0}

\begin{document}

\title{From Imaginary- to Real-time Path Integrals: Classification of Saddles and Intersection Numbers with Tilted Double-well Potential}
\titlerunning{From Imaginary- to Real-time Path Integrals}
\author{Masazumi~Honda, Yutaro~Shoji, and Katarina~Trailovi\'c}
\authorrunning{M. Honda, Y. Shoji, K. Trailovi\'c}
\institute{{\bf M. Honda} \at
         RIKEN Center for Interdisciplinary Theoretical and Mathematical Sciences (iTHEMS), RIKEN, Wako 351-0198, Japan\\
               Graduate School of Science and Engineering, Saitama University, 255 Shimo-Okubo, Sakura-ku, Saitama 338-8570, Japan\\
               \email{\texttt masazumi.honda@riken.jp}
            \and{\bf Y. Shoji} \at
               Centre For Cosmology and Science Popularization (CCSP), SGT University, Gurugram, Delhi-NCR, Haryana 122505, India\\
               Jo\v{z}ef Stefan Institute, Jamova 39, 1000 Ljubljana, Slovenia\\
               \email{\texttt yshoji\_ccsp@sgtuniversity.org}
            \and
            {\bf K. Trailovi\'c} \at
               Jo\v{z}ef Stefan Institute, Jamova 39, 1000 Ljubljana, Slovenia\\
               Faculty of Mathematics and Physics, University of Ljubljana, Jadranska 19, 1000 Ljubljana, Slovenia\\
               \email{\texttt katarina.trailovic@ijs.si}
}
\date{Received: date / Accepted: date}
\maketitle

\begin{abstract}
We study the saddle points of the path integral for the partition function of quantum mechanics with a tilted double-well potential, continued from imaginary to real time. We classify the Euclidean and Lorentzian saddles and determine which of them are related by analytic continuation in complex time. Using an improved multiple-shooting method, we compute the intersection numbers of the most relevant saddles, including bions and bounces, and find that they change across Stokes lines in complex time, so that whether a saddle contributes can change along the analytic continuation. The positions of these Stokes lines are approximately independent of the number of variables and approach fixed directions in complex time at large period, which suggests that the intersection numbers have a well-defined continuum and semiclassical limit. 
\end{abstract}

\clearpage

\tableofcontents

\section{Introduction}
The partition function is a fundamental quantity both in imaginary-time thermal quantum field theory (QFT) and in real-time QFT, and it encodes the properties of the vacuum, in particular its energy and, for a metastable vacuum, its decay rate. The standard method to compute the decay rate of a false vacuum is the imaginary-time formalism, in which the rate is obtained from the bounce solution~\cite{Coleman:1977py,Callan:1977pt}. Once gravity is included~\cite{Coleman:1980aw}, however, this approach suffers from the negative mode problem~\cite{Lavrelashvili:1985vn,Tanaka:1992zw,Lee:2014uza,Koehn:2015hga} and from the conformal factor problem, {\it i.e.}~the unboundedness of the Euclidean gravitational action from below~\cite{Gibbons:1978ac}. To avoid these difficulties, it has been proposed to extract the vacuum-to-vacuum transition rate directly from the real-time partition function~\cite{Turok:2013dfa,Cherman:2014sba,Ai:2019fri,Hertzberg:2019wgx,Mou:2019tck,Mou:2019gyl,Hayashi:2021kro,Nishimura:2023dky,Feldbrugge:2017kzv}.

Since the Boltzmann factor is an evolution operator in imaginary time, the thermal and the real-time partition functions are related by an analytic continuation of the time variable. In the path integral formalism, non-perturbative contributions are captured by expansions around saddle points. For complex time, however, the saddle points are in general complex, and it is a priori unclear which of them contribute to the partition function. For example, the bounce can be analytically continued to complex time, and it has been argued that it continues to contribute until the time becomes real~\cite{Turok:2013dfa,Cherman:2014sba,Tanizaki:2014xba,Bramberger:2016yog,Ai:2019fri,Blum:2023wnb}. If this is the case, the vacuum decay rate could be extracted directly from the real-time formalism. A similar question arises for the complex bion, an exact complex saddle of the Euclidean path integral whose action reproduces the non-perturbative correction to the ground-state energy, including its hidden topological angle~\cite{arXiv:1510.03435}, and whose contribution has been related to a critical point at infinity~\cite{Behtash:2018voa}. In this paper, we study which saddles contribute to the partition function in Euclidean, Lorentzian, and complex time. Since the partition function is a trace, the path integral runs over periodic paths.

The essential tool to determine which complex saddles contribute to a multi-dimensional integral is Picard--Lefschetz theory~\cite{Pham1983,witten2010,10.1098/rspa.1991.0119,10.1098/rspa.1997.0122,Dunne:2015eaa}. It complexifies the integration variables and decomposes the integration contour into a sum of Lefschetz thimbles, each associated with a saddle point. A saddle contributes if and only if its intersection number, {\it i.e.}~the signed number of intersections of its upward-flow manifold with the original contour, is non-zero. Since Picard--Lefschetz theory applies to finite-dimensional integrals, the path integral has to be reduced to finitely many variables. As a first step, we consider systems in which integrating out the fluctuations reduces the problem to quantum mechanics with a single degree of freedom in a tilted double-well potential, and we then discretize time.

Our analysis has two objectives: to track the saddle points as functions of the complexified time, and to determine their intersection numbers. For the first, we give a complete classification\footnote{A classification of real-time solutions in the untilted double well with Dirichlet boundary conditions has been given in~\cite{Tanizaki:2014xba}.} of the periodic solutions in the tilted double well for Euclidean and Lorentzian time, as well as of their analytic continuations in complex time. We label each solution by a pair of integers $(n,m)$, defined by its period in terms of a basis of the period lattice, and show that, for every Euclidean period $\beta$ and every Lorentzian period $T$, the solutions are in bijection with explicit sets of labels.

The second objective, the determination of intersection numbers in many dimensions, has been a long-standing problem. Various methods have been proposed~\cite{Feldbrugge:2019fjs,shanin2025,Weber:2025gdd,Alexandru:2020wrj}, but they are limited to a small number of variables. Recently, some of the authors have proposed a multiple-shooting method~\cite{Shoji:2025riv}, which determines intersection numbers for integrals with up to 7--20 variables, depending on the saddle. We improve this method so that, independently of the saddles, it determines intersection numbers with up to 25 variables, for which the discretized saddles capture more detailed structures of the continuum solutions.
For some saddles, the intersection numbers follow from general arguments: complex saddles do not contribute in Euclidean time~\cite{Dersy:2026jat}, and real non-degenerate saddles contribute in Lorentzian time~\cite{Tanizaki:2014xba}. Our numerical results agree with these predictions, which provides a test of our method. In particular, the complex bion does not contribute to the Euclidean partition function, which we discuss in view of the critical point at infinity in Section~\ref{sec:discussion}. For the remaining saddles, we find that the intersection numbers change across Stokes lines in the complex energy plane, whose positions are approximately independent of the number of variables. For the bounce, we find that its analytic continuation to real time, the real Lorentzian saddle $(-1,-1)$, contributes to the Lorentzian partition function, and, in the symmetric double well, the bounce also contributes to the Euclidean one at large Euclidean period.

The paper is organized as follows. In Section~\ref{sec:setup}, we introduce our setup. In Section~\ref{sec:mainresults}, we summarize our main results: the classification of solutions, their interpretation in terms of bions and bounces, and the intersection numbers. In Section~\ref{sec:periods}, we construct the general solutions and their periods, and in Section~\ref{sec:classification}, we prove the classification in complex, Euclidean, and Lorentzian time. We discuss the physical implications in Section~\ref{sec:discussion} and summarize in Section~\ref{sec:summary}. The improved multiple-shooting method is described in Appendix~\ref{apx:shooting}, the bion contribution in Appendix~\ref{app:bion}, the intersection numbers of real and complex saddles in Appendix~\ref{apx:real-complex}, and further numerical results in Appendix~\ref{apx:intersection}.

\section{Setup}\label{sec:setup}
We consider a tilted double-well potential, which, after a suitable normalization\footnote{
Any quartic potential with two minima can be brought to this form by rescaling and translating $z$, up to an overall multiplicative factor and an additive constant, neither of which affects our analysis.
}, takes the form
\begin{equation}\label{eq:potential}
   V(z)=\frac12z^2\ab(z^2-z+\frac14\ab(1+\frac{\alpha}{8})), \qquad \alpha \in [0,1),
\end{equation}
regarded as a polynomial map $V:\mathbb C\to\mathbb C$.
Restricted to $\mathbb R$, it has two local minima, which are degenerate for $\alpha=0$. The global minimum, which we call the true vacuum, is at $z=0$ with $u=V(0)=0$. We denote the other minimum, the false vacuum, by $z_{\rm fv}=(3+\sqrt{1-\alpha})/{8}$ and the maximum at the top of the potential barrier by $z_{\rm top}=(3-\sqrt{1-\alpha})/{8}$. 
The corresponding potential values are $u_{\rm fv}=V(z_{\rm fv})\geq0$, with equality only for $\alpha=0$, and $u_{\rm top}=V(z_{\rm top})>0$.

We consider the partition function $Z(\beta)=\operatorname{Tr}e^{-\beta H}$ for 
non-zero complex $\beta$ with $\Re\beta \geq 0$, {\it i.e.}\ the trace of the time-evolution operator $e^{-iHt}$ at the complex time $t=-i\beta$. This includes the Euclidean case $\beta\in\mathbb R_+$, where $\beta$ is the inverse temperature, and the Lorentzian case $\beta\in i\mathbb R_+$.\footnote{ 
The Lorentzian partition function is understood as a boundary value obtained by taking $\beta=\epsilon+iT$
with $\epsilon\to0^+$. 
The classical saddle-point equations are well defined for arbitrary non-zero complex $\beta$, and we consider this more general domain when classifying their solutions.}
In the path-integral representation,
\begin{equation}
   Z(\beta)=\int\mathcal Dx\,\exp\ab(i\int_\gamma\ab[\frac12\ab(\odv{x}{t})^2-V(x)]\odif{t}),
\end{equation}
the trace restricts the integration to closed paths, $x(t-i\beta)=x(t)$, where $\gamma$ is the straight contour $\gamma(\xi)=-i\beta\xi$, $\xi\in[0,1]$, from $t=0$ to $t=-i\beta$.

In Picard--Lefschetz theory, the integration cycle is deformed within the complexified configuration space, $x\to z$, and decomposed into thimbles attached to the saddle points, which are in general complex. These saddle points are the solutions of the classical equation of motion
\begin{equation}
   \odv[2]{z}{t}+V'(z)=0\label{eq:eom}
\end{equation}
that are periodic with period $-i\beta$. The constant solutions at the critical points of $V$, {\it i.e.}\ $z\equiv0$, $z\equiv z_{\rm fv}$, and $z\equiv z_{\rm top}$, are periodic for every $\beta$ and correspond to the perturbative saddles.

\section{Main results}\label{sec:mainresults}
In this section, we summarize our main results. In Subsection~\ref{sec:classification-results}, we classify the saddle points of the partition function of the tilted double-well potential for Euclidean and Lorentzian time and describe how they are connected by analytic continuation; the proofs are given in Sections~\ref{sec:periods} and~\ref{sec:classification}. In Subsection~\ref{sec:bion-bounce}, we identify the bion and bounce solutions among them. In Subsection~\ref{sec:intersection-results}, we determine numerically which of these saddles contribute to the partition function by computing their intersection numbers.

\subsection{Classification of solutions}\label{sec:classification-results}
We denote by $\Sigma_{\rm full}$ the set of all non-constant meromorphic solutions $z\in\mathcal M(\mathbb C)$ of Eq.~\eqref{eq:eom}. For $\beta\in\mathbb C\setminus\{0\}$, we define $\Sigma(\beta)$ as the subset of $\Sigma_{\rm full}$ consisting of solutions with period $-i\beta$:
\begin{equation}
   \Sigma(\beta)=\ab\{z\in\mathcal M(\mathbb C)\mid \odv[2]{z}{t}+V'(z)=0,~z\not\equiv\text{const},~z(t-i\beta)=z(t)~\text{for all}~t\in\mathbb C\}.
\end{equation}
Clearly, $\Sigma(-\beta)=\Sigma(\beta)$. As discussed in Section~\ref{sec:periods}, every non-constant solution has at least one finite period. Consequently, every element of $\Sigma_{\rm full}$ belongs to $\Sigma(\beta)$ for infinitely many values of $\beta$, obtained by taking integer multiples of such a period. In particular, this implies $\Sigma_{\rm full}=\bigcup_{\beta\in\mathbb C\setminus\{0\}}\Sigma(\beta)$.

As Eq.~\eqref{eq:eom} is autonomous, for $z\in\Sigma(\beta)$ and $c\in\mathbb C$, the shifted function $z_c(t)=z(t+c)$ also belongs to $\Sigma(\beta)$.\footnote{
Eq.~\eqref{eq:eom} is also invariant under time reversal $t\to-t$. This gives no further identification since the time-reversed solution is again a shift of $z$: every solution is even about a turning point $t_0\in\mathbb C$, where $\dot z(t_0)=0$, so that $z(-t)=z(t+2t_0)$. This holds for all solutions except those with $u=0$ for $\alpha=0$, the kink and the anti-kink, which are exchanged by time reversal (Section~\ref{sec:periods}). 
}
We therefore identify solutions that differ only by a shift of their argument, via the equivalence relation $z\sim z'$ if $z'=z_c$ for some $c\in\mathbb C$, and denote the quotients by
\begin{equation}
   \tilde\Sigma(\beta)=\Sigma(\beta)/\!\sim,\qquad \tilde\Sigma_{\rm full}=\Sigma_{\rm full}/\!\sim.
\end{equation}

Every solution in $\Sigma_{\rm full}$ has a conserved energy $u\in\mathbb C$,
\begin{equation}
   \frac12\ab(\odv{z}{t})^2+V(z)=u,\label{eq:energy_conservation}
\end{equation}
so that all solutions are obtained by solving Eq.~\eqref{eq:energy_conservation} for each $u\in\mathbb C$. In addition, up to shifts, a solution is uniquely determined by $u$, except for $u=0$ at $\alpha=0$, where there are two classes of solutions, the kink and the anti-kink, as detailed in the next section. This means that Eq.~\eqref{eq:energy_conservation} induces a map $\mathcal E:\tilde\Sigma_{\rm full}\to\mathbb C$, which is a bijection for $\alpha>0$, and for $\alpha=0$ except at $u=0$. 
Therefore, the analytic dependence of the solutions on $\beta$ is encoded by the solution locus
\begin{equation}
    \mathcal Z=\ab\{(\beta,u)\in\mathbb C\setminus\{0\}\times\mathbb C\mid \exists [z]\in\tilde\Sigma(\beta)~{\rm with}~u=\mathcal E([z])\}.
\end{equation}
We endow $\mathcal Z \subset (\mathbb{C} \setminus \{0\}) \times \mathbb{C}$ with the subspace topology.
For fixed $\beta$, the slice of $\mathcal Z$ consists of the energies of the solutions in $\tilde\Sigma(\beta)$, and a solution traces a continuous path in $\mathcal Z$ as $\beta$ varies continuously.

For $u\in\mathbb C\setminus\{0,u_{\rm fv},u_{\rm top}\}$, the solution of Eq.~\eqref{eq:energy_conservation} is elliptic, and its periods form the lattice $\omega_1\mathbb Z+\omega_2\mathbb Z$, where $\omega_1$ and $\omega_2$ are two fundamental periods only depending on $u$. They are explicitly defined in Section~\ref{sec:periods} such that they are holomorphic on $D=\mathbb C\setminus[0,\infty)$. Consequently, every point $(\beta,u)\in\mathcal Z$ with $u\in D$ determines a unique pair $(n,m)\in\mathbb Z^2$ satisfying
\begin{equation}\label{eq:label}
    n\,\omega_1(u)+m\,\omega_2(u)=-i\beta.
\end{equation}

Let $\pi_{\mathcal E}:\mathcal Z\to\mathbb C$ denote the natural projection
$\pi_{\mathcal E}(\beta,u)=u$. The restriction
$\pi_{\mathcal E}|_{\pi_{\mathcal E}^{-1}(D)}:\pi_{\mathcal E}^{-1}(D)\to D$
is a covering map. Since $\omega_1$ and $\omega_2$ are single-valued on the simply connected domain $D$ and linearly independent over $\mathbb R$, the connected components of $\pi_{\mathcal E}^{-1}(D)$ can be labeled uniquely by the pairs $(n,m)$ satisfying Eq.~\eqref{eq:label}. Thus, for each pair $(n,m)$, there is a section
$\Gamma^D_{(n,m)}:D\to\mathcal Z$, $u\mapsto\big(i(n\omega_1(u)+m\omega_2(u)),u\big)$. On the branch cuts
$u\in\mathbb R_+\setminus\{u_{\rm fv},u_{\rm top}\}$, these sections are continued from the upper half-plane, except on $(u_{\rm crit},u_{\rm fv})$, where they are continued from the lower half-plane (see Section~\ref{sec:euclidean}). At each branch point $u\in\{0,u_{\rm fv},u_{\rm top}\}$, we take the limit from the upper half-plane and extend the section only if $\beta$ has a finite limit, {\it i.e.}\ for $n=0$ at $u\in\{0,u_{\rm fv}\}$ and for $m=-n$ at $u=u_{\rm top}$. Let $U_{(n,m)}\subset\mathbb C$ denote the resulting domain of definition of the extended section
$\Gamma_{(n,m)}:U_{(n,m)}\to\mathcal Z$. By construction, the solution locus decomposes as
$\mathcal Z=\bigsqcup_{(n,m)}\operatorname{im}\Gamma_{(n,m)}$.

\begin{theorem}[Analytic continuation]\label{thm:analytic_continuation}
   The solution locus $\mathcal Z$ decomposes into countably many non-empty connected components:
   \begin{equation}
       \mathcal Z = \begin{cases}
           \bigsqcup_{d \in \mathbb{N}} \mathcal Z_d&(\alpha>0)\\
           \bigsqcup_{d \in \mathbb{N}} (\mathcal Z_{d,0}\sqcup\mathcal Z_{d,1})&(\alpha=0)
       \end{cases},
   \end{equation}
   where
   \begin{align}
       \mathcal Z_d&=\bigsqcup_{\gcd(n,m)=d}\im\Gamma_{(n,m)},\\
       \mathcal Z_{d,q}&=\bigsqcup_{\substack{\gcd(n,m)=d\\(n-m)/d\equiv q\pmod{2}}}\im\Gamma_{(n,m)}.
   \end{align}
\end{theorem}
The proof is given in Subsection~\ref{sec:complex}.

In particular, solutions in different components $\mathcal Z_d$ are never connected by analytic continuation in $\beta$, whereas any two solutions in the same component can be continued into each other. Since $(n,m)=d\,(n',m')$ with $(n',m')$ primitive, $d$ counts how many times a solution traverses its primitive orbit during one period $-i\beta$.

\begin{theorem}[Classification of Euclidean saddles]\label{thm:classification-euclidean}
   Let $\beta\in\mathbb R_+$ and define two sets of labels
   \begin{align}
       \mathcal M_{\rm bion}&=\{(n,m)\in\mathbb Z^2\mid n<0,~n<2m\leq-n\},\\
       \mathcal M_{\rm bounce}&=\{(n,m)\in\mathbb Z^2\mid n<0,~-n<2m\leq-2n~\text{or}~2n<2m\leq n\}.
   \end{align}
   There exists a constant $T_E^{\rm crit}>0$, depending only on $\alpha$, such that the following statements hold.
   \begin{enumerate}
       \item If $\beta\notin 2T_E^{\rm crit}\mathbb N$, there exists a bijection
       \begin{equation}
           \Phi_\beta^E:\mathcal M_{\rm bion}\cup\mathcal M_{\rm bounce}
           \longrightarrow\tilde\Sigma(\beta).
       \end{equation}
       \item If $\beta=2T_E^{\rm crit}N$ for some $N\in\mathbb N$, there exists a bijection
       \begin{equation}
           \Phi_\beta^E:(\mathcal M_{\rm bion}\cup\mathcal M_{\rm bounce})
           \setminus\{(-2N,-N)\}
           \longrightarrow\tilde\Sigma(\beta).
       \end{equation}
   \end{enumerate}
    In both cases, $u=\mathcal E(\Phi_\beta^E(n,m))$ satisfies
   $(\beta,u)\in\im\Gamma_{(n,m)}$ for every $(n,m)$ in the domain of $\Phi_\beta^E$.
\end{theorem}
The proof is given in Subsection~\ref{sec:euclidean}.

\begin{theorem}[Classification of Lorentzian saddles]\label{thm:classification-lorentzian}
   Let $T\in\mathbb R_+$ and define a set of labels
   \begin{equation}
       \mathcal M_{\rm osc}=\{(n,m)\in\mathbb Z^2\mid m<0,~m\leq n<-m\}.
   \end{equation}
   There exists a bijection
   \begin{equation}
       \Phi_T^L:\mathcal M_{\rm osc}\longrightarrow\tilde\Sigma(iT)
   \end{equation}
   such that $u=\mathcal E(\Phi_T^L(n,m))$ satisfies $(iT,u)\in\im\Gamma_{(n,m)}$ for every $(n,m)\in\mathcal M_{\rm osc}$, except for $\alpha=0$ and $T=4\pi N$, $N\in\mathbb N$, where the label $(0,-N)$ corresponds to two classes of solutions with $u=0$, the kink and the anti-kink.
\end{theorem}
The proof is given in Subsection~\ref{sec:lorentzian}.

Theorems~\ref{thm:classification-euclidean} and~\ref{thm:classification-lorentzian} can also be read for a fixed label instead of a fixed period. For each $(n,m)\in\mathcal M_{\rm bion}\cup\mathcal M_{\rm bounce}$, the projection $(\beta,u)\mapsto\beta$ restricts to a bijection
\begin{equation}
    \im\Gamma_{(n,m)}\cap(\mathbb R_+\times\mathbb C)\longrightarrow\mathbb R_+,
\end{equation}
except for $(n,m)=(-2N,-N)$, $N\in\mathbb N$, where its image is $\mathbb R_+\setminus\{2T_E^{\rm crit}N\}$, {\it i.e.}\ for each $\beta$ the section $\Gamma_{(n,m)}$ contains exactly one Euclidean solution. Hence,
\begin{equation}
    \im\Gamma_{(n,m)}\cap(\mathbb R_+\times\mathbb C)=\{(\beta,\mathcal E^E_{(n,m)}(\beta))\mid \beta\in\mathbb R_+,~(n\neq2m~{\rm or}~\beta\neq-2mT_E^{\rm crit})\}
\end{equation}
defines the energy $\mathcal E^E_{(n,m)}(\beta)$ of the Euclidean solution with label $(n,m)$ as a function of $\beta$. Likewise, for each $(n,m)\in\mathcal M_{\rm osc}$, the projection $(iT,u)\mapsto T$ restricts to a bijection $\im\Gamma_{(n,m)}\cap(i\mathbb R_+\times\mathbb C)\to\mathbb R_+$, which defines the energy $\mathcal E^L_{(n,m)}(T)$ of the Lorentzian solution with label $(n,m)$ in the same way.

\subsection{Bions and bounces}\label{sec:bion-bounce}
The names $\mathcal M_{\rm bion}$ and $\mathcal M_{\rm bounce}$ refer to the behaviour of $\mathcal E^E_{(n,m)}$ in the limit $\beta\to\infty$:
\begin{equation}
    \lim_{\beta\to\infty}\mathcal E^E_{(n,m)}(\beta)=u_*=\begin{cases}0&(n,m)\in\mathcal M_{\rm bion},\\ u_{\rm fv}&(n,m)\in\mathcal M_{\rm bounce},\end{cases}
\end{equation}
the energy of the true or the false vacuum, where $\omega_1$ diverges logarithmically while $\omega_2$ stays finite, so that $|u-u_*|$ is exponentially small in $\beta$ (Lemma~\ref{lem:omega_expansions}). The two periods have a simple meaning in this limit. Since $\odif{t}=\odif{z}/\dot z$ along a solution, each period is the time to run around a closed path in the $z$-plane, and as $u\to u_*$, two of the four roots of $V(z)=u$ merge at the vacuum $z_*=0$ or $z_{\rm fv}$, while the other two stay beyond the barrier. 
The period $\omega_2$ is the time to go from one root near the vacuum to the other and back: it tends to $-2\pi/\sqrt{V''(z_*)}$, the real-time period of small oscillations around the vacuum, whose amplitude vanishes as $u\to u_*$, compared with the distance to the roots beyond the barrier. 
The period $\omega_1$ is the time to go from a root near the vacuum to a root beyond the barrier and back, so its path crosses the barrier twice, and its imaginary part diverges logarithmically, since the solution spends a long Euclidean time near the vacuum. A solution with period $-i\beta=n\omega_1+m\omega_2$ therefore runs $|n|$ times across the barrier and back, while the $m$ small oscillations stay near the vacuum: it consists of $|n|$ tunnelling events, each a bion or a bounce, separated by long stretches near the vacuum. This picture is confirmed by the Euclidean action $S_E$, defined such that the saddle has the weight $e^{-S_E}$. Using $\frac12\dot z^2=u-V$ and $\odif{t}=\odif{z}/\dot z$, we obtain
\begin{equation}
    S_E=-i\int_0^{-i\beta}\ab(\frac12\dot z^2-V)\odif{t}=-i\int_0^{-i\beta}\ab(\dot z^2-u)\odif{t}=u\beta-i\oint\dot z\,\odif{z},
\end{equation}
where the integral runs along the closed path of one period, {\it i.e.}\ $n$ times along the path of $\omega_1$ and $m$ times along that of $\omega_2$, with $\dot z=w_\pm(z)$ on the two sheets of $\mathcal T_u$, where $w_+$ is defined in Section~\ref{sec:periods} and $w_-=-w_+$. Since $w_\pm$ has cuts only between $e_1,e_2$ and between $e_3,e_4$, it is single-valued near $z=\infty$, where $w_\pm=\pm i\big(z^2-\frac z2+\frac{\alpha}{64}+\frac{\alpha}{128z}+\order(z^{-2})\big)$. Hence, unlike $\odif{z}/\dot z$, the form $\dot z\,\odif{z}$ has a pole at $z=\infty$ on each sheet, with residue $\pm i\alpha/128$, so these paths are fixed only up to loops around $z=\infty$, each of which shifts $S_E$ by $\pm i\pi\alpha/64$.
Up to such loops, we take the path of $\omega_2$ around the two roots that merge at the vacuum. As $u\to u_*$, it shrinks to the vacuum, so it does not contribute, and $u\beta\to u_*\beta$, since $|u-u_*|$ is exponentially small in $\beta$. Each of the $|n|$ excursions across the barrier contributes $-2i\int\dot z\,\odif{z}$ from the vacuum to a root beyond the barrier. For $u_*=u_{\rm fv}$, we take this root to be the exit point $z_e\in(0,z_{\rm top})$ with $V(z_e)=u_{\rm fv}$, and the contribution is the bounce action 
\begin{equation}
    S_{\rm bounce}=2\int_{z_e}^{z_{\rm fv}}\sqrt{2(V(z)-u_{\rm fv})}\,\odif{z}.
\end{equation}
For $u_*=0$, the roots beyond the barrier are the complex zeros $e$ and $\bar e$ of $V$, with $e=\frac12(1+i\sqrt{\alpha/8})$, and an excursion through $e$ or $\bar e$ contributes $S_{\rm bion}\pm i\frac{\pi\alpha}{128}$, respectively, with the bion action $S_{\rm bion}$ defined by
\begin{equation}
    S_{\rm bion}+i\frac{\pi\alpha}{128}=2\int_0^{e}\sqrt{2V(z)}\,\odif{z},
\end{equation}
where the square root is positive for small $z>0$. The two contributions are complex conjugates, since $V$ is real, and differ by one loop around $z=\infty$. Altogether,
\begin{equation}
    S_E=u_*\beta+|n|S_*+i\frac{\pi\alpha}{128}\,\ell+o(1),\qquad
    \ell\in\begin{cases}n+2\mathbb Z&(u_*=0),\\ 2\mathbb Z&(u_*=u_{\rm fv}),\end{cases}
\end{equation}
independently of $m$, with $S_*=S_{\rm bion}$ for bions and $S_*=S_{\rm bounce}$ for bounces. For $u_*=0$, $\ell$ is the number of excursions through $e$ minus that through $\bar e$, up to the even shifts, so it has the parity of $n$. For odd $n$, $\Im S_E\neq0$: this is the hidden topological angle of the complex bion~\cite{arXiv:1510.03435}.

In particular, the single bion, the bounce, and the bion--conjugate-bion pair correspond to the labels $(-1,0)$, $(-1,1)$, and $(-2,\pm 1)$, respectively. 
The label $(-1,0)\in\mathcal M_{\rm bion}$ has $|n|=1$ and real negative energy $u\to0^-$, so its solution contains one tunnelling event per period with $S_E\to S_{\rm bion}\pm i\pi\alpha/128$, {\it i.e.}\ it is a single complex bion. The label $(-1,1)\in\mathcal M_{\rm bounce}$ also has $|n|=1$, but its energy is real with $u\to u_{\rm fv}^+$, and its solution is the real periodic orbit in the barrier region around $z_{\rm top}$, which, in this limit, starts near $z_{\rm fv}$, reaches $z_e$, and returns. 
It is therefore the bounce, with $S_E\to u_{\rm fv}\beta+S_{\rm bounce}$ and $\ell=0$. The label $(-2,1)\in\mathcal M_{\rm bion}$ is primitive with $|n|=2$, unlike $(-2,0)$, which is the single bion traversed twice. For $\beta<2T_E^{\rm crit}$, the solutions with labels $(-2,1)$ and $(-2,-1)$ have complex-conjugate energies. 
At $\beta=2T_E^{\rm crit}$, they merge, and for $\beta>2T_E^{\rm crit}$, they become two solutions with real energies in $(0,u_{\rm fv})$, each of which carries both labels. We label the one with $u\to0^+$ by $(-2,1)$ and the one with $u\to u_{\rm fv}$ by $(-2,-1)\in\mathcal M_{\rm bounce}$. The former contains two bion events within a single traversal of its orbit, passing once through $e$ and once through $\bar e$, whose contributions $\pm i\pi\alpha/128$ cancel, so that $S_E\to2S_{\rm bion}$: a complex bion together with its complex conjugate.

In real time, the roles are reversed. For every $(n,m)\in\mathcal M_{\rm osc}$, $\mathcal E^L_{(n,m)}(T)\to u_{\rm top}$ as $T\to\infty$, the energy of the unstable equilibrium $z_{\rm top}$ (see Section~\ref{sec:lorentzian}). Near $u_{\rm top}$, both periods diverge logarithmically, $\omega_{1,2}=|V''(z_{\rm top})|^{-1/2}\big(\ln(u-u_{\rm top})\pm i\pi\big)+\order(1)$ for $u\in\mathbb H$ (Lemma~\ref{lem:omega_expansions}), since the solution spends a long time near $z_{\rm top}$. Hence, using the reflection property in Lemma~\ref{lem:reflection} for $u\in\mathbb H^-$, $T=n\omega_1+m\omega_2\simeq(|n|+|m|)\,|V''(z_{\rm top})|^{-1/2}\ln|u-u_{\rm top}|^{-1}$ for every $(n,m)\in\mathcal M_{\rm osc}$, so that $|u-u_{\rm top}|$ is exponentially small in $T$, and the period of the solution contains $|n|+|m|$ times the logarithmically long time spent near $z_{\rm top}$. For the real solutions, this is the number of passages close to $z_{\rm top}$ per period: $(0,m)$ oscillates $|m|$ times within one well, turning back near $z_{\rm top}$, and $(m,m)$ oscillates $|m|$ times over the barrier, passing $z_{\rm top}$ twice per oscillation. Thus, whereas long Euclidean periods arise from long stretches near the vacua, long real-time periods arise from long stretches near the top of the barrier, and there is no tunnelling interpretation.

\subsection{Intersection numbers}\label{sec:intersection-results}
The classification above determines all saddle points of the path integral, but not which of them contribute to $Z(\beta)$. In Picard--Lefschetz theory, this is decided by the intersection numbers of the integration cycle with the upward flow manifolds of the saddles. Since these are defined for finite-dimensional integrals, we discretize the path integral and compute them numerically for the bion and bounce solutions of Section~\ref{sec:bion-bounce} and their continuations to complex $\beta$.

Let $\beta\in\mathbb C\setminus\{0\}$.
We discretize the contour into $L$ steps of size $\Delta t=-i\beta/L$, with sites $x_k=x(k\Delta t)$, $k=0,\ldots,L-1$, and periodic boundary condition $x_L\equiv x_0$. The discretized action is
\begin{equation}
   S_L(x)=\sum_{k=1}^{L}\ab[\frac12\ab(\frac{x_k-x_{k-1}}{\Delta t})^2-V\ab(\frac{x_k+x_{k-1}}{2})]\Delta t .
\end{equation}
For $\Re\beta>0$, the integrand $e^{iS_L(x)}$ is exponentially suppressed at infinity along the real integration cycle $\mathbb R^L$, whereas for $\Re\beta<0$, it grows exponentially. We therefore restrict our discussion of the partition function to $\Re\beta\geq0$, with the Lorentzian case understood as a boundary value. 
The discretized partition function is
\begin{equation}
   Z^{(L)}(\beta)=\int_{\mathbb R^L}\prod_{k=0}^{L-1}\frac{\odif{x_k}}{\sqrt{2\pi i\Delta t}}\,e^{iS_L(x)}.
\label{eq:discretizedZ}
\end{equation}
After complexification $x\to z\in\mathbb C^L$, Picard--Lefschetz theory decomposes the integration cycle as $\mathbb R^L=\sum_\sigma n_\sigma\mathcal J_\sigma$, where $\sigma$ runs over the saddle points $z_\sigma$ of $S_L$ and $\mathcal J_\sigma$ are the Lefschetz thimbles attached to them, so that
\begin{equation}
   Z^{(L)}(\beta)=\sum_\sigma n_\sigma \int_{\mathcal J_\sigma}\prod_{k=0}^{L-1}\frac{\odif{z_k}}{\sqrt{2\pi i\Delta t}}\,e^{iS_L(z)},\qquad n_\sigma=\langle\mathbb R^L,\mathcal K_\sigma\rangle.
\end{equation}
Here, $\mathcal K_\sigma$ is the upward flow manifold of $z_\sigma$, and $n_\sigma$ is the intersection number of the original cycle $\mathbb R^L$ with it. We orient $\mathcal J_\sigma$ such that its contribution in the Gaussian approximation has a positive real part, and $\mathcal K_\sigma$ such that $\langle\mathcal J_\sigma,\mathcal K_\sigma\rangle=1$.

For large $L$, some of the discretized saddles approximate a continuum solution $z_\sigma\in\Sigma(\beta)$ sampled at the sites, and we assign them the label $\sigma$ of that solution. We measure the distance of such a discretized saddle $z_\sigma^{(L)}$ from the continuum solution $z_\sigma$ by
\begin{equation}
   \mathrm{dev}(z_\sigma;z_\sigma^{(L)})=\inf_{c\in\mathbb C}\ab(\frac{\sum_{k\in K_c}\big|z_{\sigma,k}^{(L)}-z_\sigma\big(c+k\Delta t\big)\big|^2}{\sum_{k\in K_c}\big|z_\sigma\big(c+k\Delta t\big)\big|^2})^{1/2},
   \label{eq:dev} 
\end{equation}
where the infimum is over shifts $c$ of the continuum solution, and $K_c\subset\{0,\ldots,L-1\}$ omits the four sites with the largest deviation $|z_{\sigma,k}^{(L)}-z_\sigma(c+k\Delta t)|$. Near the poles of the continuum solution, $z_\sigma$ develops narrow spikes, about one lattice step wide, at which the discretization error is large even when the discretized saddle follows the correct solution elsewhere. For the labels and lattice sizes considered here, the four omitted sites cover these spike regions, so that $\mathrm{dev}(z_\sigma;z_\sigma^{(L)})$ measures whether the discretized saddle follows the continuum solution along the rest of the orbit.

\begin{conjecture}
   Let $z_\sigma\in\Sigma(\beta)$ be a solution with label $\sigma=(n,m)$, and let $z_\sigma^{(L)}$ be discretized saddles such that, for some $c\in\mathbb C$, the deviation in Eq.~\eqref{eq:dev} evaluated at this fixed shift $c$ tends to $0$ as $L\to\infty$. Then $|n_\sigma^{(L)}|$ has a well-defined limit as $L\to\infty$, which is a function of $\beta$ and of $c$ modulo the period lattice.
\end{conjecture}
\begin{conjecture}
   For each $\beta$, let $z_\sigma^{(L)}$ be as in the previous conjecture. Then the limit of $|n_\sigma^{(L)}|$ as $|\beta|\to\infty$ and $L/|\beta|\to\infty$ is well-defined and depends only on $\arg\beta$ and on $c$ modulo the period lattice.
\end{conjecture}

The first conjecture states that, for a fixed shift of the continuum solution, the intersection numbers of the discretized saddles stabilize as the lattice is refined, so that their limit can serve as a definition of the intersection number of the continuum saddle. The second states that, in the semiclassical regime $|\beta|\to\infty$ and for a fixed shift, this intersection number depends only on the direction $\arg\beta$, {\it i.e.}~whether a given saddle contributes to $Z(\beta)$ is determined by the sector of the complex $\beta$-plane.

\begin{figure}[htbp]
    \centering
    \includegraphics[width=0.48\textwidth]{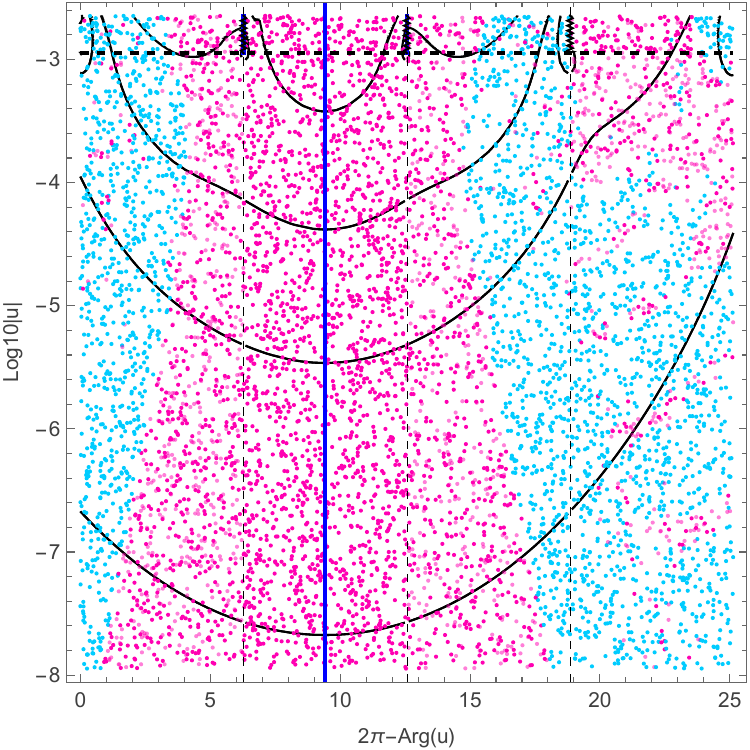}
    \caption{Intersection numbers for $\alpha=0.3$ and $L=20$, starting from the label $(-1,1)$. Each point is a sampled $u$: blue $|n_\sigma|=1$, pink $n_\sigma=0$. On the $k$-th sheet, $2\pi(k-1)<2\pi-\arg u<2\pi k$ (vertical dashed lines), the label in $|u|<u_{\rm fv}$ is $(-1,2-k)$. Horizontal dashed line: $|u|=u_{\rm fv}$. Blue lines: Euclidean loci of the bounce, $(-1,1)$ with $u>u_{\rm fv}$ approached from the first sheet ($2\pi-\arg u=2\pi$), which appears again as $(-1,-1)$ approached from the third sheet ($2\pi-\arg u=4\pi$), and of the bion, $(-1,0)$ with $u<0$ ($2\pi-\arg u=3\pi$). In $u_{\rm fv}<|u|<u_{\rm top}$, the sheets are labelled as in $|u|<u_{\rm fv}$, so that the zigzag lines are branch cuts. Black curves: constant $|\beta|=20,25,30,40$ (from top to bottom).}
    \label{fig:bion-bounce}
\end{figure}

\begin{figure}[htbp]
    \centering
    \includegraphics[width=0.48\textwidth]{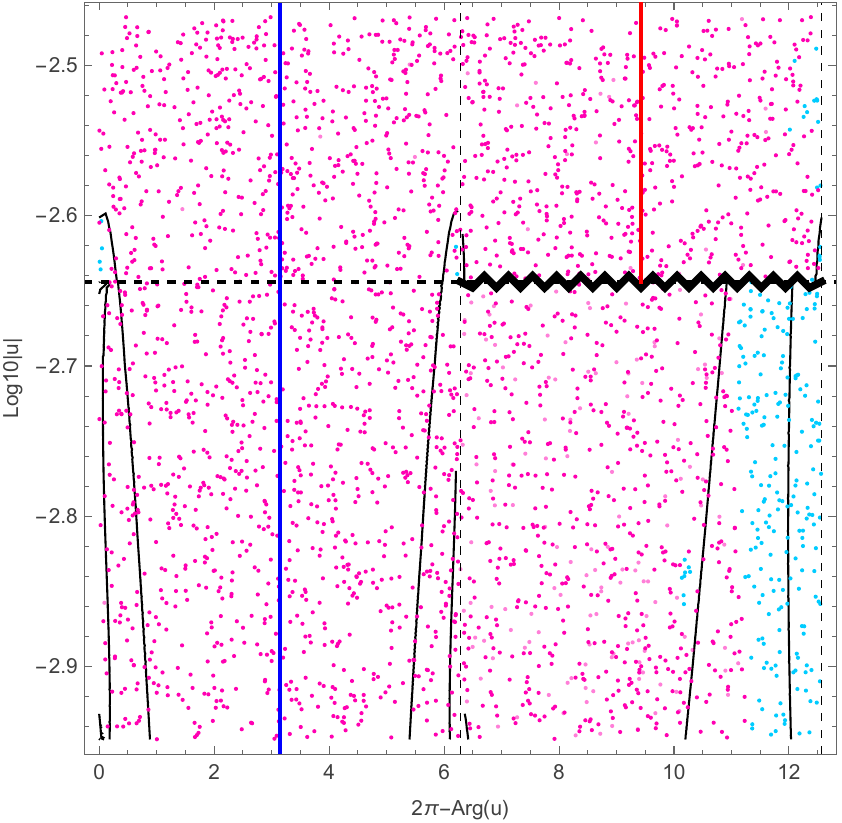}
    \hfill
    \includegraphics[width=0.48\textwidth]{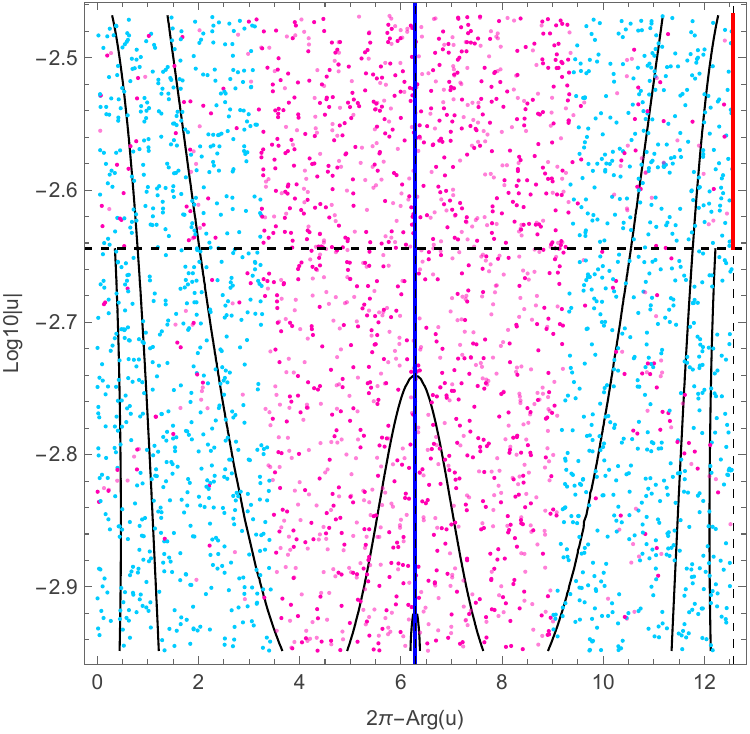}
    \caption{Intersection numbers for $\alpha=0.3$ and $L=20$ in the region $u_{\rm fv}<|u|<1.5\,u_{\rm top}$, starting from the labels $(-1,0)$ (left) and $(-1,1)$ (right) on the first sheet. Each point is a sampled $u$: blue $|n_\sigma|=1$, pink $n_\sigma=0$. Each region follows its own monodromy, so that on the second sheet the labels are $(-1,-2)$ (left) and $(-1,-1)$ (right) for $u_{\rm fv}<|u|<u_{\rm top}$, and $(0,-1)$ (left) and $(-1,-1)$ (right) for $|u|>u_{\rm top}$. Horizontal dashed line: $|u|=u_{\rm top}$; vertical dashed line: boundary between the two sheets. Blue lines: Euclidean loci of the bion ($u<0$, $2\pi-\arg u=\pi$, left) and the bounce ($u>u_{\rm fv}$, $2\pi-\arg u=2\pi$, right). Red lines: Lorentzian loci of $(0,-1)$ on $u<-u_{\rm top}$ ($2\pi-\arg u=3\pi$, left) and of $(-1,-1)$ on $u>u_{\rm top}$ ($2\pi-\arg u=4\pi$, right). Zigzag line (left): branch cut along $|u|=u_{\rm top}$. Black curves: constant $|\beta|=20,25,30$ (from top to bottom).}
    \label{fig:regions23}
\end{figure}

\begin{figure}[htbp]
    \centering
    \includegraphics[width=0.48\textwidth]{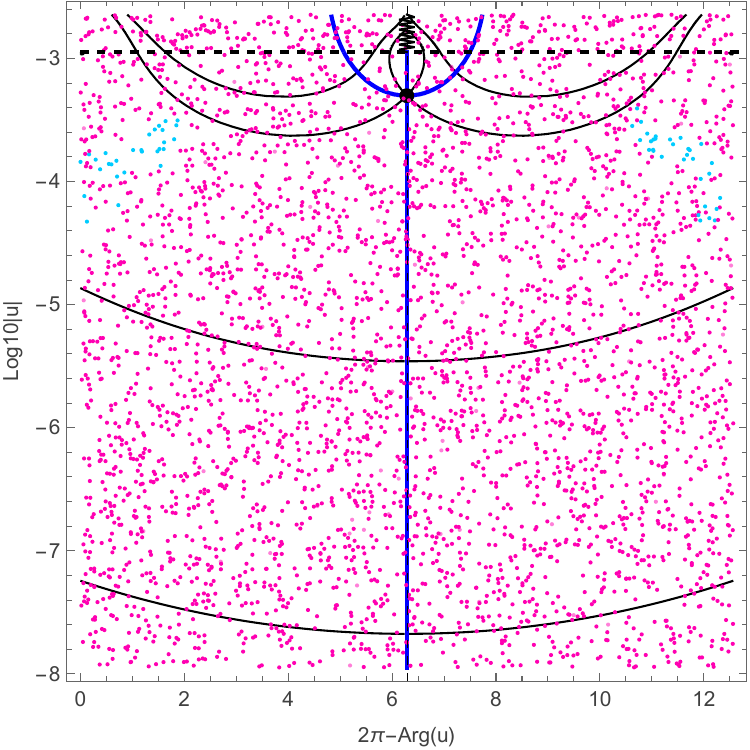}
    \caption{Intersection numbers for $\alpha=0.3$ and $L=20$, with the label $(-2,1)$ on the first sheet and $(-2,-1)$ on the second sheet in $|u|<u_{\rm fv}$. Each point is a sampled $u$: blue $|n_\sigma|=1$, pink $n_\sigma=0$. Vertical dashed line: boundary between the two sheets; horizontal dashed line: $|u|=u_{\rm fv}$. In $u_{\rm fv}<|u|<u_{\rm top}$, the sheets are labelled as in $|u|<u_{\rm fv}$, so that the zigzag lines are branch cuts. Blue lines: Euclidean loci. For $\beta<2T_E^{\rm crit}$, they are the two curves with complex-conjugate energies, of $(-2,1)$ (left) and $(-2,-1)$ (right), which meet at the black dot, where $\beta=2T_E^{\rm crit}$. For $\beta>2T_E^{\rm crit}$, the energies are real and lie on the vertical line $2\pi-\arg u=2\pi$, below and above the dot, up to $|u|=u_{\rm fv}$. Black curves: constant $|\beta|=40$, $2T_E^{\rm crit}\approx43.52$ (through the dot), $60$, $80$ (from top to bottom).}
    \label{fig:bion-conjbion}
\end{figure}

\begin{figure}[htbp]
    \centering
    \includegraphics[width=0.48\textwidth]{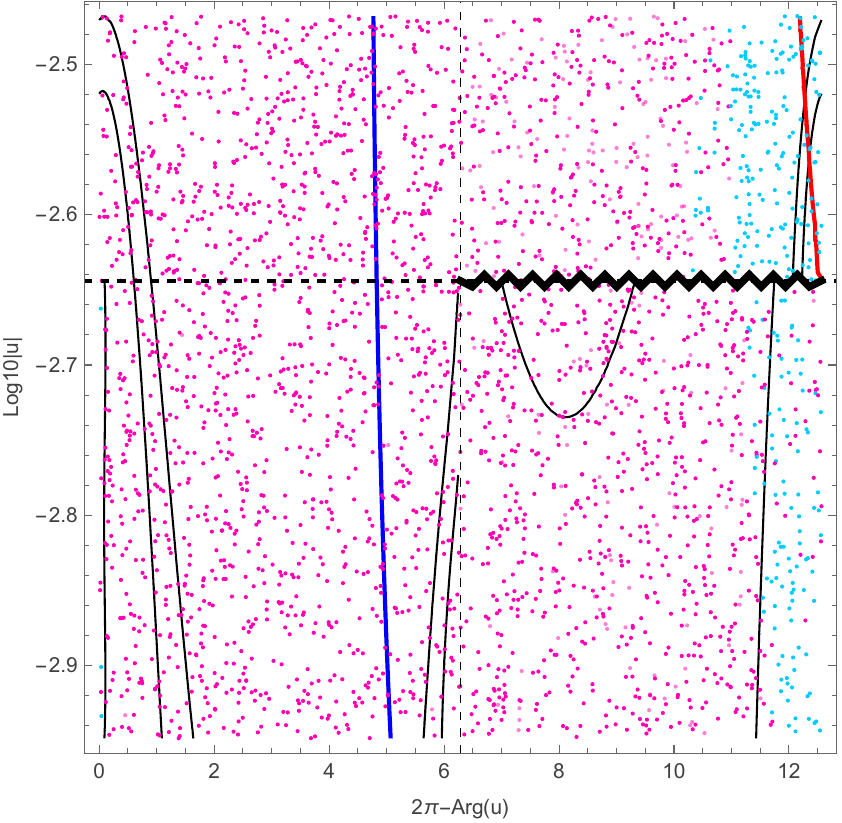}
    \hfill
    \includegraphics[width=0.48\textwidth]{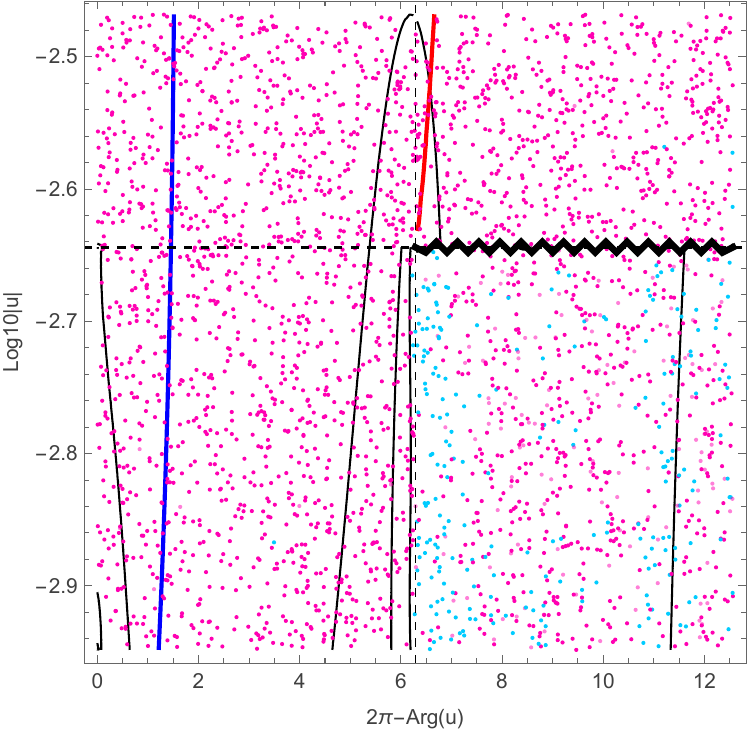}
    \caption{Intersection numbers for $\alpha=0.3$ and $L=20$ in the region $u_{\rm fv}<|u|<1.5\,u_{\rm top}$, starting from the labels $(-2,1)$ (left) and $(-2,-1)$ (right) on the first sheet. Each point is a sampled $u$: blue $|n_\sigma|=1$, pink $n_\sigma=0$. Each region follows its own monodromy, so that on the second sheet the labels are $(-2,-3)$ (left) and $(-2,-5)$ (right) for $u_{\rm fv}<|u|<u_{\rm top}$, and $(-1,-2)$ (left) and $(1,-2)$ (right) for $|u|>u_{\rm top}$. Horizontal dashed line: $|u|=u_{\rm top}$; vertical dashed line: boundary between the two sheets. Blue lines: Euclidean loci of $(-2,1)$ (left) and $(-2,-1)$ (right). Red lines: Lorentzian loci of $(-1,-2)$ (left) and $(1,-2)$ (right). Zigzag line: branch cut along $|u|=u_{\rm top}$. Black curves: constant $|\beta|= 40$, $2T_E^{\rm crit}\approx43.52$, $60$ (from top to bottom).}
    \label{fig:bion-conjbion-regions23}
\end{figure}

We compute the intersection numbers numerically. For a fixed label $(n,m)$, we sample the energy $u$ over the complex plane. By Eq.~\eqref{eq:label}, each $u$ determines $\beta=i\big(n\omega_1(u)+m\omega_2(u)\big)$, for which we find the discretized saddle by Newton's method, starting from the sampled continuum solution, and compute its intersection number with the improved multiple-shooting method of Appendix~\ref{apx:shooting}, based on~\cite{Shoji:2025riv}. We plot the results as functions of $2\pi-\arg u$ and $\log_{10}|u|$, unwinding $\arg u$ over several sheets. Continuing $u$ once clockwise around the origin, {\it i.e.}~increasing $2\pi-\arg u$ by $2\pi$, changes the label by the monodromy, $(n,m)\to(n,m+n)$ for $|u|<u_{\rm fv}$, $(n,m)\to(n,m+2n)$ for $u_{\rm fv}<|u|<u_{\rm top}$, and $(n,m)\to(-m,n)$ for $|u|>u_{\rm top}$.
By Theorem~\ref{thm:analytic_continuation}, all labels in each of Figs.~\ref{fig:bion-bounce}--\ref{fig:bion-conjbion-regions23} belong to the same connected component $\mathcal Z_1$, i.e.\ the corresponding solutions are related by analytic continuation along paths in the complex $\beta$-plane.
We note that some of the sampled energies correspond to $\Re\beta<0$, where the integral in Eq.~\eqref{eq:discretizedZ} diverges along the real integration cycle.
Although we display the numerical results in this region for completeness, they only indicate whether an upward flow line reaching $\mathbb R^L$ was found and do not determine the thimble coefficients of the partition function.

Figure~\ref{fig:bion-bounce} starts from the label $(-1,1)$ on the first sheet, which becomes $(-1,0)$ on the second sheet, where it contains the Euclidean bion. The bion has $n_\sigma=0$ for all $|u|$ shown, so it does not contribute to $Z(\beta)$, in agreement with Appendix~\ref{apx:real-complex}, where complex saddles are shown to have $n_\sigma=0$ for $\beta\in\mathbb R_+$.
On the first and third sheets, the regions with $|n_\sigma|=1$ and $n_\sigma=0$ are separated by Stokes lines, whose positions are approximately the same for $L=15$, $20$, and $25$ (see Appendix~\ref{apx:intersection}), supporting the first conjecture. Moreover, as $|\beta|$ increases along the curves of constant $|\beta|$, the Stokes lines approach fixed values, $\arg\beta\approx-\pi/8$ and $\arg\beta\approx\pi/8$, supporting the second conjecture. On the fourth sheet, $2\pi-\arg u\in[6\pi,8\pi)$, the discretized saddles deviate from the continuum solution by $\mathrm{dev}(z_\sigma;z_\sigma^{(L)})>0.1$, so that the intersection numbers there are less reliable.

Figure~\ref{fig:regions23} shows the region $|u|>u_{\rm fv}$, starting from the labels $(-1,0)$ (left) and $(-1,1)$ (right). In the left panel, the bion $(-1,0)$ has $n_\sigma=0$ along its Euclidean locus, as expected for a complex saddle at $\beta\in\mathbb R_+$ (Appendix~\ref{apx:real-complex}). On the second sheet, it becomes $(0,-1)$ on $u<-u_{\rm top}$, whose Lorentzian locus also has $n_\sigma=0$. This is again expected, since $(0,-1)$ with $u<0$ is a complex saddle with $\Im S_L=0$ (Appendix~\ref{apx:real-complex}).

In the right panel, the bounce $(-1,1)$ is a real saddle with negative modes, and therefore lies on a Stokes line at $\beta\in\mathbb R_+$ (Appendix~\ref{apx:real-complex}). Its Euclidean locus extends from $u_{\rm fv}$, {\it i.e.}\ $\beta\to\infty$, to $u_{\rm top}$, where $\beta\to\beta_c=2\pi/\sqrt{|V''(z_{\rm top})|}$ and the bounce merges with the constant solution $z\equiv z_{\rm top}$. With the present method, we find no upward flow line for any points in the neighbourhood of this locus, so that the Euclidean intersection numbers of the bounce are not resolved for $\alpha=0.3$. Since the bounce contributes at large $\beta$ for $\alpha=0$ (see below), we attribute this to a limitation of the method close to the Euclidean locus of the bounce. On the second sheet, $(-1,1)$ becomes $(-1,-1)$ on $u>u_{\rm top}$, whose Lorentzian locus has $|n_\sigma|=1$, as expected for a real Lorentzian saddle (Appendix~\ref{apx:real-complex}). For $(-1,1)$, the two regions carry the same label $(-1,-1)$ on the second sheet, so that $|u|=u_{\rm top}$ is not a branch cut there.

Thus, for $\alpha=0.3$, the Lorentzian continuation $(-1,-1)$ of the bounce contributes to the Lorentzian path integral, while the Euclidean intersection numbers of the bounce are not resolved by the present method.

Figure~\ref{fig:bion-conjbion} shows the intersection numbers starting from the label $(-2,1)$, which becomes $(-2,-1)$ on the second sheet. Unlike $(-2,0)$, which has $\gcd(n,m)=2$ and is the single bion traversed twice, these labels are primitive: each describes a solution with two tunnelling events within a single traversal of its orbit. The Euclidean solutions with these labels have complex-conjugate energies $u$ and $\bar u$ for $\beta<2T_E^{\rm crit}$, merge at a real energy at $\beta=2T_E^{\rm crit}$, which is the label excluded in Theorem~\ref{thm:classification-euclidean}, and become two solutions with real energies $0<u<u_{\rm fv}$ for $\beta>2T_E^{\rm crit}$ (see Subsection~\ref{sec:euclidean}). For $\alpha=0.3$, we find numerically $T_E^{\rm crit}\approx21.76$. Along the whole Euclidean locus in Fig.~\ref{fig:bion-conjbion}, both for complex and for real energies, we find $n_\sigma=0$. This agrees with Appendix~\ref{apx:real-complex}: for $\beta<2T_E^{\rm crit}$, the solutions have complex energies, and for $\beta>2T_E^{\rm crit}$, their real energies lie in $(0,u_{\rm fv})$, where the real solutions have poles, so that the corresponding saddles are complex as well. Hence, they do not contribute to the Euclidean path integral.

In Fig.~\ref{fig:bion-conjbion-regions23}, the discretized saddles approximate the continuum solutions well, with $\mathrm{dev}(z_\sigma;z_\sigma^{(L)})\lesssim0.1$, except on the second sheet in $u_{\rm fv}<|u|<u_{\rm top}$. There, for $(-2,-3)$ (left), the deviation grows from about $0.1$ near $2\pi-\arg u=2\pi$ to $0.2$--$0.3$ as $2\pi-\arg u\to4\pi$, and for $(-2,-5)$ (right), it is about $0.3$ or larger throughout, so that the intersection numbers in these two regions are not reliable.

Thus, the bion--conjugate-bion solutions $(-2,\pm1)$ do not contribute to the Euclidean path integral, as expected for complex saddles (Appendix~\ref{apx:real-complex}). Their Lorentzian continuations $(-1,-2)$ and $(1,-2)$ are complex conjugates of each other, with energies in $\mathbb H$ and $\mathbb H^-$, respectively. As shown in Appendix~\ref{apx:real-complex}, at least one member of such a pair has $n_\sigma=0$. Here, $(-1,-2)$ contributes to the Lorentzian path integral, whereas $(1,-2)$ does not.

\begin{figure}[htbp]
    \centering
    \includegraphics[width=0.48\textwidth]{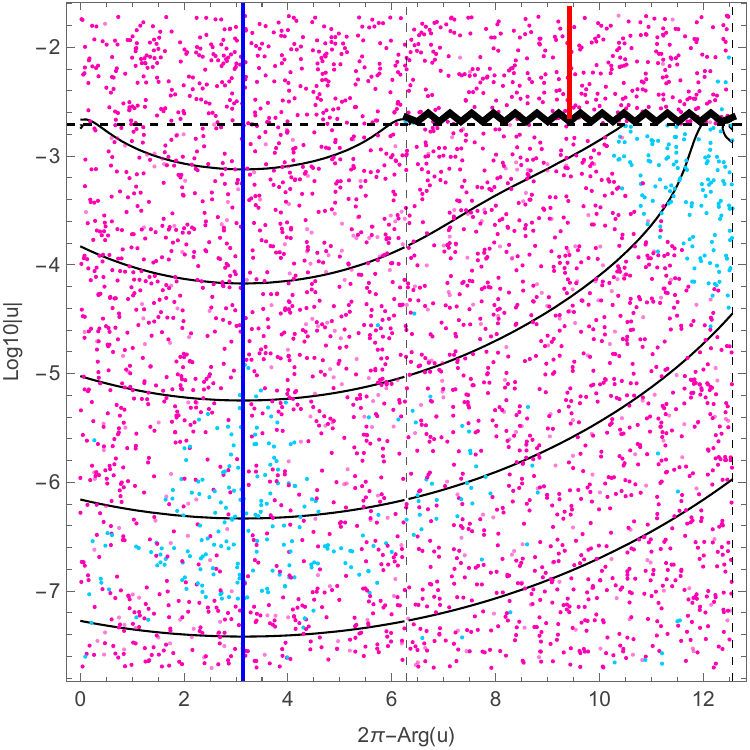}
    \hfill
    \includegraphics[width=0.48\textwidth]{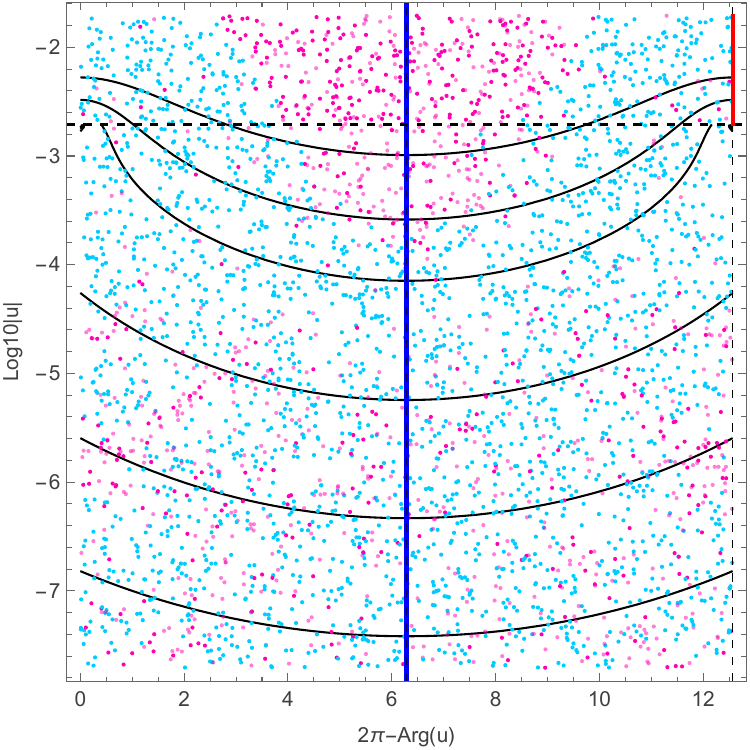}
    \caption{Intersection numbers for $\alpha=0$ and $L=20$ in the region $0<|u|<10\,u_{\rm top}$ (note $u_{\rm fv}=0$), starting from the labels $(-1,0)$ (left) and $(-1,1)$ (right) on the first sheet. Each point is a sampled $u$: blue $|n_\sigma|=1$, pink $n_\sigma=0$. Each region follows its own monodromy, so that on the second sheet the labels are $(-1,-2)$ (left) and $(-1,-1)$ (right) for $|u|<u_{\rm top}$, and $(0,-1)$ (left) and $(-1,-1)$ (right) for $|u|>u_{\rm top}$. Horizontal dashed line: $|u|=u_{\rm top}$; vertical dashed line: boundary between the two sheets. Blue lines: Euclidean loci of the bion ($u<0$, $2\pi-\arg u=\pi$, left) and the bounce ($u>0$, $2\pi-\arg u=2\pi$, right). Red lines: Lorentzian loci of $(0,-1)$ on $u<-u_{\rm top}$ ($2\pi-\arg u=3\pi$, left) and of $(-1,-1)$ on $u>u_{\rm top}$ ($2\pi-\arg u=4\pi$, right). Zigzag line (left): branch cut along $|u|=u_{\rm top}$. Black curves: constant $|\beta|=40,60,80,100,120$ (left) and $20,25,30,40,50,60$ (right), from top to bottom.}
    \label{fig:A0regions23}
\end{figure}

Figure~\ref{fig:A0regions23} shows the same regions for $\alpha=0$, where $u_{\rm fv}=0$. In this case, $(-1,0)$ and $(-1,1)$ lie in different components, $\mathcal Z_{1,1}$ and $\mathcal Z_{1,0}$, respectively (Theorem~\ref{thm:analytic_continuation}), so that the bion and the bounce are no longer connected by analytic continuation. In the left panel, the bion $(-1,0)$ has $n_\sigma=0$ along its Euclidean locus, as expected for a complex saddle at $\beta\in\mathbb R_+$, even though its action is real for $\alpha=0$ (Appendix~\ref{apx:real-complex}). The blue points near this locus on the first sheet, at $|u|\lesssim10^{-5}$, are not reliable, since there $\mathrm{dev}(z_\sigma;z_\sigma^{(L)})\approx0.2$. On the second sheet, it becomes $(0,-1)$ on $u<-u_{\rm top}$, whose Lorentzian locus has $n_\sigma=0$, as for $\alpha=0.3$.

In the right panel, the neighbourhood of the Euclidean locus of the bounce $(-1,1)$ has $|n_\sigma|=1$ for $|u|\lesssim10^{-3.5}$, {\it i.e.}\ $\beta\gtrsim25$, whereas closer to $u_{\rm top}$, for $\beta_c<\beta\lesssim25$ with $\beta_c=8\pi/\sqrt2\approx17.8$, we find no upward flow line for most points. Thus, the bounce contributes to the Euclidean path integral at large $\beta$. For $u>u_{\rm top}$, the Euclidean solution with label $(-1,1)$ is a complex saddle, since its real-valued representative has poles on the real $\beta$-axis and only a complex shift of it has finite action. Accordingly, its neighbourhood has $n_\sigma=0$, as expected (Appendix~\ref{apx:real-complex}). On the second sheet, $(-1,1)$ becomes $(-1,-1)$ on $u>u_{\rm top}$, whose Lorentzian locus has $|n_\sigma|=1$, as expected for a real Lorentzian saddle. Thus, for $\alpha=0$, the bounce contributes to the Euclidean path integral at large $\beta$, and its Lorentzian continuation contributes to the Lorentzian path integral. 

These results are for $L=20$. For $L=15$ and $L=25$, fewer upward flow lines are found, both near the Euclidean locus of the bounce and near the Lorentzian locus of $(-1,-1)$, where $|n_\sigma|=1$ is guaranteed (Appendix~\ref{apx:real-complex}), which shows that the missing intersections are due to the limited convergence of the method (Appendix~\ref{apx:intersection}).

\section{General solutions and periodicities}\label{sec:periods}
With $w=\odif{z}/\odif{t}$, a solution to Eq.~\eqref{eq:energy_conservation} with energy $u$ traces out the curve
\begin{equation}
   \mathcal T_u=\ab\{(z,w)\in\mathbb C^2\mid w^2=P_u(z)\},\qquad P_u(z)=2u-2V(z).
\end{equation}
Let $e_i$, $i=1,\ldots,4$, denote the roots of $P_u$, {\it i.e.}~the solutions of $V(z)=u$, ordered such that $\arg_0(e_i-z_{\rm top})$ is increasing, where $\arg_0(\cdot)\in[0,2\pi)$. For $u\notin\{0,u_{\rm fv},u_{\rm top}\}$, the roots are distinct, and the compactification of $\mathcal T_u$, obtained by adding a point at infinity to each covering Riemann sheet, is a torus.

Let us discuss the map $\mathcal E:\tilde\Sigma_{\rm full}\to\mathbb C$ introduced in the previous section.
A solution with energy $u$ moves on $\mathcal T_u$, and conversely, every point $(z_0,w_0)\in\mathcal T_u$ is the initial datum $z(0)=z_0$, $\dot z(0)=w_0$ of exactly one solution. Hence, if two solutions with energy $u$ share a point in $\mathcal T_u$, they only differ by a shift of $t\in\mathbb C$.
Along a solution, $\odif{t}=\odif{z}/w$, which is a holomorphic one-form on $\mathcal T_u$ without zeros, including at the branch points, where $\odif{z}/w=2\,\odif{w}/P_u'(z)$, and at the points at infinity. Hence, complex time $t$ is a local coordinate on $\mathcal T_u$, and the set of points reached by a solution is open. Since $\mathcal T_u$ is connected, a single non-constant solution reaches every point of $\mathcal T_u$, so that any two non-constant solutions with the same energy differ by a shift of $t$. 
At $u\in\{0,u_{\rm fv},u_{\rm top}\}$, $P_u$ has a double root at a critical point $z_{\rm cr}$ of $V$. The initial datum $(z_{\rm cr},0)$ corresponds to the constant solution $z\equiv z_{\rm cr}$, which is excluded from $\Sigma_{\rm full}$. For $\alpha>0$, the remaining curve is still connected: for $u=0$, for instance, $v=w/z$ satisfies $v^2=-z^2+z-\frac14(1+\frac{\alpha}{8})$, a connected conic, and the same holds for $u=u_{\rm fv}$ and $u=u_{\rm top}$ with $v=w/(z-z_{\rm fv})$ and $v=w/(z-z_{\rm top})$, respectively. This also holds for $u=u_{\rm top}$ at $\alpha=0$, so the same argument applies. For $\alpha=0$ and $u=0$, however, $P_0$ has the two double roots $0$ and $z_{\rm fv}=\frac12$, and $v^2=-(z-\frac12)^2$ splits into the two lines $v=\pm i(z-\frac12)$, so that the non-constant solutions with $u=0$ form two classes, the kink and the anti-kink, which are related by time reversal but not by a shift. These two classes can be understood as the limit $\alpha\to0$ of the two classes at the energies $0$ and $u_{\rm fv}$, which merge in this limit.
Finally, for every $u\in\mathbb C$, choosing $z_0$ with $P_u(z_0)\neq0$ and $w_0^2=P_u(z_0)$, the solution with $z(0)=z_0$ and $\dot z(0)=w_0\neq0$ is non-constant and has energy $u$. Hence, $\mathcal E$ is a bijection for $\alpha>0$, while for $\alpha=0$ it is a bijection except at $u=0$, where $\mathcal E^{-1}(0)$ consists of two classes.

Explicitly, the solutions are given in terms of the Weierstrass elliptic function~\cite{WhittakerWatson}: for any root $e$ of $P_u$,
\begin{equation}
   z(t)=e+\frac{P_u'(e)}{4\ab(\wp(t+c;g_2,g_3)-\frac{1}{24}P_u''(e))},\qquad c\in\mathbb C,
\end{equation}
where the invariants of the quartic $P_u$ are
\begin{equation}
   g_2=-2u+\frac{1}{192}\ab(1+\frac{\alpha}{8})^2,\qquad
   g_3=-\frac{u}{24}\ab(1-\frac{\alpha}{4})+\frac{1}{13824}\ab(1+\frac{\alpha}{8})^3.\label{eq:invariants}
\end{equation}
For $u\notin\{0,u_{\rm fv},u_{\rm top}\}$, $z$ is thus an elliptic function whose period lattice is that of $\wp$. At the critical values, the discriminant $g_2^3-27g_3^2$ vanishes, one period diverges, and $z$ degenerates into a singly periodic function. In both cases, every non-constant solution is periodic.

While $g_2$ and $g_3$ are polynomials in $u$, a basis of the period lattice cannot be chosen holomorphically on all of $\mathbb C\setminus\{0,u_{\rm fv},u_{\rm top}\}$, since it undergoes a monodromy around the critical values. We therefore fix a basis on $D=\mathbb C\setminus[0,\infty)$, recalled from Section~\ref{sec:classification-results}. We place branch cuts in the $z$-plane along the segments joining $e_1$ to $e_2$ and $e_3$ to $e_4$, and specify the positive sheet by
\begin{equation}
   w_+=i(z-e_1)(z-e_3)\sqrt{\frac{z-e_2}{z-e_1}}\sqrt{\frac{z-e_4}{z-e_3}}.
\end{equation}
Let $\gamma_1$ be the cycle that encircles the branch cut joining $e_1$ and $e_2$ clockwise on the positive sheet, and let $\gamma_2$ run from $e_2$ to $e_3$ on the positive sheet and return from $e_3$ to $e_2$ on the negative sheet. The periods are then
\begin{equation}
   \omega_1=\int_{\gamma_1}\frac{\odif{z}}{w}=2\int_{e_1}^{e_2}\frac{\odif{z}}{w_+},\qquad
   \omega_2=\int_{\gamma_2}\frac{\odif{z}}{w}=2\int_{e_2}^{e_3}\frac{\odif{z}}{w_+}.\label{eq:omega_from_gamma}
\end{equation}

\begin{lemma}\label{lem:e_a_holomorphic}
    For $u\in D$, the four roots $e_1,\cdots,e_4$ of $P_u$ are distinct and non-real, and they are holomorphic on $D$.
\end{lemma}

\begin{proof}
    Since $V(z)=\frac12z^2\big((z-\frac12)^2+\frac{\alpha}{32}\big)\geq0$ for $z\in\mathbb R$, a real root $z$ would give $u=V(z)\geq0$. A multiple root would satisfy $V'(z)=0$, {\it i.e.}\ $z\in\{0,z_{\rm fv},z_{\rm top}\}$, and hence $u\in\{0,u_{\rm fv},u_{\rm top}\}$. Thus, for $u\in D$, the roots are distinct and non-real. In particular, none of them lies on the branch cut of $\arg_0(z-z_{\rm top})$.

    Suppose, for contradiction, that two roots $e_i,e_j$ lie on a common ray from $z_{\rm top}$, {\it i.e.}\ $e_i-z_{\rm top}=\rho(e_j-z_{\rm top})$ with $\rho>0$ and $\rho\neq1$. Let $w=e_j-z_{\rm top}\neq0$. Expanding $V$ around $z_{\rm top}$, we obtain
    \begin{equation}
        0=\frac{V(e_i)-V(e_j)}{w^2(1-\rho)}=\frac12(1+\rho)(1+\rho^2)w^2+\frac16V'''(z_{\rm top})(1+\rho+\rho^2)w+\frac12V''(z_{\rm top})(1+\rho).
    \end{equation}
    The coefficients are real, with a positive leading coefficient and a negative constant term, so both solutions of this quadratic equation are real. This contradicts $\Im w\neq0$. Hence, the values $\arg_0(e_i-z_{\rm top})$ are pairwise different on $D$.

By the holomorphic implicit function theorem, the simple roots depend holomorphically on $u$ locally, and their values of $\arg_0(\cdot-z_{\rm top})$ depend continuously on $u$. 
Since these values never coincide, the ordering is locally constant, so that each $e_i$ locally coincides with one holomorphic root. Hence, $e_1,\ldots,e_4$ are holomorphic on $D$.
    \qed
\end{proof}

\begin{lemma}\label{lem:roots_negative_u}
    For $u\in(-\infty,0)$, the roots of $P_u$ satisfy
    \begin{equation}
        e_3=\overline{e_2},\qquad e_4=\overline{e_1},\qquad \Im e_1>0,\quad\Im e_2>0.
    \end{equation}
\end{lemma}
\begin{proof}
        For $u<0$, $P_u$ has real coefficients and no real roots (Lemma~\ref{lem:e_a_holomorphic}), so its roots form two complex-conjugate pairs. Since complex conjugation maps $\arg_0(e-z_{\rm top})$ to $2\pi-\arg_0(e-z_{\rm top})$ and thus reverses the ordering, $e_1,e_2$ lie in the upper half-plane and $e_4=\overline{e_1}$, $e_3=\overline{e_2}$.
    \qed
\end{proof}

Define $a_1$ and $a_2$ via
\begin{equation}
    \frac{a_1}{a_2}=i\sqrt{-\frac{(e_2-e_3)(e_1-e_4)}{(e_4-e_3)(e_1-e_2)}},\qquad a_2=\sqrt{e_4-e_3}\sqrt{e_1-e_2}.
    \label{eq:a_def}
\end{equation}

\begin{lemma}\label{lem:cross_ratio}
    For every $u\in D$, the ratio $a_1^2/a_2^2$ does not belong to $\mathbb R_+$.
\end{lemma}

\begin{proof}
    The ratio $\lambda=\frac{a_1^2}{a_2^2}=\frac{(e_2-e_3)(e_1-e_4)}{(e_4-e_3)(e_1-e_2)}$ is a cross-ratio of the roots of $P_u$, and it is related to the invariants of Eq.~\eqref{eq:invariants} by the classical relation\cite{WhittakerWatson}
    \begin{equation}
        \frac{4(\lambda^2-\lambda+1)^3}{(\lambda+1)^2(\lambda-2)^2(2\lambda-1)^2}=\frac{g_2^3}{27g_3^2}.\label{eq:invariants_relation}
    \end{equation}
    Suppose that $\lambda\in\mathbb R_+$. If $\lambda\in\{\frac12,2\}$, the left-hand side has a pole, so $g_3=0$. Since $g_3$ is a linear function of $u$ with real coefficients and non-vanishing slope, $u$ is real. Otherwise, the left-hand side is real, and since
    \begin{equation}
        \frac{4(\lambda^2-\lambda+1)^3}{(\lambda+1)^2(\lambda-2)^2(2\lambda-1)^2}-1=\frac{27\lambda^2(\lambda-1)^2}{(\lambda+1)^2(\lambda-2)^2(2\lambda-1)^2}\geq0,
    \end{equation}
    we have $g_2^3=27(1+c)g_3^2$ for some $c\geq0$. This is a cubic equation for $u$ with real coefficients, whose discriminant is, up to a positive factor,
    \begin{equation}
        \Delta=(1+c)^2(1-\alpha)^3\ab(1+\frac{\alpha}{8})^6\ab(c\ab(1-\frac{\alpha}{4})^3+\frac{27}{64}\alpha^2)\geq0.
    \end{equation}
    Hence, all its roots are real, and $u$ is real. In both cases, $u\in D\cap\mathbb R=(-\infty,0)$. 
    However, by Lemma~\ref{lem:roots_negative_u}, $e_2-e_3=2i\Im e_2$, $e_1-e_4=2i\Im e_1$ and $(e_4-e_3)(e_1-e_2)=|e_1-e_2|^2$, so that
    \begin{equation}
        \lambda=-\frac{4\Im e_1\Im e_2}{|e_1-e_2|^2}<0
    \end{equation}
    for $u<0$, which contradicts $\lambda\in\mathbb R_+$.
    \qed
\end{proof}

\begin{lemma}\label{lem:zeros_of_a}
    The functions $a_1$ and $a_2$ are holomorphic and have no zeros on $D$.
\end{lemma}
\begin{proof}
    By Lemma~\ref{lem:e_a_holomorphic}, the roots are holomorphic and distinct on $D$, so $a_1^2$ and $a_2^2$ are holomorphic products of non-vanishing differences of roots.
    Suppose, for contradiction, $e_1-e_2\in\mathbb R_-$. 
    To realize $\arg_0(e_1-z_{\rm top})<\arg_0(e_2-z_{\rm top})$, we need $\Im e_1<0$. 
    This results in all roots having negative imaginary parts, which contradicts Vieta's relation $\sum_i e_i=1$. 
    Similarly, $e_4-e_3\in\mathbb R_-$  results in all roots having positive imaginary parts and contradicts. Therefore, $\sqrt{e_4-e_3}$ and $\sqrt{e_1-e_2}$ are holomorphic on $D$. From Lemma \ref{lem:cross_ratio}, $\sqrt{-\frac{(e_2-e_3)(e_1-e_4)}{(e_4-e_3)(e_1-e_2)}}$ is holomorphic on $D$.
    \qed
\end{proof}

\begin{lemma}\label{lem:explicit_omega}
    The periods $\omega_1$ and $\omega_2$ are holomorphic on $D$ and given by
    \begin{equation}
        \omega_1=-\frac{4}{a_1}K\ab(\frac{a_2^2}{a_1^2}),\qquad
        \omega_2=-\frac{4}{a_2}K\ab(\frac{a_1^2}{a_2^2}),
    \end{equation}
    where $K(m)=\int_0^1\odif{y}/\sqrt{(1-y^2)(1-my^2)}$ is the complete elliptic integral of the first kind, with the principal branch for $m\in\mathbb C\setminus[1,\infty)$.
\end{lemma}
\begin{proof}
    Let $u_0\in D$. By Lemma~\ref{lem:e_a_holomorphic}, the roots are distinct and depend holomorphically on $u$, so for $u$ in a small neighbourhood of $u_0$, the cycles $\gamma_1$ and $\gamma_2$ can be kept fixed at a finite distance from the roots. The integrands are then holomorphic in $u$, and so are $\omega_1$ and $\omega_2$.

    To express $\omega_1$ in terms of $K$, we map the roots to the branch points $y=\pm1,\pm1/k$ of $(1-y^2)(1-k^2y^2)$. The M\"obius transformation
    \begin{equation}
        x=\frac{(z-e_4)(e_2-e_3)}{(z-e_3)(e_2-e_4)}
    \end{equation}
    maps $(e_4,e_2,e_1,e_3)$ to $(0,1,1/\lambda_1,\infty)$, where
    \begin{equation}
        \lambda_1=\frac{a_1^2-a_2^2}{a_1^2}\notin\{0,1,\infty\}
    \end{equation}
    by Lemma~\ref{lem:zeros_of_a}. The M\"obius transformation
    \begin{equation}
        x=\frac{(k_1y-1)(k_1+1)}{(k_1y+1)(k_1-1)}
    \end{equation}
    maps $(1/k_1,1,-1,-1/k_1)$ to $(0,1,(k_1+1)^2/(k_1-1)^2,\infty)$, so the two agree if $\big((k_1-1)/(k_1+1)\big)^2=\lambda_1$. We choose
    \begin{equation}
        k_1=\frac{1-\sqrt{\lambda_1}}{1+\sqrt{\lambda_1}},
    \end{equation}
    with the principal square root. Since $\lambda_1=1-1/\lambda$ with $\lambda=a_1^2/a_2^2\notin\mathbb R_+$ by Lemma~\ref{lem:cross_ratio}, we have $\lambda_1\notin(-\infty,0]$, so that $\sqrt{\lambda_1}$ is holomorphic on $D$ with $\Re\sqrt{\lambda_1}>0$. Hence, $k_1$ is holomorphic on $D$ and $|k_1|<1$.

    The composition of the two transformations maps $(e_4,e_2,e_1,e_3)$ to $(1/k_1,1,-1,-1/k_1)$, and
    \begin{equation}
        P_u(z)=\frac{a_1^2}{(k_1+1)^2}(1-y^2)(1-k_1^2y^2)\ab(\odv{y}{z})^{-2}.
    \end{equation}
    Thus,
    \begin{equation}
        \frac{\odif{z}}{w_+}=\sigma\,\frac{k_1+1}{a_1}\frac{\odif{y}}{\sqrt{(1-y^2)(1-k_1^2y^2)}},
    \end{equation}
    where the sign $\sigma\in\{\pm1\}$ is constant on $D$ by continuity. Evaluating at a point $u<0$ gives $\sigma=-1$,\footnote{We have also confirmed the resulting expressions for $\omega_1$ and $\omega_2$ by numerically integrating $\odif{z}/w_+$ along $\gamma_1$ and $\gamma_2$ at several points of $D$.} and since $\gamma_1$ is mapped to a cycle encircling $[-1,1]$, we obtain
    \begin{equation}
        \omega_1=-4\,\frac{k_1+1}{a_1}K(k_1^2).
    \end{equation}
    By the Landen transformation, $(1+k)K(k^2)=K\big(4k/(1+k)^2\big)$ for $|k|<1$, where $4k_1/(1+k_1)^2=a_2^2/a_1^2\notin[1,\infty)$ by Lemma~\ref{lem:cross_ratio}.

   This gives the stated expression for $\omega_1$, which is holomorphic on $D$ by Lemmas~\ref{lem:cross_ratio} and~\ref{lem:zeros_of_a}.

    For $\omega_2$, the M\"obius transformation
    \begin{equation}
        x=\frac{(z-e_1)(e_3-e_4)}{(z-e_4)(e_3-e_1)}
    \end{equation}
    maps $(e_1,e_3,e_2,e_4)$ to $(0,1,1/\lambda_2,\infty)$ with $\lambda_2=(a_2^2-a_1^2)/a_2^2=1-\lambda$, and the same computation with $a_1$ and $a_2$ interchanged gives the stated expression for $\omega_2$, whose argument $a_1^2/a_2^2=\lambda$ lies outside $[1,\infty)$ by Lemma~\ref{lem:cross_ratio}.
    \qed
\end{proof}

\begin{lemma}\label{lem:omega_negative_u}
     For $u\in D\cap\mathbb R$, we have $i\omega_1(u)\in\mathbb R_{-}$ and $\omega_2(u)\in\mathbb R_{-}$.
\end{lemma}
\begin{proof}
        For $u<0$, Lemma~\ref{lem:roots_negative_u} gives $e_4-e_3=\overline{e_1-e_2}$, so that $a_2=|e_1-e_2|\in\mathbb R_+$, and $a_1^2/a_2^2<0$ as in the proof of Lemma~\ref{lem:cross_ratio}, so that $-ia_1=a_2\sqrt{-a_1^2/a_2^2}\in\mathbb R_+$. The statement then follows from Lemma~\ref{lem:explicit_omega}, since $K$ is real and positive on $(-\infty,1)$.
    \qed
\end{proof}

\begin{lemma}\label{lem:reflection}
    For $u\in D$, we have $\omega_1(\bar u)=-\overline{\omega_1(u)}$ and $\omega_2(\bar u)=\overline{\omega_2(u)}$.
\end{lemma}
\begin{proof}
    By Lemmas~\ref{lem:explicit_omega} and~\ref{lem:omega_negative_u}, $i\omega_1$ and $\omega_2$ are holomorphic on $D$ and real on $D\cap\mathbb R=(-\infty,0)$. Since $D$ is a domain symmetric under complex conjugation, the Schwarz reflection principle yields the stated identities.
    \qed
\end{proof}

\begin{lemma}\label{lem:omega_expansions}
    Let $\alpha\in[0,1)$ and $u\in\mathbb H$. For a critical point $z_{\rm cr}\in\{0,z_{\rm fv},z_{\rm top}\}$ of $V$, write $u_{\rm cr}=V(z_{\rm cr})$ and
    \begin{equation}
        \Delta_{\rm cr}=\frac{V'''(z_{\rm cr})^2}{9}-4V''(z_{\rm cr}),
    \end{equation}
    so that $\Delta_0=-\alpha/8\leq0$, $\Delta_{\rm fv}=(1-\sqrt{1-\alpha})/4\geq0$, and $\Delta_{\rm top}=(1+\sqrt{1-\alpha})/4>0$. The periods have the following asymptotic expansions.
    \begin{enumerate}
        \item For $\alpha\in(0,1)$ and $z_{\rm cr}\in\{0,z_{\rm fv}\}$, as $u\to u_{\rm cr}$,
        \begin{align}
            \omega_1(u)&=-\frac{1}{\sqrt{V''(z_{\rm cr})}}\ab(k_{\rm cr} \pi-i\ln\frac{32V''(z_{\rm cr})^3}{|\Delta_{\rm cr}|}+i\ln(u-u_{\rm cr}))+\order(|u-u_{\rm cr}|\ln|u-u_{\rm cr}|),\\
            \omega_2(u)&=-\frac{2\pi}{\sqrt{V''(z_{\rm cr})}}+\order(|u-u_{\rm cr}|),
        \end{align}
         where $k_0=1$ and $k_{\rm fv}=2$.
        \item As $u\to u_{\rm top}$,
        \begin{align}
            \omega_{1}(u)&=\frac{1}{\sqrt{|V''(z_{\rm top})|}}\ab( i\pi-\ln\frac{32|V''(z_{\rm top})|^3}{\Delta_{\rm top}}+\ln(u-u_{\rm top}))+\order(|u-u_{\rm top}|\ln|u-u_{\rm top}|),\\
            \omega_{2}(u)&=\frac{1}{\sqrt{|V''(z_{\rm top})|}}\ab(- i\pi-\ln\frac{32|V''(z_{\rm top})|^3}{\Delta_{\rm top}}+\ln(u-u_{\rm top}))+\order(|u-u_{\rm top}|\ln|u-u_{\rm top}|).
        \end{align}
        \item For $\alpha=0$, where $u_{\rm fv}=0$, as $u\to0$,
        \begin{align}
            \omega_1(u)&=-4\ab(\pi+i\ln(8u))+\order(|u|\ln|u|),\\
            \omega_2(u)&=-4\pi+\order(|u|).
            \label{eq:omega2_symmetric}
        \end{align}
    \end{enumerate}
\end{lemma}

\begin{proof}
    For $\alpha\in(0,1)$, each critical point $z_{\rm cr}\in\{0,z_{\rm fv},z_{\rm top}\}$ of $V$ is a double root of $P_{u_{\rm cr}}$, where $u_{\rm cr}=V(z_{\rm cr})$, with the other two roots simple, and for $\alpha=0$ this holds for $z_{\rm top}$. Then $P_u(z)=0$ is equivalent to
    \begin{equation}
        (z-z_{\rm cr})^2(z-z_1)(z-z_2)=2(u-u_{\rm cr}),
    \end{equation}
    where $z_1,z_2$ are the other roots at $u=u_{\rm cr}$. The roots near $u=u_{\rm cr}$ have the expansions
    \begin{align}
        z&=z_{\rm cr}\pm\sqrt{\frac{2}{(z_1-z_{\rm cr})(z_2-z_{\rm cr})}}\sqrt{u-u_{\rm cr}}+\frac{z_1+z_2-2z_{\rm cr}}{(z_1-z_{\rm cr})^2(z_2-z_{\rm cr})^2}(u-u_{\rm cr})+\order(|u-u_{\rm cr}|^{3/2}),\\
        z&=z_1+\frac{2}{(z_1-z_2)(z_1-z_{\rm cr})^2}(u-u_{\rm cr})+\order(|u-u_{\rm cr}|^2),\\
        z&=z_2+\frac{2}{(z_2-z_1)(z_2-z_{\rm cr})^2}(u-u_{\rm cr})+\order(|u-u_{\rm cr}|^2).
    \end{align}
   
    For the roots near $u=u_{\rm cr}$, we use the factorization
    \begin{align}
        2(V(z)-u_{\rm cr})&=(z-z_{\rm cr})^2\ab((z-z_{\rm cr})^2+\frac{V'''(z_{\rm cr})}{3}(z-z_{\rm cr})+V''(z_{\rm cr})).
    \end{align}
    Substituting the root expansions into the explicit formulas of Lemma~\ref{lem:explicit_omega}, with the roots identified by their ordering and $a_1,a_2$ as defined in Eq.~\eqref{eq:a_def}, leads to the stated expressions. The logarithms arise from the logarithmic singularities of $K(m)$ as $m\to1$ (at $u_{\rm top}$) and as $|m|\to\infty$ (in $\omega_1$ at $u=0$ and $u_{\rm fv}$). The constant in $\omega_1$ arises as $\ln\big(32V''(z_{\rm cr})^3/(-\Delta_{\rm cr})\big)$ with the principal logarithm, which gives $k_0=1$ for $\Delta_0<0$ and $k_{\rm fv}=2$ for $\Delta_{\rm fv}>0$.

     For $\alpha=0$, the roots ordered as in Lemma~\ref{lem:e_a_holomorphic} are
     \begin{align}
        e_1&=\frac{1+\sqrt{1+16i\sqrt{-2u}}}{4},&
        e_2&=\frac{1-\sqrt{1-16i\sqrt{-2u}}}{4},\\
        e_3&=\frac{1-\sqrt{1+16i\sqrt{-2u}}}{4},&
        e_4&=\frac{1+\sqrt{1-16i\sqrt{-2u}}}{4},
    \end{align}
    since these are holomorphic on $D$ and satisfy Lemma~\ref{lem:roots_negative_u} for $u<0$. As $u\to0$, Eq.~\eqref{eq:a_def} gives $a_2=\frac12+\order(|u|)$ and $a_1=4i\sqrt{-2u}\big(1+\order(|u|)\big)$, so that $a_1^2/a_2^2=128u\big(1+\order(|u|)\big)$. Using $K(m)=\frac{\pi}{2}+\order(|m|)$ as $m\to0$ and $K(m)=(-m)^{-1/2}\big(\ln(4\sqrt{-m})+\order(|m|^{-1}\ln|m|)\big)$ as $|m|\to\infty$ in Lemma~\ref{lem:explicit_omega}, we obtain $\omega_2=-4\pi+\order(|u|)$ and $\omega_1=-4i\ln(-8u)+\order(|u|\ln|u|)$, which is the stated expression for $u\in\mathbb H$.
    \qed
\end{proof}

For $u\in\mathbb R\setminus\{0,u_{\rm fv},u_{\rm top}\}$, we define the boundary values of the periods from the upper and lower half-planes by
\begin{equation}
    \omega^{\pm}_i(u)=\lim_{\delta\searrow0}\omega_i(u\pm i\delta).
\end{equation}
For $u<0$, both coincide with $\omega_i(u)$, since $\omega_i$ is holomorphic there. For $u\in\mathbb R_+$, they differ in general: the ordering of the roots $e_i$ jumps across the cut, so the cycles, and hence the periods, are relabeled. 
Since the four roots of $P_u$ are distinct, $\mathcal T_u$ is a non-degenerate torus, and both pairs $(\omega_1^\pm(u),\omega_2^\pm(u))$ are bases of its period lattice. In particular, $\omega_1^\pm$ and $\omega_2^\pm$ are linearly independent over $\mathbb R$, so the two pairs are related by a unique matrix $M(u)\in GL(2,\mathbb Z)$. By the same argument on $D$, where the roots are distinct by Lemma~\ref{lem:e_a_holomorphic}, $\Im(\omega_2/\omega_1)$ does not vanish on the connected set $D$ and hence has the same sign on both sides of the real axis. Thus, both bases have the same orientation, and $M(u)\in SL(2,\mathbb Z)$. We call $M(u)$, defined by
\begin{equation}
    \begin{pmatrix}
        \omega_1^-(u)\\
        \omega_2^-(u)
    \end{pmatrix}=M(u)\begin{pmatrix}
        \omega_1^+(u)\\
        \omega_2^+(u)
    \end{pmatrix}
\end{equation}
 the monodromy matrix. We express $M(u)$ in terms of the generators
$T=\begin{pmatrix}
        1&1\\
        0&1
\end{pmatrix}$
and $S=\begin{pmatrix}
        0&-1\\
        1&0
\end{pmatrix}$
of $SL(2,\mathbb Z)$.

\begin{lemma}\label{lem:monodromy}
    The monodromy matrix is given by $M(u)=T^{-1}$ for $u\in(0,u_{\rm fv})$, $M(u)=T^{-2}$ for $u\in(u_{\rm fv},u_{\rm top})$, and $M(u)=S$ for $u\in(u_{\rm top},\infty)$.
\end{lemma}

\begin{proof}
    On each of the intervals $(0,u_{\rm fv})$, $(u_{\rm fv},u_{\rm top})$ and $(u_{\rm top},\infty)$, the boundary values $\omega_i^\pm$ are continuous and $\omega_1^+,\omega_2^+$ are linearly independent over $\mathbb R$. Hence, the integer matrix $M(u)$ is constant on each interval, and it suffices to determine it near $u=0$ and near $u=u_{\rm top}$.
    From Lemmas \ref{lem:reflection} and \ref{lem:omega_expansions}, we have
    \begin{align}
        \omega_1(\bar u)&=\omega_1(u)-\omega_2(u)-\frac{2}{\sqrt{V''(0)}}\Im\ln u+\order(|u|\ln|u|),\\
        \omega_2(\bar u)&=\omega_2(u)+\order(|u|),
    \end{align}
    for $u\in\mathbb H$. Letting $\arg u\to0$ and using that $\omega_1^+$ diverges logarithmically while $\omega_2^+$ tends to a non-zero constant, we obtain $M(u)=T^{-1}$ for $u\in(0,u_{\rm fv})$.

    Similarly, we have
    \begin{align}
        \omega_1(\bar u)&=-\omega_2(u)+\frac{2i}{\sqrt{|V''(z_{\rm top})|}}\Im\ln (u-u_{\rm top})+\order(|u-u_{\rm top}|\ln|u-u_{\rm top}|),\\
        \omega_2(\bar u)&=\omega_1(u)-\frac{2i}{\sqrt{|V''(z_{\rm top})|}}\Im\ln(u-u_{\rm top})+\order(|u-u_{\rm top}|\ln|u-u_{\rm top}|),
    \end{align}
    and $\omega_1(u)-\omega_2(u)=2\pi i/\sqrt{|V''(z_{\rm top})|}+\order(|u-u_{\rm top}|\ln|u-u_{\rm top}|)$. Both periods diverge logarithmically while their difference tends to a non-zero constant, so again $M(u)$ is uniquely determined by the leading terms. For $\arg(u-u_{\rm top})\to\pi$, we obtain $M(u)=T^{-2}$ for $u\in(u_{\rm fv},u_{\rm top})$, and for $\arg(u-u_{\rm top})\to0$, we obtain $M(u)=S$ for $u\in(u_{\rm top},\infty)$.
    \qed
\end{proof}

\begin{lemma}\label{lem:omega_real_u}
    $\omega_1$ and $\omega_2$ have the following properties.
    \begin{enumerate}
        \item 
    For $u\in(-\infty,0)$,
    \begin{equation}
        \Re\omega_1^+(u)=\Im\omega_2^+(u)=0,\quad
        \Im\omega_1^+(u)>0,\quad\Re\omega_2^+(u)<0.
    \end{equation}
        \item 
    For $u\in(0,u_{\rm fv})$,
    \begin{equation}
        \Im\omega_1^+(u)>0,\quad
        \Im\omega_2^+(u)=0,\quad
        2\Re\omega_1^+(u)=\Re\omega_2^+(u)<0.
    \end{equation}
    \item
    For $u\in(u_{\rm fv},u_{\rm top})$,
    \begin{equation}
        \Im\omega_1^+(u)>0,\quad
        \Im\omega_2^+(u)=0,\quad
        \Re\omega_1^+(u)=\Re\omega_2^+(u)<0.
    \end{equation}
    \item
    For $u\in(u_{\rm top},\infty)$,
    \begin{equation}
        \Re\omega_1^+(u)=\Re\omega_2^+(u)<0,\quad
        \Im\omega_1^+(u)=-\Im\omega_2^+(u)>0.
    \end{equation}
    \end{enumerate}
\end{lemma}

\begin{proof}
    The boundary values of $a_1$ and $a_2$ on $\mathbb R\setminus\{0,u_{\rm fv},u_{\rm top}\}$, taken from the upper half-plane, are non-zero and finite because the roots of $V(z)=u$ are distinct and finite.
    Since the elliptic $K$ function has no zeros, it follows that $\omega_1^+$ and $\omega_2^+$ are continuous and non-zero on each of the intervals $(-\infty,0)$, $(0,u_{\rm fv})$, $(u_{\rm fv},u_{\rm top})$, and $(u_{\rm top},\infty)$.
    In addition, Lemmas \ref{lem:reflection} and \ref{lem:monodromy} give
    \begin{equation}
        \begin{pmatrix}
            \overline{\omega_1^+(u)}\\
            \overline{\omega_2^+(u)}
        \end{pmatrix}=
        \begin{pmatrix}
            -1&0\\
            0&1
        \end{pmatrix}M(u)
        \begin{pmatrix}
        \omega_1^+(u)\\
        \omega_2^+(u)
        \end{pmatrix},\label{eq:reflected_monodromy}
    \end{equation}
    for $u\in\mathbb R_+\setminus\{u_{\rm fv},u_{\rm top}\}$.

    For $u\in(-\infty,0)$, we have $\omega_i^+(u)=\omega_i(u)$, and the statement is Lemma~\ref{lem:omega_negative_u}.

    On $(0,u_{\rm fv})$, Eq.~\eqref{eq:reflected_monodromy} and Lemma \ref{lem:monodromy} yield $\Im\omega_2^+(u)=0$ and $2\Re\omega_1^+(u)=\Re\omega_2^+(u)$. Lemma \ref{lem:omega_expansions} shows that $\omega_2^+(u)<0$ for $u$ sufficiently close to $0$. As $\omega_2^+(u)$ is a continuous real function having no zeros, $\Re\omega_2^+(u)=\omega_2^+(u)<0$ for every $u\in(0,u_{\rm fv})$.
    If $\Im\omega_1^+(u)$ vanished at a point of $(0,u_{\rm fv})$, then $2\omega_1^+(u)=\omega_2^+(u)$, contradicting the linear independence of the two periods. Hence, $\Im\omega_1^+$ has constant sign on this interval. By Lemma \ref{lem:omega_expansions}, it is positive, and therefore $\Im\omega_1^+(u)>0$ for every $u\in(0,u_{\rm fv})$.

    On $(u_{\rm fv},u_{\rm top})$, the same argument applies with $\Re\omega_1^+(u)=\Re\omega_2^+(u)$ from Eq.~\eqref{eq:reflected_monodromy}, the contradiction $\omega_1^+(u)=\omega_2^+(u)$, and the signs fixed by the expansion at $u_{\rm top}$ with $\arg(u-u_{\rm top})\to\pi$.

    Finally, for $u\in(u_{\rm top},\infty)$, Eq.~\eqref{eq:reflected_monodromy} implies $\omega_1^+(u)=\overline{\omega_2^+(u)}$.
    If $\Re\omega_1^+$ or $\Im\omega_1^+$ vanished at a point of this interval, we would obtain $\omega_1^+=-\omega_2^+$ or $\omega_1^+=\omega_2^+$, respectively, again contradicting the linear independence of the periods. Thus, both components are non-zero on $(u_{\rm top},\infty)$. Their signs are fixed by Lemma \ref{lem:omega_expansions}: $\Re\omega_1^+(u)<0$ and $\Im\omega_1^+(u)>0$. Continuity therefore gives these inequalities for every $u\in(u_{\rm top},\infty)$.
    \qed
\end{proof}

\begin{lemma}\label{lem:omega_u_infty}
    For $u\in\mathbb H$, the periods have the following asymptotic expansions as $|u|\to\infty$.
    \begin{align}
        \omega_1(u)=-2(1-i)\frac{K(-1)}{(2u)^{1/4}}+\order(|u|^{-3/4}),\quad
        \omega_2(u)=-2(1+i)\frac{K(-1)}{(2u)^{1/4}}+\order(|u|^{-3/4}).
    \end{align}
\end{lemma}
\begin{proof}
    As $|u|\to\infty$, the roots satisfy
    \begin{align}
        e_k&=i^{k-1}(2u)^{1/4}+\frac14+\order(|u|^{-1/4}),
    \end{align}
    for $k=1,\ldots,4$. Substitution into the explicit formulas in Lemma \ref{lem:explicit_omega} yields the claimed asymptotic expansions.
    \qed
\end{proof}

\begin{lemma}\label{lem:omega_ineq}
    For $u\in\mathbb H$, we have that $\Re\omega_1<0$, $\Re\omega_2<0$, $\Re(\omega_1-\omega_2)>0$, $\Im\omega_1>0$, $\Im\omega_2<0$, $\Im(\omega_1+\omega_2)>0$.
\end{lemma}

\begin{proof}
    Each of
    $\Re\omega_1$, $\Re\omega_2$, $\Re(\omega_2-\omega_1)$,
    $\Im(-\omega_1)$, $\Im\omega_2$, and $\Im(-\omega_1-\omega_2)$
    is harmonic on $\mathbb H$. By Lemma \ref{lem:omega_expansions}, its limit superior as $u\to u_{\rm cr}$ in $\mathbb H$ is non-positive at each critical value $u_{\rm cr}=0,u_{\rm fv},u_{\rm top}$. By Lemma \ref{lem:omega_real_u}, its boundary values on
    $\mathbb R\setminus\{0,u_{\rm fv},u_{\rm top}\}$ are non-positive, and by Lemma \ref{lem:omega_u_infty}, it tends to zero as $|u|\to\infty$. Since none of these functions vanishes identically, the maximum principle gives the claimed inequalities.
    \qed
\end{proof}

\section{Classification}\label{sec:classification}

For a function $f$ and a subset $\Omega$ of its domain, we write
\begin{equation}
    \{f=0\}_\Omega=\{x\in\Omega\mid f(x)=0\}.
\end{equation}
For each $k\in\mathbb N$, define
\begin{equation}
    \Omega_k=\{u\in\mathbb H\mid |u|<k,\Im u>1/k\}.
\end{equation}
For $I\subset\mathbb R$, we denote the following subsets of $\partial\Omega_k$ by
\begin{align}
    \partial\Omega_k^{\rm arc}&=\{u\in\mathbb H\mid |u|=k,\Im u>1/k\},\\
    \partial\Omega_k^{I}&=\{u\in\mathbb H\mid |u|\leq k,\Im u=1/k,\Re u\in I\}.
\end{align}
\subsection{Analytic continuation in complex time}\label{sec:complex}

\begin{proof}[Theorem \ref{thm:analytic_continuation}]
    Let $\alpha\in(0,1)$. Along a path in $\mathcal Z$ with $u\in D$, the label $(n,m)$ of a local branch is constant. By Lemma~\ref{lem:monodromy}, when $u$ crosses $\mathbb R_+\setminus\{u_{\rm fv},u_{\rm top}\}$ from $\mathbb H$ to the lower half-plane, the label changes as
    \begin{equation}
        (n,m)\longrightarrow(n',m')=(n,m)\,M(u)^{-1},\qquad M(u)^{-1}\in\{T,T^2,S^{-1}\},
    \end{equation}
    and crossing in the opposite direction gives the inverse. If $(n',m')=(n,m)A$ with $A\in SL(2,\mathbb Z)$, then every common divisor of $n,m$ divides $n',m'$, and conversely, since $A^{-1}$ is also an integer matrix. Hence, $\gcd(n,m)$ is invariant under crossing the cut.

       Conversely, let $u(t)$ be a path in $\mathbb C\setminus\{0,u_{\rm fv},u_{\rm top}\}$ and fix a label $(n,m)$. Then $t\mapsto\big(\beta(t),u(t)\big)$ with $\beta(t)=i\big(n\omega_1(u(t))+m\omega_2(u(t))\big)$ is a continuous path in $\mathcal Z$, since $\beta(t)\neq0$ by the linear independence of $\omega_1,\omega_2$ over $\mathbb R$. Each time $u(t)$ crosses the cut, the label of this path changes by $M(u)^{\mp1}$. Since $T$ and $S$ generate $SL(2,\mathbb Z)$, every $A\in SL(2,\mathbb Z)$ is realized in this way, so the branches with labels $(n,m)$ and $(n,m)A$ lie in the same connected component of $\mathcal Z$. Moreover, by B\'ezout's identity, every pair $(n,m)$ with $\gcd(n,m)=d$ is of the form $(d,0)A$ with $A\in SL(2,\mathbb Z)$. Hence, all branches with the same $\gcd(n,m)$ belong to the same connected component of $\mathcal Z$.

    It remains to consider the points of $\mathcal Z$ with $u\in\{0,u_{\rm fv},u_{\rm top}\}$. Near $u=0$ and $u=u_{\rm fv}$, $\omega_1$ diverges while $\omega_2$ stays bounded (Lemma~\ref{lem:omega_expansions}). Since the label is fixed along a branch, a branch with bounded $\beta$ can only approach these points if $n=0$. Similarly, near $u=u_{\rm top}$ only $\omega_1-\omega_2$ stays bounded, so only branches with $m=-n$ approach it. In both cases, the branches meeting at such a point have the same gcd. Therefore, the connected components of $\mathcal Z$ are exactly the sets $\mathcal Z_d$ of branches with $\gcd(n,m)=d$, each of which is non-empty since every $(n,m)$ with $\gcd(n,m)=d$ defines a branch.

    Finally, on each branch, $u$ is a coordinate, and $\beta$ is a local coordinate except at the zeros of $d\beta/du$, which are isolated since $\beta$ is holomorphic and not constant (it tends to $0$ as $|u|\to\infty$ by Lemma~\ref{lem:omega_u_infty}). Since removing isolated points does not disconnect $\mathcal Z_d$, any two points of $\mathcal Z_d$ are joined by a path avoiding them, along which the solution is an analytic continuation in $\beta$.

    For $\alpha=0$, we have $u_{\rm fv}=0$, so the interval $(0,u_{\rm fv})$ is empty, while the proof of Lemma~\ref{lem:monodromy} on $(u_{\rm fv},u_{\rm top})$ and $(u_{\rm top},\infty)$ only uses the expansion at $u_{\rm top}$, which remains valid for $\alpha=0$. Hence, $M(u)^{-1}\in\{T^2,S^{-1}\}$, and these generate the theta subgroup~\cite{Knopp:1993}
    \begin{equation}
        \Gamma_\theta=\{A\in SL(2,\mathbb Z)\mid A\equiv I\ \text{or}\ A\equiv S \pmod 2\}.
    \end{equation}
    Its orbits on $\mathbb Z^2\setminus\{(0,0)\}$ are classified by $d=\gcd(n,m)$ and $(n-m)/d\pmod 2$: both are invariant under $\Gamma_\theta$, and conversely, writing $(n,m)=d\,(n',m')$ and choosing $a,b$ with $an'+bm'=1$ (B\'ezout), a suitable parity of $k$ makes
    \begin{equation}
        A_k=\begin{pmatrix}n'&m'\\kn'-b&km'+a\end{pmatrix}
    \end{equation}
    congruent to $I$ or $S$ if $n'-m'$ is odd, and to $T$ if $n'-m'$ is even, so that $(n,m)=(d,0)A_k$, resp.\ $(n,m)=(d,d)\,T^{-1}A_k$, with $A_k$, resp.\ $T^{-1}A_k$, in $\Gamma_\theta$. Since $\omega_1$ diverges at $u=0$ also for $\alpha=0$, while $\omega_2$ stays finite, only labels $(0,m)$ reach $u=0$, and only labels $(n,-n)$ reach $u_{\rm top}$, so the critical points do not connect the two classes. Hence, for $\alpha=0$, each $\mathcal Z_d$ splits into two connected components.
    \qed
\end{proof}

\subsection{Euclidean time}\label{sec:euclidean}
For $r\in\mathbb R$ and $u\in D$, we define
\begin{equation}
    T_E(r,u)=-i\omega_1(u)+ir\omega_2(u).
\end{equation}
We define a projection onto the first argument of $T_E$, $\pi_1:\mathbb R\times D\to \mathbb R$.
\begin{lemma}\label{lem:propertiesTE}
    $T_E$ has the following properties:
    \begin{enumerate}
        \item Ranges
        \begin{equation}
            \pi_1\ab(\{\Im T_E=0\}_{\mathbb R\times \mathbb H})\subset(0,1),\quad\im\ab(\Re T_E|_{(0,1)\times\mathbb H})\subset\mathbb R_+,
        \end{equation}
        \item Limits: for $r\in\mathbb R$ and $u\in\mathbb H$,
        \begin{equation}
            \lim_{u\to 0}\Re T_E(r,u)=\infty,\quad
            \lim_{u\to u_{\rm fv}}\Re T_E(r,u)=\infty,\quad
            \lim_{|u|\to \infty}\Re T_E(r,u)=0, 
        \end{equation}
        \item Conjugation: for $r\in\mathbb R$ and $u\in D$,
        \begin{equation}
            \overline{T_E(r,u)}=T_E(-r,\bar u).
        \end{equation}
    \end{enumerate}
\end{lemma}
\begin{proof}
    The first property follows from Lemma \ref{lem:omega_ineq}; the second follows from Lemmas \ref{lem:omega_expansions} and \ref{lem:omega_u_infty}; and the third follows from Lemma \ref{lem:reflection}.
    \qed
\end{proof}

\begin{lemma}\label{lem:N_for_TE}
    For every sufficiently small $\delta>0$, there exists $N\in\mathbb N$ such that, for every $k>N$, the following assertions hold:
    \begin{enumerate}
        \item The intersection
        \begin{equation}
            \partial\Omega_k\cap\{\Im T_E(r,\cdot)=0\}_{\mathbb H}
        \end{equation}
        consists of exactly two points for every
        \begin{equation}
            r\in(\delta,1/2-\delta)\cup(1/2+\delta,1-\delta).
        \end{equation}
        One point is on $\partial\Omega_k^{\rm arc}$, the other is on $\partial\Omega_k^{[-1/\sqrt{k},1/\sqrt{k}]}$ for $r\in(\delta,1/2-\delta)$ and on $\partial\Omega_k^{[u_{\rm fv}-1/\sqrt{k},u_{\rm fv}+1/\sqrt{k}]}$ for $r\in(1/2+\delta,1-\delta)$. At each of these points, $\Im T_E(r,\cdot)$ changes sign along $\partial\Omega_k$.
        \item The intersection
        \begin{equation}
            \partial\Omega_k\cap\{\Im T_E(1/2,\cdot)=0\}_{\mathbb H}
        \end{equation}
        contains exactly one point on $\partial\Omega_k^{\rm arc}$, with all remaining points lying on $\partial\Omega_k^{[-1/\sqrt{k},u_{\rm fv}+1/\sqrt{k}]}$.
    \end{enumerate}
\end{lemma}

\begin{proof}
    We first analyze the portion of the boundary near infinity, $\partial\Omega_k^{\rm arc}$.
    By Lemma \ref{lem:omega_u_infty}, the equation $\Im T_E(r,u)=0$ for $u=ke^{i\theta}\in\partial\Omega_k^{\rm arc}$, with $\theta\in(0,\pi)$, gives, as $k\to\infty$,
    \begin{equation}
        r=\frac{\Re\omega_1(ke^{i\theta})}{\Re\omega_2(ke^{i\theta})}=\cot\ab(\frac{\theta+\pi}{4})+\order(k^{-1/2}),
    \end{equation}
    uniformly in $\theta$.        The leading term $\cot\frac{\theta+\pi}{4}$ decreases from $1$ to $0$ on $(0,\pi)$, with derivative in $[-\frac12,-\frac14]$, so for large $k$ the intersection is non-empty for each $r\in(\delta,1-\delta)$. To see that it is a single point, note first that, for $r\in(\delta,1-\delta)$ and large $k$, all solutions lie in a fixed interval $\theta\in[\theta_\delta,\pi-\theta_\delta]$. There, the remainders, written as $\omega_i=c_i(2u)^{-1/4}(1+\rho_i)$ with $\rho_i$ holomorphic on $\mathbb H$ and $\rho_i=\order(|u|^{-1/2})$, also have small derivatives: by the Cauchy estimate on the disc of radius $\frac12k\sin\theta_\delta$ around $u=ke^{i\theta}$, which lies in $\mathbb H$, we get $\partial_\theta\rho_i=iu\rho_i'(u)=\order(k^{-1/2})$. Hence, $\partial_\theta r$ is negative on this interval for large $k$, so $r$ is strictly decreasing there, and the intersection $\partial\Omega_k^{\rm arc}\cap\{\Im T_E(r,\cdot)=0\}_{\mathbb H}$ consists of exactly one point for each $r\in(\delta,1-\delta)$.

    We next analyze the portion of the boundary near the real axis, $\partial\Omega_k^{\mathbb R}$.
    By Lemma \ref{lem:omega_ineq}, the function $\frac{\Re\omega_1(u)}{\Re\omega_2(u)}$ is well defined and continuous on $\mathbb H$. Away from $u=0,u_{\rm fv},u_{\rm top}$, it can be evaluated using the boundary values in Lemma \ref{lem:omega_real_u}, while near these points we use the expansions in Lemma \ref{lem:omega_expansions}. Solving $\Im T_E(r,u)=0$ for $r$, we obtain
    \begin{align}
        r&=\order(k^{-1/2})~{\rm for}~u\in\partial\Omega_k^{(-\infty,-1/\sqrt{k})},\\
        r&=\frac12+\order(k^{-1/2})~{\rm for}~u\in\partial\Omega_k^{(1/\sqrt{k},u_{\rm fv}-1/\sqrt{k})},\\
        r&=1+\order(k^{-1/2})~{\rm for}~u\in\partial\Omega_k^{(u_{\rm fv}+1/\sqrt{k},\infty)},
    \end{align}
          uniformly on these boundary pieces, since $r-r_0=\Re(\omega_1-r_0\omega_2)/\Re\omega_2$ with $r_0=0,\frac12,1$, respectively, where the numerator vanishes on the corresponding interval of the real axis by Lemma~\ref{lem:omega_real_u}, and the pieces lie at height $1/k$ and at distance at least $1/\sqrt k$ from $0$ and $u_{\rm fv}$, while $\omega_1-\omega_2$ stays bounded near $u_{\rm top}$.
    Hence, for all sufficiently large $k$, the intersection $\partial\Omega_k^{(-\infty,-1/\sqrt{k})}\cap\{\Im T_E(r,\cdot)=0\}_{\mathbb H}$ is empty for every $r\in(\delta,1)$, the intersection $\partial\Omega_k^{(1/\sqrt{k},u_{\rm fv}-1/\sqrt{k})}\cap\{\Im T_E(r,\cdot)=0\}_{\mathbb H}$ is empty for every $r\in(0,1/2-\delta)\cup(1/2+\delta,1)$, and the intersection $\partial\Omega_k^{(u_{\rm fv}+1/\sqrt{k},\infty)}\cap\{\Im T_E(r,\cdot)=0\}_{\mathbb H}$ is empty for every $r\in(0,1-\delta)$.

    We now estimate the portions of the boundary lying just above $u=0$ and $u=u_{\rm fv}$.
    By Lemma \ref{lem:omega_expansions}, solving $\Im T_E(r,u)=0$ for $r$ near $u=0$ and $u_{\rm fv}$ gives
    \begin{align}
        r&=\frac{\pi-\arccos\frac{x}{\sqrt{x^2+\frac{1}{k}}}}{2\pi}+\order(k^{-1/2}\ln k)&{\rm for}~&u=\frac{x}{\sqrt{k}}+\frac{i}{k}\in\partial\Omega_k^{[-1/\sqrt{k},1/\sqrt{k}]},\\
        r&=\frac{2\pi-\arccos\frac{x}{\sqrt{x^2+\frac{1}{k}}}}{2\pi}+\order(k^{-1/2}\ln k)&{\rm for}~&u=u_{\rm fv}+\frac{x}{\sqrt{k}}+\frac{i}{k}\in\partial\Omega_k^{[u_{\rm fv}-1/\sqrt{k},u_{\rm fv}+1/\sqrt{k}]},
    \end{align}
    uniformly in $x\in[-1,1]$.     The leading term $\frac{\pi-\theta}{2\pi}$ with $\theta=\arg u$ has derivative $-\frac{1}{2\pi}$ in $\theta$ and, as $\theta$ runs from $\pi-\order(k^{-1/2})$ to $\order(k^{-1/2})$ along $\partial\Omega_k^{[-1/\sqrt{k},1/\sqrt{k}]}$, covers $(0,\frac12)$ up to $\order(k^{-1/2})$, so the intersection is non-empty for $r\in(\delta,1/2-\delta)$, and empty for $r\in(1/2+\delta,1)$. To see that it is a single point, note first that all solutions have $\theta$ in a fixed interval $[\theta_\delta,\pi-\theta_\delta]$, along which $\theta$ is monotone in $x$. There, the remainders in Lemma~\ref{lem:omega_expansions}, which are holomorphic on $\mathbb H$ and $\order(|u|\ln|u|)$, also have small derivatives: by the Cauchy estimate on the disc of radius $\frac12|u|\sin\theta_\delta$ around $u$, which lies in $\mathbb H$, their $\theta$-derivative $iu\rho'(u)$ tends to zero. Hence, $r$ is strictly decreasing in $\theta$, and the intersection consists of exactly one point. The same argument with $\theta=\arg(u-u_{\rm fv})$ applies to $\partial\Omega_k^{[u_{\rm fv}-1/\sqrt{k},u_{\rm fv}+1/\sqrt{k}]}$ for $r\in(1/2+\delta,1-\delta)$.
    Since $\Im T_E(r,u)=\Re\omega_2(u)\big(r-\frac{\Re\omega_1(u)}{\Re\omega_2(u)}\big)$ with $\Re\omega_2<0$, the strict monotonicity of $\frac{\Re\omega_1}{\Re\omega_2}$ along $\partial\Omega_k$ shows that $\Im T_E(r,\cdot)$ changes sign at each of the intersection points.

    In summary, for all sufficiently large $k$, both $\partial\Omega_k^{\rm arc}\cap\{\Im T_E(r,\cdot)=0\}_{\mathbb H}$ and $\partial\Omega_k^{\mathbb R}\cap\{\Im T_E(r,\cdot)=0\}_{\mathbb H}$ consist of exactly one point for every $r\in(\delta,1/2-\delta)\cup(1/2+\delta,1-\delta)$.
    On $\partial\Omega_k^{\mathbb R}$, the intersection is on $\partial\Omega_k^{[-1/\sqrt{k},1/\sqrt{k}]}$ for $r\in(\delta,1/2-\delta)$ and on $\partial\Omega_k^{[u_{\rm fv}-1/\sqrt{k},u_{\rm fv}+1/\sqrt{k}]}$ for $r\in(1/2+\delta,1-\delta)$.

    Meanwhile, for all sufficiently large $k$, $\partial\Omega_k^{\rm arc}\cap\{\Im T_E(1/2,\cdot)=0\}_{\mathbb H}$ consists of exactly one point, and all intersection points of $\partial\Omega_k^{\mathbb R}\cap\{\Im T_E(1/2,\cdot)=0\}_{\mathbb H}$ lie on $\partial\Omega_k^{[-1/\sqrt{k},u_{\rm fv}+1/\sqrt{k}]}$.
    \qed
\end{proof}

For $r\in\mathbb R$ and $u\in\mathbb R\setminus\{0,u_{\rm fv},u_{\rm top}\}$, define
\begin{equation}
    T_E^\pm(r,u)=\lim_{\delta\searrow0}T_E(r,u\pm i\delta).
\end{equation}

\begin{lemma}\label{lem:single_arc_E}
    For $r\in(0,1/2)$, $\{\Im T_E(r,\cdot)=0\}_{\mathbb H}$ is a single arc connecting $u=0$ to $u=\infty$. For $r\in(1/2,1)$, it is a single arc connecting $u=u_{\rm fv}$ to $u=\infty$. At $r=1/2$, it is a single arc connecting $u=u_{\rm crit}\in(0,u_{\rm fv})$ to $u=\infty$, where $u_{\rm crit}$ is the unique zero of $\pdv{T_E^+}{u}(1/2,\cdot)$ on $(0,u_{\rm fv})$, and this zero is simple.
\end{lemma}

\begin{proof}
    Let $r\in(0,1)$ and $k\in\mathbb N$. Since $T_E(r,\cdot)$ is holomorphic on a neighbourhood of the compact set $\overline{\Omega_k}\subset\mathbb H$ and non-constant by Lemma~\ref{lem:propertiesTE}, it has only finitely many critical points (zeros of $\pdv{T_E}{u}(r,\cdot)$) in $\Omega_k$ by the identity theorem. Away from them, the level set $Z_k=\{\Im T_E(r,\cdot)=0\}_{\Omega_k}$ is locally a smooth arc by the implicit function theorem, and at a critical point $u_*$, where $T_E(r,u)-T_E(r,u_*)=c_n(u-u_*)^n+\order(|u-u_*|^{n+1})$ with $n\geq2$ and $c_n\neq0$, exactly $2n$ half-arcs meet. Hence, $Z_k$ is a graph\footnote{The vertices are the critical points on $Z_k$ and the points of $Z_k\cap\partial\Omega_k$, the edges are the arcs between them, and the degree of a vertex is the number of half-arcs ending at it. An end point is a point of $Z_k$ from which only one half-arc leaves, {\it i.e.}\ a vertex of degree one, also called a leaf; a tree is a connected graph without loops.} whose interior vertices have degree $2n\geq4$, so that it has no end points inside $\Omega_k$: all its leaves lie on $\partial\Omega_k$.

    Suppose that $Z_k$ contains a loop, and let $A$ be the region it encloses. Since $\Im T_E(r,\cdot)$ is harmonic and vanishes on $\partial A$, the maximum principle implies that it vanishes on $A$, so $T_E(r,\cdot)$ is real-valued on $A$ and hence constant there by the Cauchy--Riemann equations, and, by the identity theorem, on $\Omega_k$, a contradiction. Hence, every component of $Z_k$ is a tree. A tree with $L$ leaves and interior vertices of degrees $d_j$ satisfies $L=2+\sum_j(d_j-2)$; since $d_j=2n\geq4$, a tree with an interior vertex has at least four leaves.

    First, let $r\neq1/2$ and choose $\delta>0$ with $r\in(\delta,1/2-\delta)\cup(1/2+\delta,1-\delta)$. By Lemma~\ref{lem:N_for_TE}, for large enough $k$, the level set meets $\partial\Omega_k$ in exactly two points, and $\Im T_E(r,\cdot)$ changes sign along $\partial\Omega_k$ at each of them. Hence, at each of these points, there are points of $\Omega_k$ arbitrarily close to it with $\Im T_E(r,\cdot)>0$ and with $\Im T_E(r,\cdot)<0$, so the level set enters $\Omega_k$ there: each of the two points is a leaf of $Z_k$, and, in particular, $Z_k$ is non-empty. Since $Z_k$ has no other points on $\partial\Omega_k$, it is a finite graph whose only leaves are these two points. Every component of $Z_k$ is a tree with at least two leaves, so $Z_k$ consists of a single tree, and since $L=2$, it has no interior vertices by the counting above, {\it i.e.}\ it is a single arc. As $k\to\infty$, these arcs exhaust $\ker(\Im T_E(r,\cdot)|_{\mathbb H})$, and, by Lemma~\ref{lem:N_for_TE}, one end tends to $\infty$ along $\partial\Omega_k^{\rm arc}$, and the other tends to $0$ for $r<1/2$ and to $u_{\rm fv}$ for $r>1/2$.
    
    Now let $r=1/2$ and write $T=T_E(1/2,\cdot)$. By Lemma~\ref{lem:omega_real_u}, $\Im T^+=0$ on $(0,u_{\rm fv})$, so $T$ extends holomorphically across $(0,u_{\rm fv})$ by the Schwarz reflection principle, and near $u=0$ to a small disc slit along $(-\infty,0]$. On a circle $|u|=\rho$ in this disc, Lemma~\ref{lem:omega_expansions} gives $\Im T=-C\theta+E(\theta)$ with $\theta=\arg u\in(-\pi,\pi)$, a constant $C>0$, and $E\to0$ as $\rho\to0$. Since $E$ is the imaginary part of a holomorphic remainder, the Cauchy estimate on the disc of radius $\rho/2$ around $u$, which avoids the slit for $|\theta|\leq\eta<\pi/2$, gives also $\partial_\theta E\to0$ there. Hence, for small $\rho$, $|\Im T|\geq C\eta-|E|>0$ for $\theta\in[\eta,\pi)$, while $\Im T$ is strictly decreasing in $\theta$ for $|\theta|\leq\eta$ and thus vanishes only at $\theta=0$. So near $u=0$, $\Im T$ vanishes only on the real axis, and the same argument applies near $u_{\rm fv}$, with $\pi-\arg(u-u_{\rm fv})$ in place of $-\theta$. Consequently, $\{\Im T=0\}_{\mathbb H}$ stays away from $0$ and $u_{\rm fv}$, and, by Lemma~\ref{lem:N_for_TE}, it has exactly one end at $\infty$, while all other ends lie on $(0,u_{\rm fv})$.

    If a component had two ends $x_1<x_2$ on $(0,u_{\rm fv})$, then, together with $[x_1,x_2]$, on which $\Im T=0$, it would enclose a region on which $\Im T\equiv0$ by the maximum principle, a contradiction. Hence, every component has at most one end on $(0,u_{\rm fv})$, and since there is only one end at $\infty$, the counting above shows that $\{\Im T=0\}_{\mathbb H}$ is a single arc from $\infty$ to a point $u_{\rm crit}\in(0,u_{\rm fv})$, without interior vertices. Finally, at a point $x\in(0,u_{\rm fv})$ where $T'(x)\neq0$, the level set $\{\Im T=0\}$ near $x$ is only the real axis, while at a zero of $T'$ of order $m$, exactly $m$ half-arcs enter $\mathbb H$. Since exactly one arc ends on $(0,u_{\rm fv})$, $T'$ has exactly one zero there, $u_{\rm crit}$, and it is simple.
    \qed
\end{proof}

\begin{corollary}\label{col:nonzero_deriv_E}
    Let $\mathbb H^*=\mathbb H\cup(\mathbb R\setminus\{0,u_{\rm fv},u_{\rm top}\})$, where $T_E^+=T_E$ on $\mathbb H$. For $r\in(0,1/2)\cup(1/2,1)$,
    \begin{equation}
    \{\Im T_E^+(r,\cdot)=0\}_{\mathbb H^*}
        \cap
        \left\{\pdv{T_E^+}{u}(r,\cdot)\right\}_{\mathbb H^*}
        =\emptyset,
    \end{equation}
    and for $r=1/2$,
    \begin{equation}
          \{\Im T_E^+(1/2,\cdot)=0\}_{\mathbb H^*}
        \cap
        \left\{\pdv{T_E^+}{u}(1/2,\cdot)\right\}_{\mathbb H^*}
        =\{u_{\rm crit}\}.
    \end{equation}
\end{corollary}
\begin{proof}
    In $\mathbb H$, a zero of $\pdv{T_E}{u}(r,\cdot)$ on the level set would be a point where at least four half-arcs meet, which is excluded by Lemma~\ref{lem:single_arc_E}. On the real axis, Lemma~\ref{lem:omega_real_u} gives $\Im T_E^+(r,u)=r\Re\omega_2^+(u)$ on $(-\infty,0)$, $(r-\frac12)\omega_2^+(u)$ on $(0,u_{\rm fv})$, and $(r-1)\Re\omega_2^+(u)$ on $(u_{\rm fv},\infty)\setminus\{u_{\rm top}\}$. Since $\Re\omega_2^+<0$, this does not vanish for $r\neq\frac12$, while for $r=\frac12$ it vanishes exactly on $(0,u_{\rm fv})$, where $u_{\rm crit}$ is the only zero of $\pdv{T_E^+}{u}(1/2,\cdot)$ by Lemma~\ref{lem:single_arc_E}.
    \qed
\end{proof}

Define the map
\begin{equation}
    \Psi_E(u)=\ab(\frac{\Re\omega_1(u)}{\Re\omega_2(u)},T_E\ab(\frac{\Re\omega_1(u)}{\Re\omega_2(u)},u)),
\end{equation}
on $D$, whose second component is real since $\Im T_E(r,u)=0$ for $r=\Re\omega_1(u)/\Re\omega_2(u)$. Extend $\Psi_E$ to $u\in\mathbb R_+\setminus\{u_{\rm fv}\}$ by
\begin{equation}
    \Psi_E(u)=
    \begin{cases}
        \lim_{\delta\searrow0}\Psi_E(u-i\delta)&(u_{\rm crit}<u<u_{\rm fv}),\\
        \lim_{\delta\searrow0}\Psi_E(u+i\delta)&({\rm otherwise}).
    \end{cases}.
\end{equation}

Define
\begin{align}
    X_{1/2}=\{(1/2,x)\mid x\in(T_E^{\rm crit},\infty)\},\quad
    X_{-1/2}=\{(-1/2,x)\mid x\in(T_E^{\rm crit},\infty)\},
\end{align}
where $T_E^{\rm crit}=T_E^+(1/2,u_{\rm crit})$, which is positive since $T_E^+(1/2,u)=\Im\omega_1^+(u)>0$ on $(0,u_{\rm fv})$ by Lemma~\ref{lem:omega_real_u}.

\begin{lemma}\label{lem:psiE_bijection_H}
    The map $\Psi_E$ induces a bijection $\mathbb H\to((0,1)\times \mathbb R_+)\setminus \overline{X_{1/2}}$.
\end{lemma}
\begin{proof}
    Let $r\in(0,1)$. By Lemma \ref{lem:single_arc_E}, the level set $\{\Im T_E(r,\cdot)=0\}_{\mathbb H}$ is a single arc on which $\frac{\Re\omega_1(u)}{\Re\omega_2(u)}=r$. Along this arc, $T_E(r,u)$ is real and, by Lemma~\ref{lem:propertiesTE}, positive. By Corollary \ref{col:nonzero_deriv_E}, $\pdv{T_E}{u}(r,u)\neq0$ on the arc, so the derivative of $T_E(r,u)$ along the arc is real and non-zero, and hence $T_E(r,u)$ is strictly monotone along it.
    
    First, suppose $r\in(0,1/2)\cup(1/2,1)$. By Lemma \ref{lem:single_arc_E}, the arc connects $u=\infty$ to either $u=0$ or $u=u_{\rm fv}$. The limiting values in Lemma \ref{lem:propertiesTE}, together with the continuity of $T_E(r,\cdot)$, give
    \begin{equation}
        \im\ab(T_E(r,\cdot)|_{\{\Im T_E(r,\cdot)=0\}_{\mathbb H}})=\mathbb R_+.
    \end{equation}

    For $r=1/2$, the arc connects $u=\infty$ to $u=u_{\rm crit}$. As $u\to\infty$, $T_E(1/2,u)\to0$ by Lemma \ref{lem:propertiesTE}, and as $u\to u_{\rm crit}$, $T_E(1/2,u)\to T_E^+(1/2,u_{\rm crit})=T_E^{\rm crit}$, since $T_E(1/2,\cdot)$ extends continuously across $(0,u_{\rm fv})$. Hence,
    \begin{equation}
        \im\ab(T_E(1/2,\cdot)|_{\{\Im T_E(1/2,\cdot)=0\}_{\mathbb H}})=(0,T_E^{\rm crit}).
    \end{equation}

      Since every $u\in\mathbb H$ lies on the arc with $r=\frac{\Re\omega_1(u)}{\Re\omega_2(u)}\in(0,1)$, which is the first component of $\Psi_E(u)$, and $T_E(r,\cdot)$ is injective on this arc with the images above, $\Psi_E$ induces a bijection from $\mathbb H$ onto $((0,1)\times \mathbb R_+)\setminus \overline{X_{1/2}}$.
    \qed
\end{proof}

\begin{lemma}\label{lem:psiE_bijection_R}
    The map $\Psi_E$ induces the following bijections:
    \begin{align}
        (-\infty,0)&\longrightarrow\{0\}\times\mathbb R_+,\\
        (0,u_{\rm crit}]&\longrightarrow\overline{X_{1/2}},\\
        (u_{\rm crit},u_{\rm fv})&\longrightarrow X_{-1/2},\\
        (u_{\rm fv},\infty)&\longrightarrow\{1\}\times\mathbb R_+.
    \end{align}
\end{lemma}
\begin{proof}
On $(-\infty,0)$, $\Re\omega_1=0$ by Lemma~\ref{lem:omega_real_u}, so the first component of $\Psi_E$ is $0$ and $T_E(0,u)=-i\omega_1(u)=\Im\omega_1(u)>0$. If $\pdv{T_E}{u}(0,x)=0$ for some $x<0$, then at least four half-arcs of $\{\Im T_E(0,\cdot)=0\}$ would meet at $x$, two of them along the real axis, so that the level set would enter $\mathbb H$, contradicting $\{\Im T_E(0,\cdot)=0\}_{\mathbb H}=\emptyset$ (Lemma~\ref{lem:propertiesTE}). Hence, $T_E(0,\cdot)$ is strictly monotone on $(-\infty,0)$, and by continuity and the limiting values in Lemma~\ref{lem:propertiesTE},
    \begin{equation}
        \im\ab(T_E(0,\cdot)|_{(-\infty,0)})=\mathbb R_+.
    \end{equation}
    Therefore, $\Psi_E$ induces a bijection from $(-\infty,0)$ onto $\{0\}\times\mathbb R_+$.

    On $(u_{\rm fv},\infty)\setminus\{u_{\rm top}\}$, Lemma~\ref{lem:omega_real_u} gives $\Re\omega_1^+=\Re\omega_2^+$, so the first component of $\Psi_E$ is $1$ and $T_E^+(1,u)=\Im\omega_1^+(u)-\Im\omega_2^+(u)>0$. Since $\Im T_E^+(1,\cdot)=0$ there, $T_E(1,\cdot)$ extends holomorphically across $(u_{\rm fv},u_{\rm top})$ and $(u_{\rm top},\infty)$ by the Schwarz reflection principle, and the same argument shows that $T_E^+(1,\cdot)$ is strictly monotone on each of these intervals. Since $\omega_1-\omega_2$ stays bounded at $u_{\rm top}$ (Lemma~\ref{lem:omega_expansions}), $T_E^+(1,\cdot)$ extends continuously to $u_{\rm top}$, so it is strictly monotone on $(u_{\rm fv},\infty)$, and by the limiting values in Lemma~\ref{lem:propertiesTE}, $\Psi_E$ induces a bijection from $(u_{\rm fv},\infty)$ onto $\{1\}\times\mathbb R_+$.

    On $(0,u_{\rm fv})$, Lemma~\ref{lem:omega_real_u} gives $2\Re\omega_1^+=\Re\omega_2^+$, so $\Im T_E^+(1/2,\cdot)=0$ and $T_E^+(1/2,u)=\Im\omega_1^+(u)>0$. By Lemma~\ref{lem:single_arc_E} and Corollary~\ref{col:nonzero_deriv_E}, $\pdv{T_E^+}{u}(1/2,\cdot)$ vanishes on $(0,u_{\rm fv})$ only at $u_{\rm crit}$. Hence, $T_E^+(1/2,\cdot)$ is strictly monotone on $(0,u_{\rm crit}]$, and since it tends to $\infty$ as $u\to0$ (Lemma~\ref{lem:propertiesTE}) and equals $T_E^{\rm crit}$ at $u_{\rm crit}$,
    \begin{equation}
        \im\ab(T_E^+(1/2,\cdot)|_{(0,u_{\rm crit}]})=[T_E^{\rm crit},\infty).
    \end{equation}
    Thus, $\Psi_E$ induces a bijection from $(0,u_{\rm crit}]$ onto $\overline{X_{1/2}}$.

    On $(u_{\rm crit},u_{\rm fv})$, $\Psi_E$ is defined by its boundary limit from the lower half-plane. By the conjugation property in Lemma~\ref{lem:propertiesTE}, $T_E^-(-1/2,u)=\overline{T_E^+(1/2,u)}=T_E^+(1/2,u)$ there, and the first component is $-1/2$. As above, this function is strictly monotone on $(u_{\rm crit},u_{\rm fv})$ and tends to $\infty$ as $u\to u_{\rm fv}$, so that
    \begin{equation}
        \im\ab(T_E^-(-1/2,\cdot)|_{(u_{\rm crit},u_{\rm fv})})=(T_E^{\rm crit},\infty).
    \end{equation}
    Hence, $\Psi_E$ induces a bijection from $(u_{\rm crit},u_{\rm fv})$ onto $X_{-1/2}$.
    \qed
\end{proof}

For $\Omega\subset\mathbb C$, define
\begin{equation}
    \tilde\Sigma_\Omega(\beta)=\{[z]\in\tilde\Sigma(\beta)\mid \mathcal E([z])\in\Omega\},
\end{equation}
the set of solutions whose energy $\mathcal E([z])=\frac12\dot z^2+V(z)$ lies in $\Omega$.

\begin{proof}[Theorem \ref{thm:classification-euclidean}]
        Let $\beta\in\mathbb R_+$, and let $[z]\in\tilde\Sigma(\beta)$ have energy $u\in\mathbb C$, so that $-i\beta$ is a period of $z$. For $u\notin\{0,u_{\rm fv},u_{\rm top}\}$, this means
    \begin{equation}
        n\omega_1(u)+m\omega_2(u)=-i\beta
    \end{equation}
    for a unique $(n,m)\in\mathbb Z^2$ with respect to the basis $(\omega_1,\omega_2)$ fixed on $D$, where for $u\in\mathbb R_+$ we use the boundary values as in the definition of $\Psi_E$. At the critical values, one period diverges and the solution is singly periodic (Sec.~\ref{sec:periods}). By Lemma~\ref{lem:omega_expansions}, at $u=0$ and $u=u_{\rm fv}$ the remaining periods are $m\,\omega_2(u)$ with $\omega_2(u)$ real, so that these energies do not occur for $\beta\in\mathbb R_+$, while at $u=u_{\rm top}$ they are $n(\omega_1-\omega_2)$ with $\omega_1-\omega_2$ finite and purely imaginary, {\it i.e.}\ the constraint holds with $m=-n$. By Lemmas \ref{lem:reflection}, \ref{lem:omega_real_u}, and \ref{lem:omega_ineq}, $\Re\omega_2<0$ away from $0,u_{\rm fv},u_{\rm top}$. Hence, the real part of the constraint, $n\Re\omega_1+m\Re\omega_2=0$, excludes $n=0$, since then $m=0$ and $\beta=0$, and the constraint is equivalent to
    \begin{equation}
        \Psi_E(u)=\ab(-\frac{m}{n},-\frac{\beta}{n}),
    \end{equation}
    which at $u=u_{\rm top}$ holds by continuity of $\Psi_E$.

        We first consider $u\in\mathbb H$. Since the second component of $\Psi_E$ is positive, $n<0$, and for fixed $\beta$ the map $(n,m)\mapsto(-m/n,-\beta/n)$ is injective. By Lemma \ref{lem:psiE_bijection_H}, the pairs $(-m/n,-\beta/n)\in((0,1)\times \mathbb R_+)\setminus \overline{X_{1/2}}$ correspond one-to-one to points $u\in\mathbb H$, and since distinct energies give distinct solutions (the bijection $\mathcal E$), we obtain the bijection
    \begin{equation}
        \ab\{(n,m)\in\mathbb Z^2\mid n<0,\ 0<m<-n,\ \ab(n\neq -2m\ \text{or}\ \beta<2mT_E^{\rm crit})\}
        \longrightarrow \tilde\Sigma_{\mathbb H}(\beta).
    \end{equation}
    By the conjugation property in Lemma \ref{lem:propertiesTE}, $\Psi_E(\bar u)=(-r,t)$ whenever $\Psi_E(u)=(r,t)$, so Lemma \ref{lem:psiE_bijection_H} gives a bijection $\mathbb H^-\to((-1,0)\times \mathbb R_+)\setminus \overline{X_{-1/2}}$. Thus, similarly, we have
    \begin{equation}
        \ab\{(n,m)\in\mathbb Z^2\mid n<0,\ n<m<0,\ \ab(n\neq 2m\ \text{or}\ \beta<-2mT_E^{\rm crit})\}
        \longrightarrow \tilde\Sigma_{\mathbb H^-}(\beta).
    \end{equation}

     For real energies, the first component $-m/n$ of $\Psi_E(u)$ equals $0$, $\frac12$, $-\frac12$, and $1$ on the four intervals of Lemma \ref{lem:psiE_bijection_R}, respectively, and the second component $-\beta/n$ ranges over the corresponding sets there. Hence, the following bijections hold:
    \begin{align}
        \{(n,0)\in\mathbb Z^2\mid n<0\}&\longrightarrow\tilde\Sigma_{(-\infty,0)}(\beta),\\
        \{(-2m,m)\in\mathbb Z^2\mid m>0,\beta\geq 2mT_E^{\rm crit}\}
        &\longrightarrow \tilde\Sigma_{(0,u_{\rm crit}]}(\beta),\\
        \{(2m,m)\in\mathbb Z^2\mid m<0,\beta> -2mT_E^{\rm crit}\}
        &\longrightarrow \tilde\Sigma_{(u_{\rm crit},u_{\rm fv})}(\beta),\\
        \{(n,-n)\in\mathbb Z^2\mid n<0\}&\longrightarrow\tilde\Sigma_{(u_{\rm fv},\infty)}(\beta).
    \end{align}
     The energy regions $\mathbb H$, $\mathbb H^-$, $(-\infty,0)$, $(0,u_{\rm crit}]$, $(u_{\rm crit},u_{\rm fv})$, and $(u_{\rm fv},\infty)$ are disjoint and cover all energies except $0$ and $u_{\rm fv}$, which do not occur, and the corresponding label sets above are disjoint as well. Hence, these bijections combine to give
    \begin{equation}
        \ab\{(n,m)\in\mathbb Z^2\mid n<0,\ n< m\leq-n,\ \ab(n\neq 2m\ \text{or}\ \beta\neq-2mT_E^{\rm crit})\}
        \longrightarrow \tilde\Sigma(\beta).
    \end{equation}
The excluded case $n=2m$, $\beta=-2mT_E^{\rm crit}$ occurs only if $\beta=2NT_E^{\rm crit}$ with $N=-m\in\mathbb N$, and then only for $(n,m)=(-2N,-N)$. Hence, if $\beta\notin 2T_E^{\rm crit}\mathbb N$, there is a bijection
    \begin{equation}
        \mathcal M_{\rm bion}\cup\mathcal M_{\rm bounce}=\{(n,m)\in\mathbb Z^2\mid n<0,\ n<m\leq-n\}\to\tilde\Sigma(\beta),
    \end{equation}
    and if $\beta=2NT_E^{\rm crit}$ with $N\in\mathbb N$, there is a bijection
    \begin{equation}
        (\mathcal M_{\rm bion}\cup\mathcal M_{\rm bounce})\setminus\ab\{\ab(-2N,-N)\}\to\tilde\Sigma(\beta).
    \end{equation}
    \qed
\end{proof}

\subsection{Lorentzian time}\label{sec:lorentzian}
For $r\in\mathbb R$ and $u\in D$, we define
\begin{equation}
    T_L(r,u)=-\omega_2(u)-r\omega_1(u).
\end{equation}
Since $\Im T_L(r,u)=-\Im\omega_2(u)-r\Im\omega_1(u)$ and $\Im\omega_1>0$ on $D$ by Lemmas~\ref{lem:reflection}, \ref{lem:omega_real_u} and~\ref{lem:omega_ineq}, we have $\Im T_L(r,u)=0$ if and only if $r=-\Im\omega_2(u)/\Im\omega_1(u)$.
\begin{lemma}\label{lem:propertiesTL}
    $T_L$ has the following properties:
    \begin{enumerate}
        \item Ranges
        \begin{equation}
            \pi_1(\{\Im T_L=0\}_{\mathbb R\times \mathbb H})\subset(0,1),\quad\im\ab(\Re T_L|_{(0,1)\times\mathbb H})\subset\mathbb R_+,
        \end{equation}
        \item Limits: for $r\in(0,1)$ and $u\in\mathbb H$,
        \begin{equation}
            \lim_{u\to u_{\rm top}}\Re T_L(r,u)=\infty,\quad
            \lim_{|u|\to \infty}\Re T_L(r,u)=0,
        \end{equation}
        \item Conjugation: for $r\in\mathbb R$ and $u\in D$,
        \begin{equation}
            \overline{T_L(r,u)}=T_L(-r,\bar u).
        \end{equation}
    \end{enumerate}
\end{lemma}
\begin{proof}
    By Lemma~\ref{lem:omega_ineq}, $\Im\omega_1>-\Im\omega_2>0$ and $\Re\omega_1,\Re\omega_2<0$ on $\mathbb H$, which gives the first property. The second follows from Lemmas~\ref{lem:omega_expansions} and~\ref{lem:omega_u_infty}, and the third from Lemma~\ref{lem:reflection}.
    \qed
\end{proof}

Define the map
\begin{equation}
    \Psi_L(u)=\ab(-\frac{\Im\omega_2(u)}{\Im\omega_1(u)},T_L\ab(-\frac{\Im\omega_2(u)}{\Im\omega_1(u)},u))
\end{equation}
on $D$, and extend it to $u\in[0,\infty)\setminus\{u_{\rm top}\}$ by $\Psi_L(u)=\lim_{\delta\searrow0}\Psi_L(u+i\delta)$.

\begin{lemma}\label{lem:psiL_bijection}
    The map $\Psi_L$ induces the following bijections:
    \begin{align}
        \mathbb H&\longrightarrow(0,1)\times \mathbb R_+,\\
        (-\infty,u_{\rm top})&\longrightarrow \{0\}\times\mathbb R_+,\\
        (u_{\rm top},\infty)&\longrightarrow\{1\}\times\mathbb R_+.
    \end{align}
\end{lemma}
\begin{proof}
    The proof follows that of Lemmas~\ref{lem:N_for_TE}--\ref{lem:psiE_bijection_R}, with $-\Im\omega_2/\Im\omega_1$ in place of $\Re\omega_1/\Re\omega_2$, and is simpler, since there is no exceptional value of $r$. On $\partial\Omega_k^{\rm arc}$, Lemma~\ref{lem:omega_u_infty} gives $-\Im\omega_2/\Im\omega_1=\cot\frac{\theta+\pi}{4}+\order(k^{-1/2})$ with $\theta=\arg u$, as in the Euclidean case. On the real axis, this ratio equals $0$ on $(-\infty,u_{\rm top})$ and $1$ on $(u_{\rm top},\infty)$ by Lemma~\ref{lem:omega_real_u} (by continuity also at $u=0,u_{\rm fv}$, by Lemma~\ref{lem:omega_expansions}), while near $u_{\rm top}$, Lemma~\ref{lem:omega_expansions} gives $\frac{\pi-\theta}{\pi+\theta}+\order(k^{-1/2}\ln k)$ with $\theta=\arg(u-u_{\rm top})$, where the leading term is strictly decreasing in $\theta$ and the error comes from the $\order(|u-u_{\rm top}|\ln|u-u_{\rm top}|)$ remainders for $|u-u_{\rm top}|<k^{-1/2}$. Hence, for $r\in(0,1)$ and large $k$, the level set of $\Im T_L(r,\cdot)$ meets $\partial\Omega_k$ in exactly two points, one on $\partial\Omega_k^{\rm arc}$ and one just above $u_{\rm top}$, at which $\Im T_L(r,\cdot)$ changes sign, and the argument of Lemma~\ref{lem:single_arc_E} shows that it is a single arc from $u_{\rm top}$ to $\infty$ on which $\pdv{T_L}{u}(r,\cdot)\neq0$. As in Lemma~\ref{lem:psiE_bijection_H}, $T_L(r,\cdot)$ is positive and strictly monotone along this arc, and tends to $\infty$ at $u_{\rm top}$ and to $0$ at $\infty$ by Lemma~\ref{lem:propertiesTL}, which gives the bijection on $\mathbb H$.

    On $(-\infty,u_{\rm top})$, the first component is $0$ and $T_L(0,u)=-\omega_2^+(u)>0$ by Lemma~\ref{lem:omega_real_u}, and $T_L(0,\cdot)$ is continuous also at $0$ and $u_{\rm fv}$, where $\omega_2$ stays finite by Lemma~\ref{lem:omega_expansions}. On $(u_{\rm top},\infty)$, the first component is $1$ and $T_L(1,u)=-2\Re\omega_1^+(u)>0$, since $\omega_1^+=\overline{\omega_2^+}$ there by Lemma~\ref{lem:omega_real_u}. As in Lemma~\ref{lem:psiE_bijection_R}, both are strictly monotone, since a zero of the derivative would produce half-arcs of the level set in $\mathbb H$, and both tend to $\infty$ at $u_{\rm top}$ and to $0$ at $\mp\infty$ by Lemmas~\ref{lem:omega_expansions} and~\ref{lem:omega_u_infty}, which gives the bijections onto $\{0\}\times\mathbb R_+$ and $\{1\}\times\mathbb R_+$.
    \qed
\end{proof}

\begin{proof}[Theorem \ref{thm:classification-lorentzian}]
    Let $T\in\mathbb R_+$, and let $[z]\in\tilde\Sigma(iT)$ have energy $u\in\mathbb C$, so that $T$ is a period of $z$. As in the proof of Theorem~\ref{thm:classification-euclidean}, for $u\notin\{0,u_{\rm fv},u_{\rm top}\}$, this means $n\omega_1(u)+m\omega_2(u)=T$ for a unique $(n,m)\in\mathbb Z^2$, with the boundary values from $\mathbb H$ on $\mathbb R_+$. At $u=0$ and $u=u_{\rm fv}$, the periods are $m\,\omega_2(u)$, {\it i.e.}\ the constraint holds with $n=0$, and $\Psi_L$ is continuous there, while at $u=u_{\rm top}$, the periods $n(\omega_1-\omega_2)$ are purely imaginary, so that $u_{\rm top}$ does not occur (Lemma~\ref{lem:omega_expansions}). Since $\Im\omega_1>0$ away from $0,u_{\rm fv},u_{\rm top}$ by Lemmas~\ref{lem:reflection}, \ref{lem:omega_real_u}, and~\ref{lem:omega_ineq}, the imaginary part of the constraint excludes $m=0$, and the constraint is equivalent to
    \begin{equation}
        \Psi_L(u)=\ab(\frac{n}{m},-\frac{T}{m}),
    \end{equation}
    with $m<0$, since the second component is positive. By Lemma~\ref{lem:psiL_bijection} and the conjugation property $\Psi_L(\bar u)=(-r,t)$ for $\Psi_L(u)=(r,t)$ in Lemma~\ref{lem:propertiesTL}, we obtain, as in the Euclidean case, the bijections
    \begin{align}
        \{(n,m)\in\mathbb Z^2\mid m<0,\ m<n<0\}&\longrightarrow\tilde\Sigma_{\mathbb H}(iT),\\
        \{(n,m)\in\mathbb Z^2\mid m<0,\ 0<n<-m\}&\longrightarrow\tilde\Sigma_{\mathbb H^-}(iT),\\
        \{(0,m)\in\mathbb Z^2\mid m<0\}&\longrightarrow\tilde\Sigma_{(-\infty,u_{\rm top})}(iT),\\
        \{(m,m)\in\mathbb Z^2\mid m<0\}&\longrightarrow\tilde\Sigma_{(u_{\rm top},\infty)}(iT).
    \end{align}
        For $\alpha=0$, the energy $u=0$ lies in $(-\infty,u_{\rm top})$ and is attained for the label $(0,-N)$ if $T=4\pi N$, $N\in\mathbb N$, since $\omega_2(0)=-4\pi$ (Lemma~\ref{lem:omega_expansions}). Since $\mathcal E^{-1}(0)$ consists of the two classes of the kink and the anti-kink (Section~\ref{sec:periods}), this label then corresponds to two elements of $\tilde\Sigma_{(-\infty,u_{\rm top})}(iT)$, while the third correspondence is bijective otherwise.
    The energy regions are disjoint and cover all energies except $u_{\rm top}$, and the label sets are disjoint, so these bijections combine to a bijection
    \begin{equation}
        \mathcal M_{\rm osc}=\{(n,m)\in\mathbb Z^2\mid m<0,\ m\leq n<-m\}\longrightarrow\tilde\Sigma(iT),
    \end{equation}
    except for $\alpha=0$ and $T\in4\pi\mathbb N$, where the label $(0,-T/4\pi)$ corresponds to the two classes of the kink and the anti-kink.
    \qed
\end{proof}

\section{Discussion}\label{sec:discussion}
Let us discuss the physical implications of our results for the intersection numbers in Euclidean time.
Our numerical results in Fig.~\ref{fig:bion-bounce} suggest that the Lefschetz thimble attached to the complex bion labeled by $(n,m)=(-1,0)$ does not contribute to the Euclidean partition function.
On the other hand, the importance of correlated instanton--anti-instanton pairs in the semiclassical expansion of the ground-state energy has long been
recognized in quantum mechanics~\cite{Bogomolny:1980,ZinnJustin:1981,BalitskyYung:1986}.
In the case of the tilted double well potential, such a contribution has been interpreted in terms of the complex bion~\cite{arXiv:1510.03435}.
How can we reconcile this expectation with our numerical results?

To make this question more concrete, let us consider the semiclassical limit $\hbar\to0$ with $p:=\alpha/(128\hbar)>0$ held fixed, as in Appendix~\ref{app:bion}.
In this limit, the leading-order potential is symmetric and admits instanton solutions interpolating between the two degenerate minima.
Since the partition function is defined with periodic boundary conditions, the simplest tunnelling process consists of an instanton and an anti-instanton.
The integration over the overall translation of a correlated instanton--anti-instanton pair gives rise to a factor of $\beta$.
Such a pair therefore gives rise to a contribution to $\log Z$ proportional to $\beta$ at large $\beta$, leading to a non-perturbative correction to the ground-state energy with the exponential factor $e^{-2S_I/\hbar}$, where $S_I=1/48$ is the single-instanton action in the symmetric double well~\cite{Bogomolny:1980,ZinnJustin:1981,BalitskyYung:1986,Aoyama:1998nt}.

An interesting observation made by \cite{arXiv:1510.03435} is that the semiclassical weight of a correlated instanton--anti-instanton pair can be understood in terms of an exact complex saddle of the Euclidean path integral, namely the complex bion.
Indeed, in the limit $\beta\to\infty$, the Euclidean action of the complex bion satisfies
\begin{equation}
 \lim_{\hbar\to0}\operatorname{Re}S_{E,\mathrm{cb}}^\pm
 =2S_I,
 \qquad
 \operatorname{Im}\frac{S_{E,\mathrm{cb}}^\pm}{\hbar}
 =\pm\pi p.
\end{equation}
The real part accounts for the expected exponential suppression, while the imaginary part gives rise to the phase factor $e^{\mp i\pi p}$.
For integer $p$, this phase factor reduces to $(-1)^p$, corresponding to the hidden topological angle of the complex bion~\cite{arXiv:1502.06624,arXiv:1510.03435}, which plays a crucial role in determining the sign of the non-perturbative correction to the ground-state energy.\footnote{
A particularly illustrative example is supersymmetric quantum mechanics, corresponding to $p=1$. With the supersymmetric normalization of the energy, the ground-state energy vanishes to all orders in perturbation theory but is strictly positive due to spontaneous supersymmetry breaking~\cite{Witten:1981nf,SalomonsonVanHolten:1982}. The hidden topological angle is essential for reproducing the correct sign of the ground-state energy~\cite{arXiv:1510.03435}.
}
If the vanishing intersection number of the complex bion observed in Fig.~\ref{fig:bion-bounce} persists in the semiclassical limit, both the exponential suppression and the phase must somehow be reproduced by the thimbles attached to other saddle points.

A possible resolution of this apparent puzzle was suggested by Behtash et al.~\cite{Behtash:2018voa} in their study of sine-Gordon quantum mechanics with fermions.
They showed that the complex bion amplitude can arise from the tail of the quasi-zero-mode (QZM) thimble attached to a critical point at infinity, corresponding to an infinitely separated instanton--anti-instanton pair.
In Appendix~\ref{app:bion}, we apply the same argument to the tilted double well potential.
We find that the tail of the QZM thimble associated with the real periodic solution labeled by $(-1,1)$ in the leading-order symmetric potential reproduces both the complex separation of the constituents of the $(-1,0)$ bion and its hidden topological angle.

It would be interesting to test this mechanism from first principles in the full path integral.
An important distinction is that the tilt is treated as part of the integration measure in the QZM analysis, whereas it is included in the action defining the thimbles in our numerical analysis.
It is therefore nontrivial whether the same mechanism operates in the latter formulation.
If the thimble attached to the tilted bounce labeled by $(-1,1)$ contributes, one could look for a region on this thimble where the configurations resemble an instanton--anti-instanton pair with the complex separation predicted in Appendix~\ref{app:bion}.
One could then examine whether integration over this region reproduces the semiclassical bion amplitude, including its hidden topological angle.
We leave this for future work.

 Let us next discuss the implications of our results in real time. As mentioned in the introduction, it has been argued that the bounce, analytically continued to complex time, continues to contribute to the partition function until the time becomes real~\cite{Turok:2013dfa,Cherman:2014sba,Tanizaki:2014xba,Bramberger:2016yog,Ai:2019fri}. In our framework, this continuation corresponds to following the label $(-1,1)$ from the Euclidean locus of the bounce to the Lorentzian locus of $(-1,-1)$ for $u>u_{\rm top}$, as shown in the right panels of Figs.~\ref{fig:regions23} and~\ref{fig:A0regions23}. In real time, our method captures the expected result: the real Lorentzian saddle $(-1,-1)$ has $|n_\sigma|=1$ for all lattice sizes for $\alpha=0.3$, and for $L=20$ for $\alpha=0$, in agreement with the general argument of Ref.~\cite{Tanizaki:2014xba}. In Euclidean time, the neighbourhood of the bounce has $|n_\sigma|=1$ at large Euclidean period for the symmetric double well, so that both ends of the continuation contribute.
Moreover, the real-time saddle differs qualitatively from the bounce: it is a real periodic solution with energy above the top of the barrier, and as $T\to\infty$ its energy approaches $u_{\rm top}$, so that it spends most of its time near the top of the barrier, $z_{\rm top}$ (Section~\ref{sec:mainresults}). Whether and how the vacuum decay rate can be extracted from this real-time contribution therefore requires a separate analysis, which we leave for future work.

\section{Summary}\label{sec:summary}
We studied the saddle points of the partition function $Z(\beta)$ of quantum mechanics with a tilted double-well potential for complex $\beta$, together with their intersection numbers.

On the analytic side, we obtained a complete classification of the periodic solutions. Every non-constant solution is determined, up to shifts, by its energy $u$, except for the kink and the anti-kink at $u=0$ for $\alpha=0$, and is an elliptic function whose periods $\omega_1,\omega_2$ we expressed explicitly in terms of complete elliptic integrals on $D=\mathbb C\setminus[0,\infty)$. Labelling a solution by the integers $(n,m)$ with $n\omega_1+m\omega_2=-i\beta$, the solution locus decomposes into sections $\Gamma_{(n,m)}$, which are glued along the real energy axis by the monodromies $T^{-1}$, $T^{-2}$ and $S$ around $u=0$, $u_{\rm fv}$ and $u_{\rm top}$. As a consequence, solutions can be continued into each other in complex $\beta$ if and only if their labels have the same $\gcd(n,m)$, with an additional parity invariant for the symmetric double well. For Euclidean time, the solutions are in bijection with the labels in $\mathcal M_{\rm bion}\cup\mathcal M_{\rm bounce}$, except for a single label at $\beta\in2T_E^{\rm crit}\mathbb N$, and for Lorentzian time with the labels in $\mathcal M_{\rm osc}$, except for a single label at $T\in4\pi\mathbb N$ for $\alpha=0$. The labels have a direct physical interpretation: at large Euclidean period, $|n|$ counts the tunnelling events, which are bions or bounces depending on whether the energy approaches the true or the false vacuum, whereas at large Lorentzian period, $|n|+|m|$ counts the long stretches near the top of the barrier.

On the numerical side, we computed the intersection numbers of the discretized saddles with an improved multiple-shooting method for $\alpha=0$, $0.3$ and $0.6$ and up to $L=25$ lattice sites. The results agree with the general constraints that complex saddles do not contribute in Euclidean time and that real non-degenerate saddles contribute in Lorentzian time. In particular, the single complex bion $(-1,0)$ and the bion--conjugate-bion pair $(-2,\pm1)$ do not contribute to the Euclidean partition function. The bounce contributes to the Euclidean partition function at large Euclidean period in the symmetric double well, and its analytic continuation to real time, the real Lorentzian saddle $(-1,-1)$, contributes to the Lorentzian one for all values of $\alpha$. For the conjugate Lorentzian pair $(\mp1,-2)$, only one member contributes. In the tilted double well, the regions with $|n_\sigma|=1$ and $n_\sigma=0$ are separated by Stokes lines, which lie at approximately the same positions for different $L$ and approach fixed values of $\arg\beta$ as $|\beta|$ grows, in support of the two conjectures in Section~\ref{sec:intersection-results}. In the semiclassical limit, we showed that the amplitude of the bion, including its complex separation and hidden topological angle, is reproduced by the tail of the quasi-zero-mode thimble of the real instanton--anti-instanton saddle, attached to a critical point at infinity.

Several questions remain open. First, the convergence of the multiple-shooting method decreases with the number of variables, so that the continuum limit of the intersection numbers requires larger lattices and further improvements of the method, as well as a proof of the conjectures. Second, it remains to be tested in the full discretized path integral whether the bion amplitude arises from the thimble of the bounce, as suggested by the quasi-zero-mode analysis. Third, the real-time continuation of the bounce contributes, but it is a solution near the top of the barrier rather than a tunnelling solution, and how the decay rate is encoded in this real-time contribution remains to be understood. Finally, it would be interesting to extend the analysis to field theories and to gravitational settings, where the Euclidean approach is problematic.

\section*{Acknowledgements}
M. H. is supported by JST CREST Grant Number JPMJCR24I3, JSPS KAKENHI Grant Number JP22H01222 and the Royal Society grants ICA/R2/242058 and IEC/R3/243103.
Y.S. is supported by the Slovenian Research Agency under the research grant J1-4389. K.T. is supported by the Slovenian Research Agency (research core funding No. P1-0035).

\section*{Data availability}
The numerical data shown in the figures were generated with the improved multiple-shooting method described in Appendix~\ref{apx:shooting}. The data and the code are available from the corresponding author upon reasonable request. 

\section*{Conflict of interest}
The authors declare no competing interests.
\appendix

\section{Improved multiple shooting method}\label{apx:shooting}
Let us consider the Lefschetz-thimble decomposition of the following $L$-dimensional oscillatory integral:
\begin{equation}
    \int_{\mathbb R^L} e^{\mathcal I(x_0,\cdots,x_{L-1})}\odif[L]{x}=\sum_\sigma n_\sigma\int_{\mathcal J_\sigma} e^{\mathcal I(z_0,\cdots,z_{L-1})}\odif[L]{z}.
\end{equation}
Several methods have been proposed for determining the intersection numbers $n_\sigma$ directly when the number of variables is small \cite{Feldbrugge:2019fjs,shanin2025,Weber:2025gdd}.
However, this determination has traditionally been regarded as considerably difficult for three or more variables.
In Ref.~\cite{Shoji:2025riv}, a multiple-shooting method was proposed and shown to determine intersection numbers for systems of up to 20 variables. The method tests whether an upward-flow solution,
\begin{equation}
    \frac{\partial z_i}{\partial s}=\overline{\frac{\partial\mathcal I}{\partial z_i}},
\end{equation}
exists that connects a saddle point to a point on the original integration cycle $\mathbb R^L$.

Using $X=(\Re z_0,\cdots,\Re z_{L-1},\Im z_0,\cdots,\Im z_{L-1})$, the flow equation becomes
\begin{equation}
    \pdv{X}{s}=\frac{1}{\ab|\pdv{\mathcal I}{z}|}
    \begin{pmatrix}
        \Re\pdv{\mathcal I}{z}\\
        -\Im\pdv{\mathcal I}{z}
    \end{pmatrix},
\end{equation}
and is supplemented by the boundary conditions
\begin{align}
    |X(0)-X_\sigma|-\delta r&=0,\\
    (W^-)^t(X(0)-X_\sigma)&=0,\\
    (0_{L\times L}~1_{L\times L})X(s_f)&=0.
\end{align}
Here, $X_\sigma$ denotes the saddle point, and each column of $W^-$ is an eigenvector of the Hessian at the saddle point associated with a negative eigenvalue. The columns of $W^+$ are defined similarly for positive eigenvalues.
This boundary-value problem is solved efficiently using the multiple-shooting method.

The authors of Ref.~\cite{Shoji:2025riv} identified a maximum number of variables $L$ for each saddle point. Beyond this limit, the Jacobian used in Newton's method becomes increasingly hierarchical, making its stable inversion difficult.
We find that the Jacobian condition number deteriorates near the saddle point because the Hessian of $\mathcal I$ contains increasingly high-momentum modes as $L$ increases.

We therefore present an improved version of the multiple-shooting method introduced in Ref.~\cite{Shoji:2025riv}.
The flow near the saddle point is addressed separately to improve the condition number.

We introduce $B$ concentric shells centered at the saddle point, with radii $0<r_0<r_1<\cdots<r_{B-1}$. We choose $r_{B-1}$ sufficiently small that the desired solution crosses each shell exactly once.

For each shell $r_b<|X-X_\sigma|<r_{b+1}$, with $b=0,\ldots,B-2$, we construct a solution $X_b(s)$, $s\in[0,s_b]$, of the upward flow subject to the boundary conditions
\begin{align}
    |X_b(0)-X_\sigma|-r_b&=0,\\
    (W_b^-)^t(X_b(0)-X_b^{\rm inner})&=0,\\
    |X_b(s_b)-X_\sigma|-r_{b+1}&=0,\label{eq:final_cond1}\\
    (P_{b+1} W^+_{b+1})^t(X_b(s_b)-X_b^{\rm outer})&=0,\label{eq:final_cond2}
\end{align}
where
\begin{align}
    W_0^\pm&=W^\pm,\\
    W_{b+1}^\pm&=\pdv{X_b(s_b)}{X_b(0)}W_b^\pm,\\
    P_{b+1}&=1_{2L\times 2L}-\frac{X'_b(s_b)(X'_b(s_b))^t}{|X'_b(s_b)|^2},\\
    X_b^{\rm inner}&=\begin{cases}
        X_\sigma&(b=0),\\
        \xi_bX_{b-1}(s_{b-1})+(1-\xi_b)X_\sigma&(b>0),
    \end{cases}\\
    X_b^{\rm outer}&= X_{b+1}(0).
\end{align}
The parameter $\xi_b\in[0,1]$ controls the coupling between neighboring shells.

For $r_{B-1}<|X-X_\sigma|$, we replace conditions \eqref{eq:final_cond1} and \eqref{eq:final_cond2} with
\begin{align}
    (0_{L\times L}~1_{L\times L})X_{B-1}(s_{B-1})&=0.
\end{align}

For sufficiently small $r_{B-1}$, this system is equivalent to the original problem.
We solve the coupled system using Newton's method, evaluating $W_b^\pm$, $P_b$, $X_b^{\rm inner}$, and $X_b^{\rm outer}$ from the previous Newton iteration.
This allows us to compute the Jacobian for each shell independently and significantly reduces the ill-conditioning of the resulting Jacobian.
In addition, we initialize $\xi_b=0$ and gradually increase each $\xi_b$, proceeding from larger to smaller values of $b$, until $\xi_b=1$. This continuation procedure improves convergence.

Since the method tests whether such an upward flow line exists, we assign $|n_\sigma|=1$ if Newton's method converges, and $n_\sigma=0$ otherwise, so that $n_\sigma=0$ only indicates that no such flow line was found.

\section{The bion contribution and a critical point at infinity in the tilted double well}
\label{app:bion}
In this appendix, we discuss how a bion amplitude can arise even if the corresponding saddle, labeled by $(n,m)=(-1,0)$,
has zero intersection number in the full path integral.
In the case of the sine-Gordon potential, Behtash et al.~\cite{Behtash:2018voa} recovered the complex bion amplitude from the tail of the quasi-zero-mode (QZM) thimble attached to a critical point at infinity.
Here we investigate the same mechanism in the tilted double well potential.
In the semiclassical limit considered below, the leading-order potential is symmetric, and the real periodic solution labeled by $(n,m)=(-1,1)$ approaches an infinitely separated instanton--anti-instanton pair as $\beta\to\infty$.
We evaluate the integral over the instanton--anti-instanton separation along the associated QZM thimble.

We work in Euclidean time $t=-i\tau$, where $\tau$ parametrizes a circle of circumference $\beta$.
We restore $\hbar$ in the path-integral weight $e^{-S_E/\hbar}$, where $S_E$ is the Euclidean action.
Introducing the parameter $p:=\alpha/(128\hbar)$, we rewrite the potential in Eq.~\eqref{eq:potential} as
\begin{equation}
 V(x)=\frac12 x^2\left(x-\frac12\right)^2
 +2p\hbar x^2.
 \label{eq:dw-qzm-potential}
\end{equation}
In a system with $N_f$ fermions, $p=2k-N_f$, where $k$ is the fermion number.\footnote{
The normalization of $p$ is chosen to match that of~\cite{arXiv:1510.03435}.
Indeed, the shift $y=x-1/4$ brings the potential to the form (up to an additive constant)
\[
 V(x)=\frac12(y^2-a^2)^2+p\hbar y , \qquad  a=\frac14\sqrt{1-32p\hbar},
\]
where $\hbar$ corresponds to $g$ in their notation.
}
Here we allow $p$ to take arbitrary positive real values and consider the semiclassical limit $\hbar\to0$ with $p$ held fixed.

Let us consider a well-separated instanton--anti-instanton pair on the circle.
We denote the separation between the instanton and the anti-instanton by $\ell$.
The configuration $x(\tau)$ stays near the false vacuum for most of the interval of length $\ell$ between the instanton and the anti-instanton, and near the true vacuum for most of the remaining interval of length $\beta-\ell$.
The overall translation of the pair is an exact zero mode, while the relative separation $\ell$ is a quasi-zero mode~\cite{arXiv:1510.03435,Behtash:2018voa}.

We are interested in the contribution of a correlated instanton–anti-instanton pair to the partition function.
Integration over the overall translation gives a factor of $\beta$.
Omitting this and other $\ell$-independent factors, we are left with the following formal integral over the QZM,
\begin{equation}
 \mathcal{I}(p,\hbar;\beta)
 :=\int_0^\beta d\ell\,
 e^{-\frac{S_{\rm QZM}(\ell)}{\hbar}},
 \label{eq:QZMintegral}
\end{equation}
where $S_{\rm QZM}(\ell)$ denotes the $\ell$-dependent part of the Euclidean action.

To obtain an explicit expression for $S_{\rm QZM}(\ell)$, we assume that both $\ell$ and $\beta-\ell$ are much larger than the instanton width, defined as 
$1/\sqrt{V''(0)}|_{\alpha=0}=2$.\footnote{
The instanton width can also be read off from the period $\omega_2$ introduced in Sec.~\ref{sec:periods}.
Indeed, for $\alpha=0$, it follows directly from \eqref{eq:omega2_symmetric}
that
\[
 \lim_{u\to0^-}\omega_2(u)
 =-\frac{2\pi}{\sqrt{V''(0)}}=-4\pi.
\]
}
In this regime, retaining the leading $\ell$-dependent contributions to the Euclidean action from the instanton--anti-instanton interaction and the tilt, the QZM action is given by~\cite{Aoyama:1998nt,Sueishi:2019xcj},
\begin{equation}
 S_{\rm QZM}(\ell):=
 -\frac14\left(e^{-\frac{\ell}{2}}+e^{-\frac{\beta-\ell}{2}}\right)
 +\frac{p\hbar}{2}\ell.
 \label{eq:dw-qzm-action}
\end{equation}
The two exponential terms describe the attractive interaction
between the instanton and the anti-instanton along the two
arcs of the circle.
The linear term arises from the energy difference between
the two vacua,
\begin{equation}
 u_{\rm fv}=V(z_{\rm fv})-V(0)
 =\frac{p\hbar}{2}+O(\hbar^2),
\end{equation}
which gives rise to an additional contribution $u_{\rm fv}\ell$ to the Euclidean action.
We note that the QZM action takes the same form as that for the sine-Gordon potential studied in Ref.~\cite{Behtash:2018voa}.\footnote{
Indeed, the interaction potential $\mathcal V_-(\tau)$ in
Eq.~(3.6) of Ref.~\cite{Behtash:2018voa} reduces to
$S_{\rm QZM}(\ell)/\hbar$ under the replacements $\tau\to\frac{\ell}{2}$, $\beta\to\frac{\beta}{2}$ and $\frac{A}{g}\to\frac{1}{4\hbar}$.
The exponential dependence of the leading instanton--anti-instanton interaction on $\ell$ is universal for potentials with classically degenerate quadratic minima.
The decay rate is determined by the curvature of the potential at the corresponding minimum, while the prefactor depends on the amplitude of the instanton tail and hence on the detailed shape of the potential~\cite{arXiv:quant-ph/0501136,arXiv:1510.03435}.
Higher order fluctuation corrections to the complex bion amplitude also differ between the two potentials~\cite{arXiv:1609.06198}.
}
We can therefore follow the same argument as in Ref.~\cite{Behtash:2018voa} to recover the complex bion amplitude from the tail of the QZM thimble.
To be self-contained, we briefly review the argument below in our conventions.

Since we take the semiclassical limit with $p$ fixed, the tilt contributes an $\hbar$-independent factor
$e^{-p\ell/2}$ to the integrand.
Following Behtash et al.~\cite{Behtash:2018voa}, we treat this factor as part of the integration measure and define the QZM thimble using the $\hbar$-independent part of $S_{\rm QZM}(\ell)$.
The $\hbar$-independent part of the QZM action has a unique real critical point at
\begin{equation}
 \ell_0=\frac{\beta}{2}.
 \label{eq:dw-qzm-critical-point}
\end{equation}
This critical point corresponds to the real periodic solution labeled by $(n,m)=(-1,1)$ in the symmetric double well case ($\alpha=0$).\footnote{
Indeed, the two turning points of this solution are related
by the reflection symmetry $x\to 1/2-x$ of the potential.
Since it takes half a period to travel from one turning point to the other, the uniqueness of the solution to the initial value problem implies $x(\tau+\beta/2)=\frac12-x(\tau)$.
Thus, identifying the centers of the instanton and the anti-instanton with the two crossings of $x=1/4$, we find that their separation is precisely $\beta/2$.
}
In the $\beta\to\infty$ limit, the instanton and the anti-instanton become infinitely separated and their interaction vanishes, giving rise to a critical point at infinity.

Let us now return to the integral in Eq.~\eqref{eq:QZMintegral}.
Introducing the shifted variable $\xi:=(\ell-\ell_0)/2$, we rewrite the integrand as
\begin{equation}
 e^{-\frac{S_{\rm QZM}(\ell)}{\hbar}}
 =
 \exp\left[
 \frac{e^{-\beta /4}}{2\hbar}\cosh\xi
 \right]
 e^{-p\left( \xi +\frac{\beta}{4} \right)}.
 \label{eq:dw-qzm-integrand}
\end{equation}
For real positive $\hbar$, the first factor increases as we move away from the critical point $\xi=0$ along the real axis.
This reflects the attractive interaction between the instanton and the anti-instanton.
Consequently, a naive evaluation of the integral along the real axis would be dominated, in the semiclassical limit, by the region where the well-separated-pair approximation breaks down.
To isolate the contribution associated with the critical point $\xi=0$, we complexify $\xi$ and consider the integral along the corresponding Lefschetz thimble.

For real positive $\hbar$, the steepest descent paths emanating from $\xi=0$ extend along the imaginary axis and connect to the neighboring critical points $\xi=\pm i\pi$, as is readily seen from $\cosh(iy)=\cos y$.
We are therefore on a Stokes line.
To resolve this ambiguity, we introduce a small phase in $\hbar$ and denote by $\mathcal C^\pm$ the QZM thimbles obtained in the limits $\arg\hbar\to 0_\pm$, respectively.
We then consider the thimble integral
\begin{equation}
 \mathcal I_\pm(p,\hbar;\beta)
 :=2e^{-\frac{p\beta}{4}}
 \int_{\mathcal C^\pm}d\xi\,
 \exp\left[
 \frac{e^{-\beta /4}}{2\hbar}\cosh\xi-p\xi
 \right].
 \label{eq:QZM-thimble}
\end{equation}
The QZM thimbles $\mathcal C^\pm$ consist of three segments~\cite{Behtash:2018voa},
\begin{equation}
 \mathcal C^\pm
 =\gamma_1^\pm\cup\gamma_2^\pm\cup\gamma_3^\pm,
\end{equation}
where
\begin{equation}
 \begin{aligned}
  \gamma_1^\pm &: \quad
  -\infty\pm i\pi\ \longrightarrow\ \pm i\pi,\\
  \gamma_2^\pm &: \quad
  \pm i\pi\ \longrightarrow\ \mp i\pi,\\
  \gamma_3^\pm &: \quad
  \mp i\pi\ \longrightarrow\ +\infty\mp i\pi.
 \end{aligned}
 \label{eq:QZM-contour}
\end{equation}
Let us examine the contribution from each segment in the limit $\beta\to\infty$ at fixed $\hbar$.
Since the integrand in Eq.~\eqref{eq:QZM-thimble} remains bounded on $\gamma_2^\pm$, the contribution from this segment, which contains the critical point $\xi=0$, is exponentially suppressed by the overall factor $e^{-p\beta/4}$.
The contribution from $\gamma_3^\pm$ is similarly suppressed since the absolute value of the integrand is bounded by $e^{-p\,{\rm Re}\,\xi}$.
On $\gamma_1^\pm$, however, the factor $e^{-p\xi}$ grows exponentially as ${\rm Re}\,\xi\to-\infty$ and can compensate for the overall suppression.
Thus, only the tail $\gamma_1^\pm$ can give a nonvanishing contribution in the limit $\beta\to\infty$.

To evaluate the contribution from $\gamma_1^\pm$, we parametrize the contour as
\begin{equation}
 \xi=r-\frac{\beta}{4}\pm i\pi,
 \qquad -\infty<r\leq\frac{\beta}{4}.
\end{equation}
Substituting this into Eq.~\eqref{eq:QZM-thimble}, we obtain
\begin{equation}
 \begin{aligned}
 \mathcal I_\pm(p,\hbar;\beta)
 &=2e^{\mp i\pi p}
 \int_{-\infty}^{\beta/4}dr\,
 \exp\left[
 -\frac{1}{4\hbar}
 \left(e^{-r}+e^{r-\frac{\beta}{2}}\right)-pr
 \right] +O(e^{-\frac{p\beta}{4}}).
 \end{aligned}
\end{equation}
Taking the limit $\beta\to\infty$, we find
\begin{equation}
 \begin{aligned}
 \lim_{\beta\to\infty}\mathcal I_\pm(p,\hbar;\beta)
 &=2e^{\mp i\pi p}
 \int_{-\infty}^{\infty}dr\,
 \exp\left[-\frac{e^{-r}}{4\hbar}-pr\right]\\
 &=2e^{\mp i\pi p}(4\hbar)^p
 \int_0^\infty ds\,s^{p-1}e^{-s}\\
 &=2e^{\mp i\pi p}(4\hbar)^p\Gamma(p) ,
 \end{aligned}
 \label{eq:QZM-result}
\end{equation}
where we made a change of variable as $s=e^{-r}/(4\hbar)$ in the second line.
This result agrees with that obtained by applying the Bogomolny--Zinn-Justin (BZJ) prescription \cite{Bogomolny:1980,ZinnJustin:1981} to the QZM integral~\cite{arXiv:1510.03435,Behtash:2018voa}.\footnote{
In the BZJ prescription, one first analytically continues $\hbar$ to negative values at fixed $p$, rendering the instanton--anti-instanton interaction repulsive. In our case, evaluating the integral and discarding exponentially small terms as $\hbar\to 0_-$ yields $2(-4\hbar)^p\Gamma(p)$. Analytically continuing back to positive $\hbar$ through the upper or lower half-plane gives rise to the phase factor $e^{\mp i\pi p}$, respectively.
}
In the present approach, both the magnitude and the phase of this contribution arise from the tail of the QZM thimble attached to a critical point at infinity.

Let us now examine which region of the QZM thimble gives rise to this contribution.
The integrand of the $r$-integral in Eq.~\eqref{eq:QZM-result} attains its maximum at
\begin{equation}
 r_*=\log\frac{1}{4p\hbar}.
\end{equation}
Since $\ell=2r\pm 2\pi i$ along $\gamma_1^\pm$, this corresponds to the complex separation
\begin{equation}
 \ell_*^\pm
 =2\log\frac{1}{4p\hbar}\pm 2\pi i
 =2\log\frac{32}{\alpha}\pm 2\pi i.
 \label{eq:QZM-bion-separation}
\end{equation}
Let us compare this result with the exact complex bion solution labeled by $(n,m)=(-1,0)$.
In the limit $\beta\to\infty$, the complex bion solution can be expressed as a superposition of a kink and an anti-kink with a complex separation~\cite{arXiv:1510.03435}.
In our conventions, this separation is given by
\begin{equation}
 \begin{aligned}
 \ell_{\rm cb}^\pm
 &=\frac{4}{\sqrt{1+\alpha/8}}
 \left(
 \operatorname{arsinh}\sqrt{\frac{8}{\alpha}}
 \pm\frac{i\pi}{2}
 \right)
 =2\log\frac{32}{\alpha}\pm 2\pi i
 +O\left(\alpha\log\frac{1}{\alpha}\right),
 \end{aligned}
 \label{eq:exact-bion-separation}
\end{equation}
which agrees with $\ell_*^\pm$ in
Eq.~\eqref{eq:QZM-bion-separation}
in the semiclassical limit.
Furthermore, the imaginary part of the complex bion action is given by~\cite{arXiv:1510.03435}
\begin{equation}
 \operatorname{Im}\frac{S_{E,\rm cb}^\pm}{\hbar}
 =\pm\pi p,
 \label{eq:bion-HTA}
\end{equation}
which precisely accounts for the phase factor $e^{\mp i\pi p}$ in Eq.~\eqref{eq:QZM-result}.
For integer $p$, this phase factor reduces to $(-1)^p$, corresponding to the hidden topological angle of the complex bion~\cite{arXiv:1510.03435,Behtash:2018voa}.
It is remarkable that the hidden topological angle is reproduced by the tail of the QZM thimble attached to a real critical point.
Thus, the tail of the QZM thimble associated with the $(-1,1)$ solution in the symmetric double well reproduces the complex separation and the hidden
topological angle of the $(-1,0)$ bion in the tilted double well.

\section{Intersection numbers of real and complex saddles}\label{apx:real-complex}
Let $I$ denote the exponent of the integrand, {\it i.e.}\ $I=-S_E$ for $\beta\in\mathbb R_+$ and $I=iS_L$ for $\beta\in i\mathbb R_+$, where $S_E$ and $S_L$ are real on $\mathbb R^L$. We consider the upward flow
\begin{equation}\label{eq:upward_flow}
   \pdv{z}{s}=\overline{\pdv{I}{z}},
\end{equation}
along which $\Re I$ increases and $\Im I$ is constant. The upward flow manifold $\mathcal K_\sigma$ consists of the points $z(0)$ of the solutions with $z(s)\to z_\sigma$ as $s\to-\infty$. Near a non-degenerate saddle, $z=z_\sigma+\Delta z$, Eq.~\eqref{eq:upward_flow} becomes
\begin{equation}
   \pdv{\Delta z}{s}=\overline{H\Delta z},
\end{equation}
where $H$ is the Hessian of $I$ at $z_\sigma$. As a real-linear map on $\mathbb C^L\simeq\mathbb R^{2L}$, $\Delta z\mapsto\overline{H\Delta z}$ is symmetric with $L$ positive and $L$ negative eigenvalues. The eigenvectors with positive eigenvalues span the tangent space $T\mathcal K_\sigma$ of $\mathcal K_\sigma$ at $z_\sigma$, and those with negative eigenvalues span $T\mathcal J_\sigma$.

\paragraph{Euclidean time.} For $\beta\in\mathbb R_+$, $\partial I/\partial z$ is real on $\mathbb R^L$, so that, by uniqueness of solutions, the flow preserves $\mathbb R^L$. If $p\in\mathbb R^L\cap\mathcal K_\sigma$, the flow line through $p$ therefore stays in $\mathbb R^L$ and tends to $z_\sigma$ as $s\to-\infty$, so that $z_\sigma\in\mathbb R^L$. Hence, complex saddles satisfy $\mathbb R^L\cap\mathcal K_\sigma=\emptyset$ and $n_\sigma=0$, even if their action is real~\cite{Dersy:2026jat}.

For a real saddle, $H=-\operatorname{Hess}S_E$ is real and symmetric, with real eigenvectors $v_k$ and eigenvalues $\mu_k$. For $a\in\mathbb R$, we have $\overline{H(av_k)}=\mu_k\,av_k$ and $\overline{H(iav_k)}=-\mu_k\,iav_k$, so that
\begin{equation}
   T\mathcal K_\sigma=\operatorname{span}_{\mathbb R}\{v_k\mid\mu_k>0\}\oplus i\operatorname{span}_{\mathbb R}\{v_k\mid\mu_k<0\}.
\end{equation}
If $z_\sigma$ is a local minimum of $S_E$, {\it i.e.}\ all $\mu_k<0$, then $T\mathcal K_\sigma=i\mathbb R^L$ is transverse to $\mathbb R^L$. Moreover, a flow line in $\mathbb R^L$ leaving $z_\sigma$ would decrease $S_E$, which is impossible at a local minimum, so that $\mathbb R^L\cap\mathcal K_\sigma=\{z_\sigma\}$ and $|n_\sigma|=1$. If $S_E$ has negative modes, $\mu_k>0$, the real flow lines leaving $z_\sigma$ along them, on which $S_E$ decreases, lie in both $\mathbb R^L$ and $\mathcal K_\sigma$. The intersection is then not isolated: $z_\sigma$ lies on a Stokes line, and $n_\sigma$ is defined only by its limits $\arg\beta\to0^\pm$.

Applied to our saddles, the constant solutions $z\equiv0$ and $z\equiv z_{\rm fv}$ are local minima of $S_E$, since $V''>0$ there, and have $|n_\sigma|=1$, whereas $z\equiv z_{\rm top}$ has a negative mode. In Euclidean time $t=-i\beta$ with $\beta>0$, Eq.~\eqref{eq:energy_conservation} reads $\frac12(\odif{x}/\odif{\beta})^2=V(x)-u$, {\it i.e.}\ a real solution moves in the inverted potential $-V$ with energy $-u\in\mathbb R$, in the region $V(x)\geq u$. It is bounded only if it is trapped in the well of $-V$ around $z_{\rm top}$, oscillating between two turning points in $(0,z_{\rm fv})$, which requires $u_{\rm fv}<u<u_{\rm top}$. Otherwise, it reaches a pole on the real $\beta$-axis, where its action diverges. The finite-action saddle point with the same energy and period is obtained by a complex shift that moves the poles off the real axis, and is therefore complex. By Lemma~\ref{lem:psiE_bijection_R} and the proof of Theorem~\ref{thm:classification-euclidean}, the Euclidean solutions with energies in $(u_{\rm fv},\infty)$ are those with labels $(n,-n)$, $n<0$. Hence, the only real non-constant Euclidean saddles are those with labels $(n,-n)$ and $u_{\rm fv}<u<u_{\rm top}$, {\it i.e.}\ the bounce and its repetitions, which have negative modes. All other finite-action Euclidean saddles, including the bion $(-1,0)$ and $(-2,\pm1)$, are complex and have $n_\sigma=0$.

\paragraph{Lorentzian time.} For $\beta\in i\mathbb R_+$ and a real saddle, $H=i\operatorname{Hess}S_L$, where $\operatorname{Hess}S_L$ is real and symmetric, with real eigenvectors $v_k$ and eigenvalues $\lambda_k\neq0$. For $\Delta z=ae^{i\varphi}v_k$, $a\in\mathbb R$, we have $\overline{H\Delta z}=-i\lambda_ke^{-2i\varphi}\Delta z$, which has a positive eigenvalue for $\varphi=-\frac\pi4\operatorname{sgn}\lambda_k$. Hence,
\begin{equation}
   T\mathcal K_\sigma=\operatorname{span}_{\mathbb R}\{e^{-i\frac\pi4\operatorname{sgn}\lambda_k}v_k\},
\end{equation}
which is transverse to $\mathbb R^L$. Moreover, $\Re I=0$ on $\mathbb R^L$, while along every flow line in $\mathcal K_\sigma$ other than $z\equiv z_\sigma$, $\Re I$ increases strictly from $\Re I(z_\sigma)=0$, since $\odv{}{s}\Re I=|\partial I/\partial z|^2>0$ away from critical points. Hence, $\mathbb R^L\cap\mathcal K_\sigma=\{z_\sigma\}$ and $|n_\sigma|=1$ \cite{Tanizaki:2014xba}. Thus, real non-degenerate saddles always contribute to the Lorentzian path integral.

A real non-constant Lorentzian solution satisfies $u\geq V\geq0$ by Eq.~\eqref{eq:energy_conservation}, so that $u>0$, and it is bounded. By Lemma~\ref{lem:psiL_bijection} and the proof of Theorem~\ref{thm:classification-lorentzian},  the Lorentzian solutions with real energies $u<u_{\rm top}$ and $u>u_{\rm top}$ are those with labels $(0,m)$ and $(m,m)$, $m<0$, respectively. Hence, the real Lorentzian solutions are those with labels $(0,m)$ and $0<u<u_{\rm top}$, and $(m,m)$ and $u>u_{\rm top}$. For $u_{\rm fv}<u<u_{\rm top}$, the solution $(0,m)$ has two real representatives, oscillating around the true and the false vacuum, which are related by a complex shift, both are real saddles. All of them have $|n_\sigma|=1$.

On the other hand, a complex saddle with $\Re I(z_\sigma)\geq0$, {\it i.e.}\ $\Im S_L(z_\sigma)\leq0$, has $n_\sigma=0$: since $\Re I$ increases strictly along the upward flow, $\Re I>0$ on $\mathcal K_\sigma\setminus\{z_\sigma\}$, whereas $\Re I=0$ on $\mathbb R^L$ and $z_\sigma\notin\mathbb R^L$~\cite{Tanizaki:2014xba}. This includes the solutions $(0,m)$ with $u<0$, whose energy and period are real, so that the complex conjugate of each is a shift of itself and $\Im S_L=0$. Since $S_L$ is real on $\mathbb R^L$, complex saddles come in conjugate pairs with opposite $\Re I$, so that one member of each pair with $\Im S_L\neq0$ has $n_\sigma=0$. By Theorem~\ref{thm:classification-lorentzian} and the conjugation property in Lemma~\ref{lem:propertiesTL}, these pairs consist of the solutions with labels $(n,m)$, $m<n<0$, and energy $u\in\mathbb H$, and $(-n,m)$ with energy $\bar u\in\mathbb H^-$.

\section{Intersection numbers for further lattice sizes and values of $\alpha$}\label{apx:intersection}

In this appendix, we collect the intersection numbers for further lattice sizes $L$ and values of $\alpha$, with the same conventions as in Section~\ref{sec:intersection-results}: each point is a sampled energy $u$, plotted as a function of $2\pi-\arg u$ and $\log_{10}|u|$, and is shown in blue if $|n_\sigma|=1$ and in pink if $n_\sigma=0$.

\begin{figure}[htbp]
    \centering
    \includegraphics[width=0.48\textwidth]{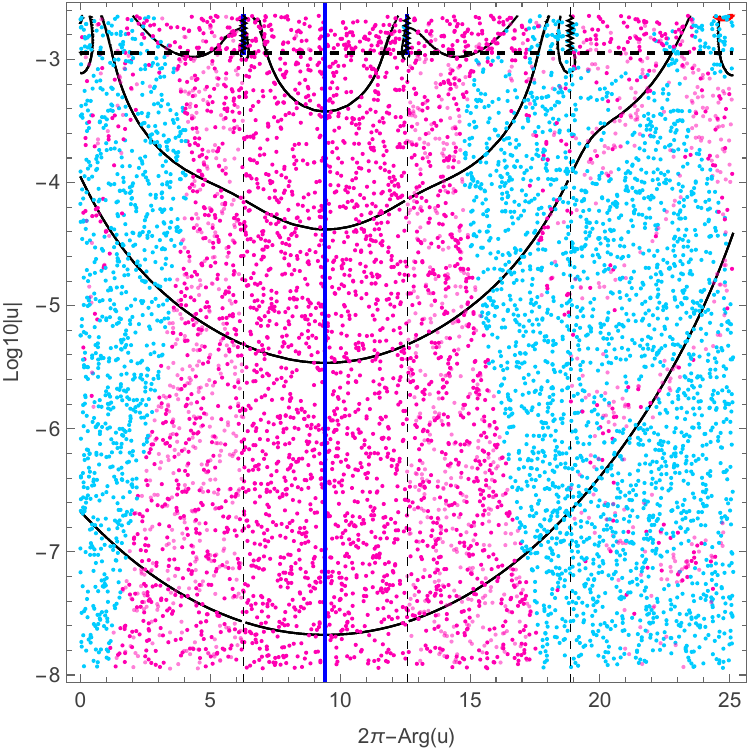}
    \caption{Intersection numbers for $\alpha=0.3$ and $L=15$, starting from the label $(-1,1)$. Each point is a sampled $u$: blue $|n_\sigma|=1$, pink $n_\sigma=0$. On the $k$-th sheet, $2\pi(k-1)<2\pi-\arg u<2\pi k$ (vertical dashed lines), the label in $|u|<u_{\rm fv}$ is $(-1,2-k)$. Horizontal dashed line: $|u|=u_{\rm fv}$. Blue lines: Euclidean loci of the bounce, $(-1,1)$ with $u>u_{\rm fv}$ approached from the first sheet ($2\pi-\arg u=2\pi$), which appears again as $(-1,-1)$ approached from the third sheet ($2\pi-\arg u=4\pi$), and of the bion, $(-1,0)$ with $u<0$ ($2\pi-\arg u=3\pi$). In $u_{\rm fv}<|u|<u_{\rm top}$, the sheets are labelled as in $|u|<u_{\rm fv}$, so that the zigzag lines are branch cuts. Black curves: constant $|\beta|=20,25,30,40$ (from top to bottom).}
    \label{fig:apx-A3R12L15}
\end{figure}

\begin{figure}[htbp]
    \centering
    \includegraphics[width=0.48\textwidth]{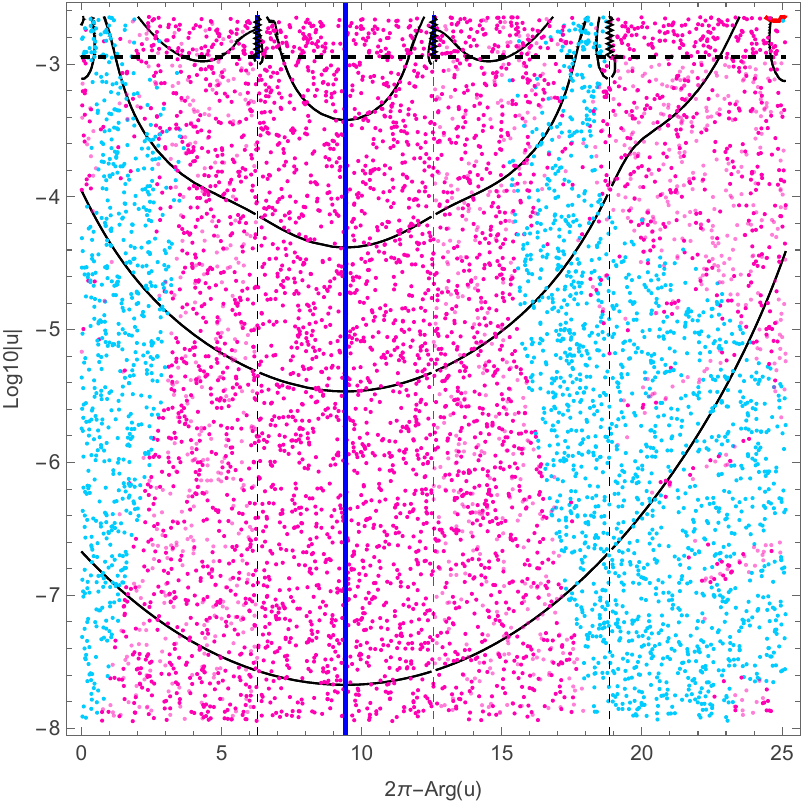}
    \caption{Intersection numbers for $\alpha=0.3$ and $L=25$, starting from the label $(-1,1)$. Each point is a sampled $u$: blue $|n_\sigma|=1$, pink $n_\sigma=0$. On the $k$-th sheet, $2\pi(k-1)<2\pi-\arg u<2\pi k$ (vertical dashed lines), the label in $|u|<u_{\rm fv}$ is $(-1,2-k)$. Horizontal dashed line: $|u|=u_{\rm fv}$. Blue lines: Euclidean loci of the bounce, $(-1,1)$ with $u>u_{\rm fv}$ approached from the first sheet ($2\pi-\arg u=2\pi$), which appears again as $(-1,-1)$ approached from the third sheet ($2\pi-\arg u=4\pi$), and of the bion, $(-1,0)$ with $u<0$ ($2\pi-\arg u=3\pi$). In $u_{\rm fv}<|u|<u_{\rm top}$, the sheets are labelled as in $|u|<u_{\rm fv}$, so that the zigzag lines are branch cuts. Black curves: constant $|\beta|=20,25,30,40$ (from top to bottom).}
    \label{fig:apx-A3R12L25}
\end{figure}

\begin{figure}[htbp]
    \centering
    \includegraphics[width=0.48\textwidth]{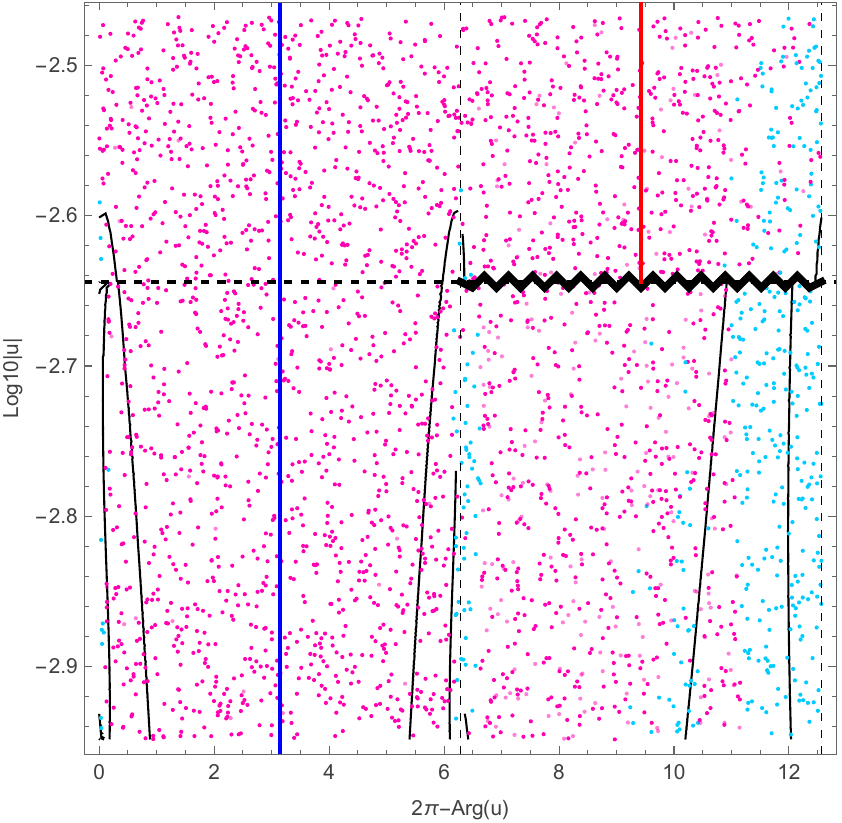}
    \hfill
    \includegraphics[width=0.48\textwidth]{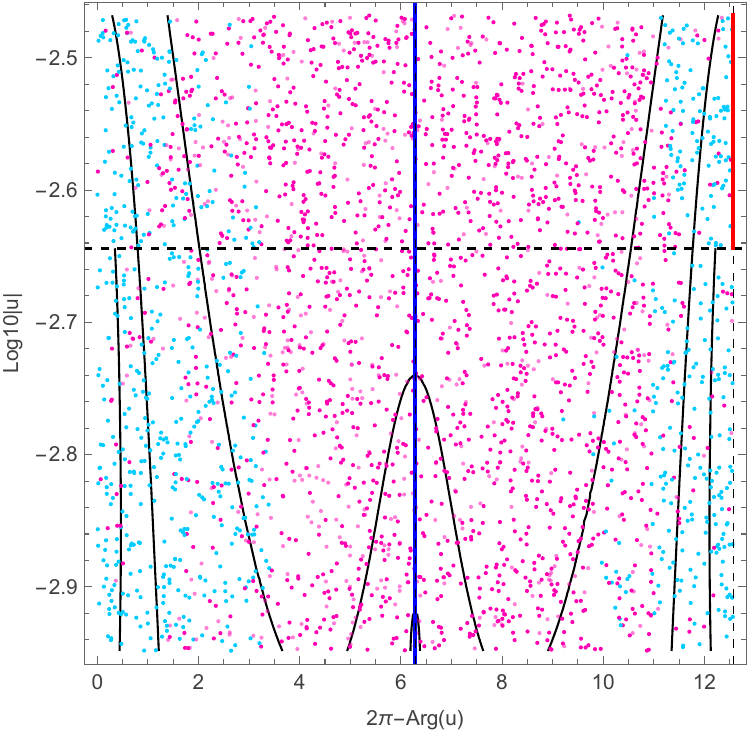}
    \caption{Intersection numbers for $\alpha=0.3$ and $L=15$ in the region $u_{\rm fv}<|u|<1.5\,u_{\rm top}$, starting from the labels $(-1,0)$ (left) and $(-1,1)$ (right) on the first sheet. Each point is a sampled $u$: blue $|n_\sigma|=1$, pink $n_\sigma=0$. Each region follows its own monodromy, so that on the second sheet the labels are $(-1,-2)$ (left) and $(-1,-1)$ (right) for $u_{\rm fv}<|u|<u_{\rm top}$, and $(0,-1)$ (left) and $(-1,-1)$ (right) for $|u|>u_{\rm top}$. Horizontal dashed line: $|u|=u_{\rm top}$; vertical dashed line: boundary between the two sheets. Blue lines: Euclidean loci of the bion ($u<0$, $2\pi-\arg u=\pi$, left) and the bounce ($u>u_{\rm fv}$, $2\pi-\arg u=2\pi$, right). Red lines: Lorentzian loci of $(0,-1)$ on $u<-u_{\rm top}$ ($2\pi-\arg u=3\pi$, left) and of $(-1,-1)$ on $u>u_{\rm top}$ ($2\pi-\arg u=4\pi$, right). Zigzag line (left): branch cut along $|u|=u_{\rm top}$. Black curves: constant $|\beta|=20,25,30$ (from top to bottom).}
    \label{fig:apx-A3R23L15}
\end{figure}

\begin{figure}[htbp]
    \centering
    \includegraphics[width=0.48\textwidth]{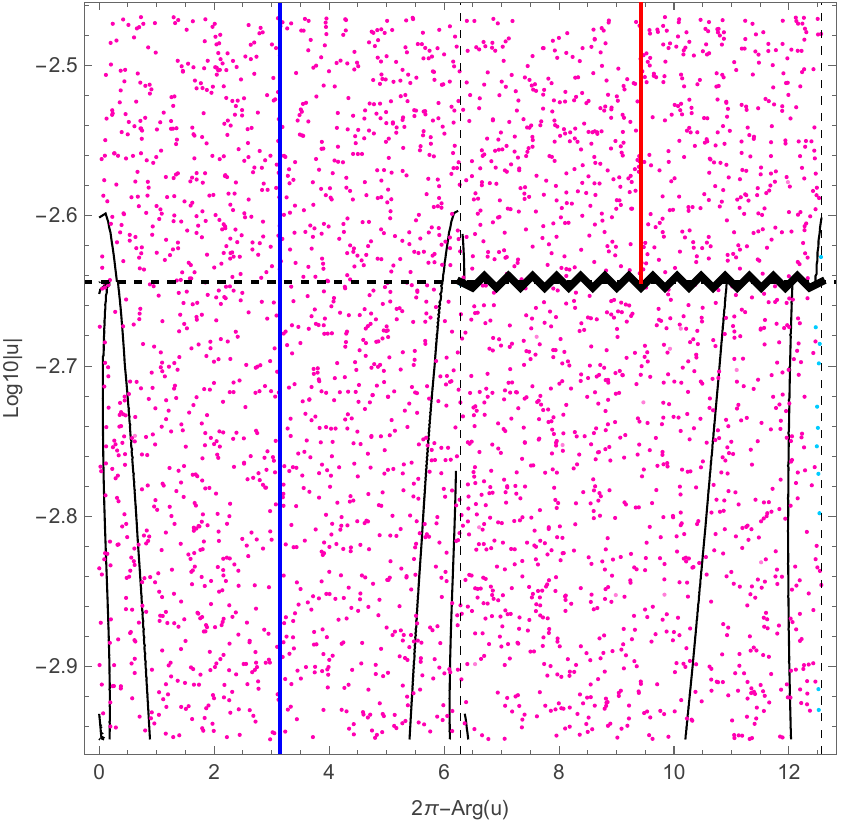}
    \hfill
    \includegraphics[width=0.48\textwidth]{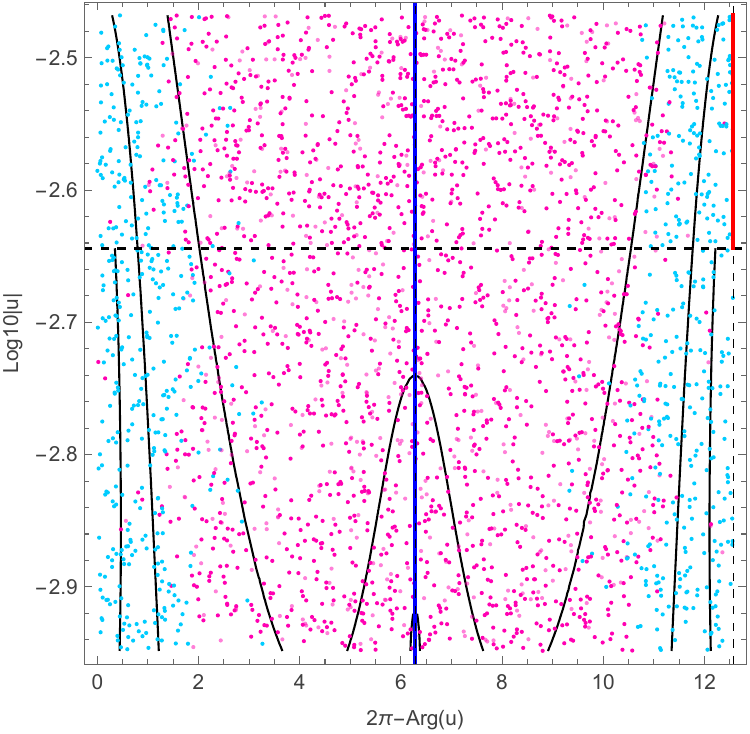}
    \caption{Intersection numbers for $\alpha=0.3$ and $L=25$ in the region $u_{\rm fv}<|u|<1.5\,u_{\rm top}$, starting from the labels $(-1,0)$ (left) and $(-1,1)$ (right) on the first sheet. Each point is a sampled $u$: blue $|n_\sigma|=1$, pink $n_\sigma=0$. Each region follows its own monodromy, so that on the second sheet the labels are $(-1,-2)$ (left) and $(-1,-1)$ (right) for $u_{\rm fv}<|u|<u_{\rm top}$, and $(0,-1)$ (left) and $(-1,-1)$ (right) for $|u|>u_{\rm top}$. Horizontal dashed line: $|u|=u_{\rm top}$; vertical dashed line: boundary between the two sheets. Blue lines: Euclidean loci of the bion ($u<0$, $2\pi-\arg u=\pi$, left) and the bounce ($u>u_{\rm fv}$, $2\pi-\arg u=2\pi$, right). Red lines: Lorentzian loci of $(0,-1)$ on $u<-u_{\rm top}$ ($2\pi-\arg u=3\pi$, left) and of $(-1,-1)$ on $u>u_{\rm top}$ ($2\pi-\arg u=4\pi$, right). Zigzag line (left): branch cut along $|u|=u_{\rm top}$. Black curves: constant $|\beta|=20,25,30$ (from top to bottom).}
    \label{fig:apx-A3R23L25}
\end{figure}

\begin{figure}[htbp]
    \centering
    \includegraphics[width=0.48\textwidth]{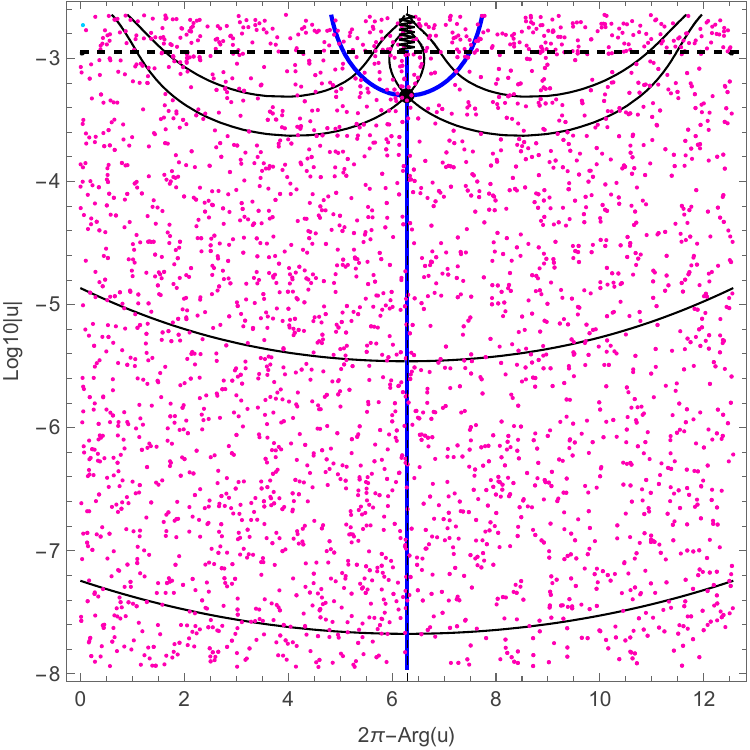}
    \caption{Intersection numbers for $\alpha=0.3$ and $L=25$, with the label $(-2,1)$ on the first sheet and $(-2,-1)$ on the second sheet in $|u|<u_{\rm fv}$. Each point is a sampled $u$: blue $|n_\sigma|=1$, pink $n_\sigma=0$. Vertical dashed line: boundary between the two sheets; horizontal dashed line: $|u|=u_{\rm fv}$. In $u_{\rm fv}<|u|<u_{\rm top}$, the sheets are labelled as in $|u|<u_{\rm fv}$, so that the zigzag lines are branch cuts. Blue lines: Euclidean loci. For $\beta<2T_E^{\rm crit}$, they are the two curves with complex-conjugate energies, of $(-2,1)$ (left) and $(-2,-1)$ (right), which meet at the black dot, where $\beta=2T_E^{\rm crit}$. For $\beta>2T_E^{\rm crit}$, the energies are real and lie on the vertical line $2\pi-\arg u=2\pi$, below and above the dot, up to $|u|=u_{\rm fv}$. Black curves: constant $|\beta|=40$, $2T_E^{\rm crit}\approx43.52$ (through the dot), $60$, $80$ (from top to bottom).}
    \label{fig:apx-A3bcbR12L25}
\end{figure}

\begin{figure}[htbp]
    \centering
    \includegraphics[width=0.48\textwidth]{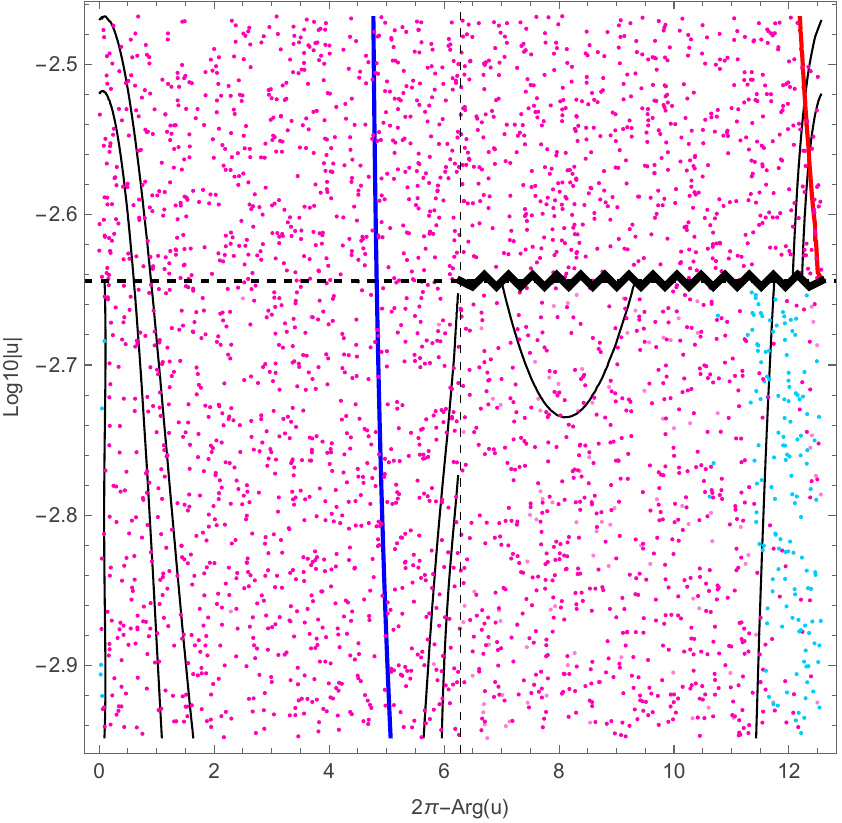}
    \hfill
    \includegraphics[width=0.48\textwidth]{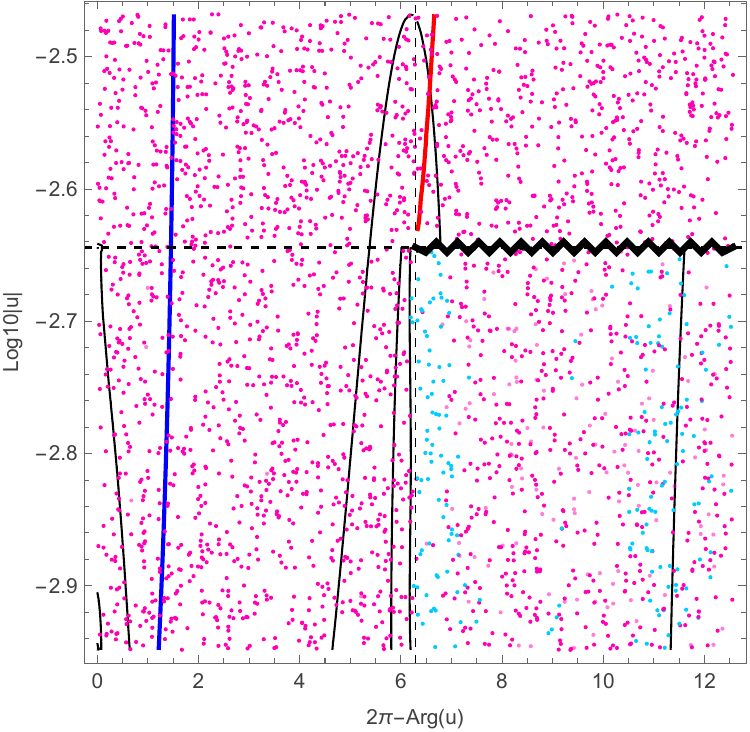}
    \caption{Intersection numbers for $\alpha=0.3$ and $L=25$ in the region $u_{\rm fv}<|u|<1.5\,u_{\rm top}$, starting from the labels $(-2,1)$ (left) and $(-2,-1)$ (right) on the first sheet. Each point is a sampled $u$: blue $|n_\sigma|=1$, pink $n_\sigma=0$. Each region follows its own monodromy, so that on the second sheet the labels are $(-2,-3)$ (left) and $(-2,-5)$ (right) for $u_{\rm fv}<|u|<u_{\rm top}$, and $(-1,-2)$ (left) and $(1,-2)$ (right) for $|u|>u_{\rm top}$. Horizontal dashed line: $|u|=u_{\rm top}$; vertical dashed line: boundary between the two sheets. Blue lines: Euclidean loci of $(-2,1)$ (left) and $(-2,-1)$ (right). Red lines: Lorentzian loci of $(-1,-2)$ (left) and $(1,-2)$ (right). Zigzag line: branch cut along $|u|=u_{\rm top}$. Black curves: constant $|\beta|= 40$, $2T_E^{\rm crit}\approx43.52$, $60$ (from top to bottom).}
    \label{fig:apx-A3bcbR23L25}
\end{figure}

\paragraph{$\alpha=0.3$.} Figures~\ref{fig:apx-A3R12L15}--\ref{fig:apx-A3R23L25} show the labels $(-1,0)$ and $(-1,1)$ for $L=15$ and $L=25$, to be compared with Figs.~\ref{fig:bion-bounce} and~\ref{fig:regions23} for $L=20$. On the first and third sheets, the Stokes lines lie at approximately the same positions for all three lattice sizes, supporting the first conjecture. As for $L=20$, all points near the Euclidean locus of the bounce are pink, so that the intersection numbers of the bounce are not resolved by the present method. In contrast, the neighbourhood of the Lorentzian locus of $(-1,-1)$ has $|n_\sigma|=1$ for all three lattice sizes, as guaranteed for a real Lorentzian saddle (Appendix~\ref{apx:real-complex}). Figures~\ref{fig:apx-A3bcbR12L25} and~\ref{fig:apx-A3bcbR23L25} show the labels $(-2,\pm1)$ for $L=25$, to be compared with Figs.~\ref{fig:bion-conjbion} and~\ref{fig:bion-conjbion-regions23}. Along the Euclidean loci, $n_\sigma=0$, as for $L=20$. Near the Lorentzian locus of $(-1,-2)$, however, most points are pink for $L=25$, whereas they are blue for $L=20$. By Appendix~\ref{apx:real-complex}, at least one member of the conjugate pair $(-1,-2)$, $(1,-2)$ has $n_\sigma=0$, and for $L=20$ this is $(1,-2)$, while $(-1,-2)$ intersects. Since a blue point means that an upward flow line was found, whereas a pink point only means that none was found, the pink points for $(-1,-2)$ at $L=25$ indicate a failure of the multiple-shooting method rather than a change of the intersection number.

\begin{figure}[htbp]
    \centering
    \includegraphics[width=0.48\textwidth]{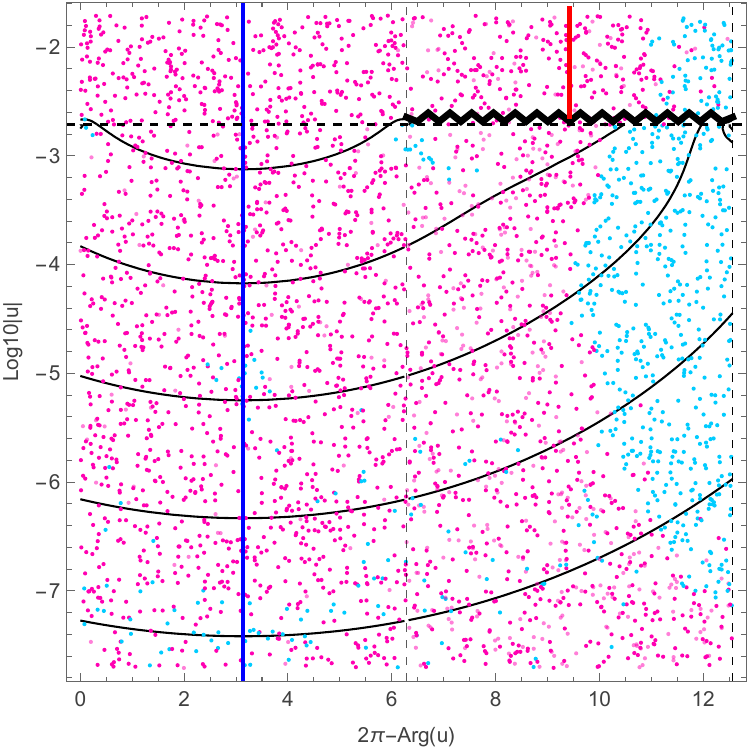}
    \hfill
    \includegraphics[width=0.48\textwidth]{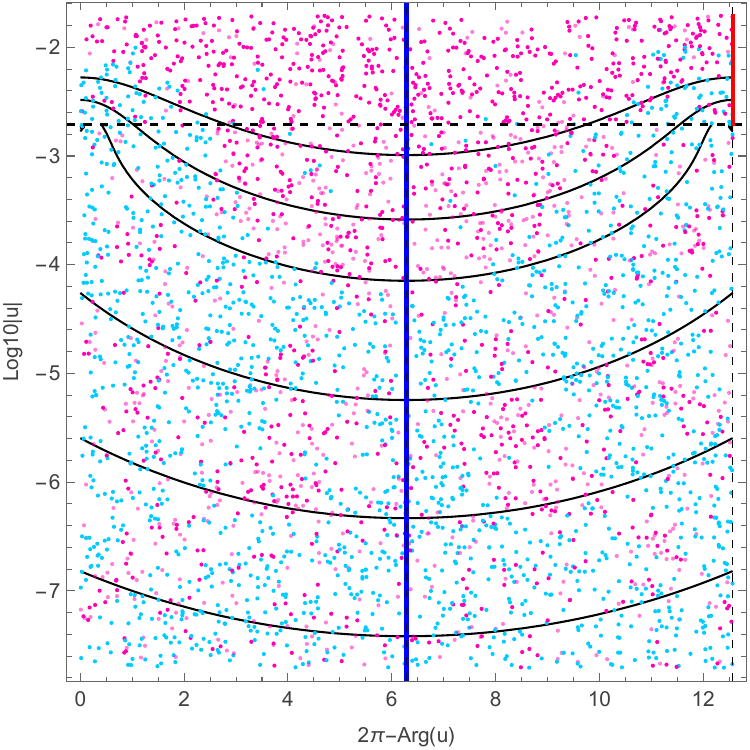}
    \caption{Intersection numbers for $\alpha=0$ and $L=15$ in the region $0<|u|<10\,u_{\rm top}$ (note $u_{\rm fv}=0$), starting from the labels $(-1,0)$ (left) and $(-1,1)$ (right) on the first sheet. Each point is a sampled $u$: blue $|n_\sigma|=1$, pink $n_\sigma=0$. Each region follows its own monodromy, so that on the second sheet the labels are $(-1,-2)$ (left) and $(-1,-1)$ (right) for $|u|<u_{\rm top}$, and $(0,-1)$ (left) and $(-1,-1)$ (right) for $|u|>u_{\rm top}$. Horizontal dashed line: $|u|=u_{\rm top}$; vertical dashed line: boundary between the two sheets. Blue lines: Euclidean loci of the bion ($u<0$, $2\pi-\arg u=\pi$, left) and the bounce ($u>0$, $2\pi-\arg u=2\pi$, right). Red lines: Lorentzian loci of $(0,-1)$ on $u<-u_{\rm top}$ ($2\pi-\arg u=3\pi$, left) and of $(-1,-1)$ on $u>u_{\rm top}$ ($2\pi-\arg u=4\pi$, right). Zigzag line (left): branch cut along $|u|=u_{\rm top}$. Black curves: constant $|\beta|=40,60,80,100,120$ (left) and $20,25,30,40,50,60$ (right), from top to bottom.}
    \label{fig:apx-A0R23L15}
\end{figure}

\begin{figure}[htbp]
    \centering
    \includegraphics[width=0.48\textwidth]{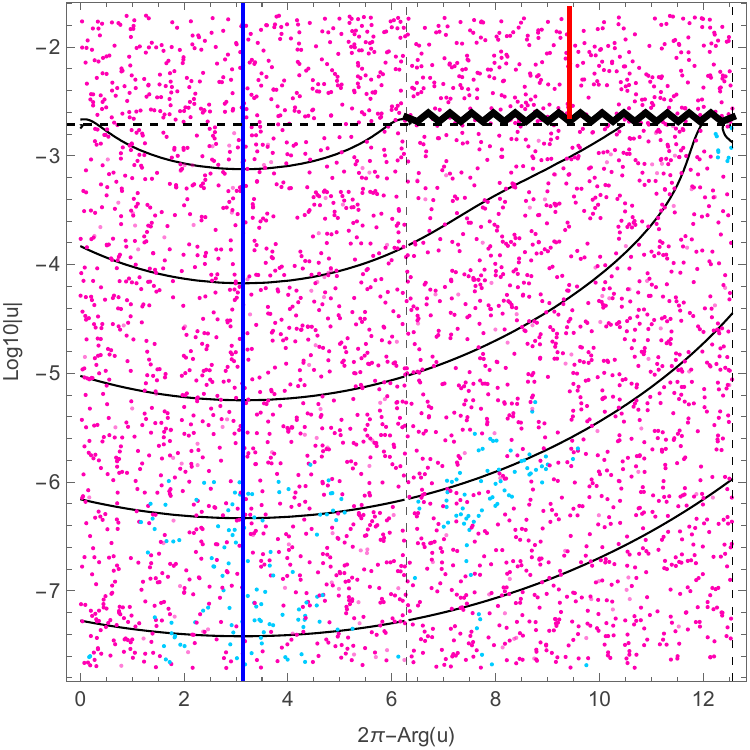}
    \hfill
    \includegraphics[width=0.48\textwidth]{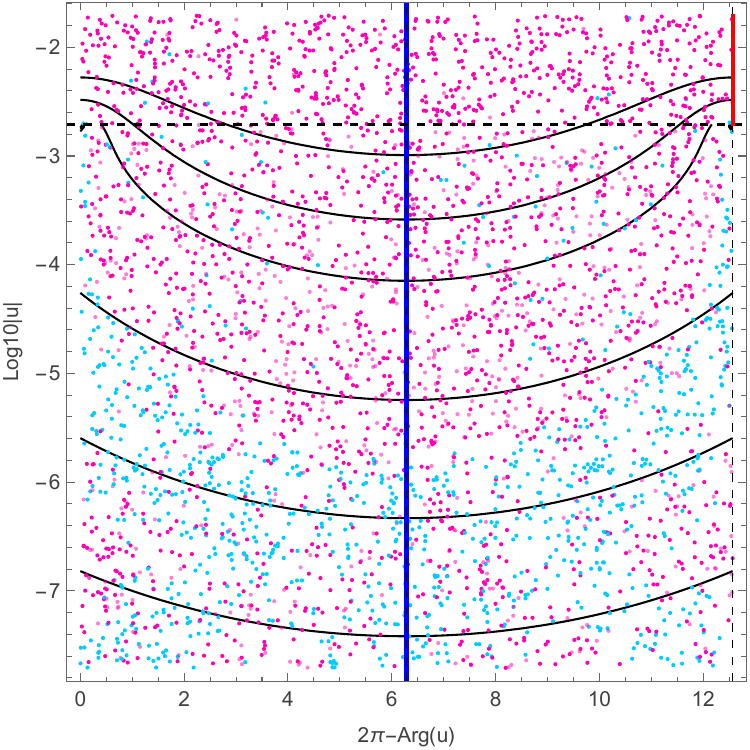}
    \caption{Intersection numbers for $\alpha=0$ and $L=25$ in the region $0<|u|<10\,u_{\rm top}$ (note $u_{\rm fv}=0$), starting from the labels $(-1,0)$ (left) and $(-1,1)$ (right) on the first sheet. Each point is a sampled $u$: blue $|n_\sigma|=1$, pink $n_\sigma=0$. Each region follows its own monodromy, so that on the second sheet the labels are $(-1,-2)$ (left) and $(-1,-1)$ (right) for $|u|<u_{\rm top}$, and $(0,-1)$ (left) and $(-1,-1)$ (right) for $|u|>u_{\rm top}$. Horizontal dashed line: $|u|=u_{\rm top}$; vertical dashed line: boundary between the two sheets. Blue lines: Euclidean loci of the bion ($u<0$, $2\pi-\arg u=\pi$, left) and the bounce ($u>0$, $2\pi-\arg u=2\pi$, right). Red lines: Lorentzian loci of $(0,-1)$ on $u<-u_{\rm top}$ ($2\pi-\arg u=3\pi$, left) and of $(-1,-1)$ on $u>u_{\rm top}$ ($2\pi-\arg u=4\pi$, right). Zigzag line (left): branch cut along $|u|=u_{\rm top}$. Black curves: constant $|\beta|=40,60,80,100,120$ (left) and $20,25,30,40,50,60$ (right), from top to bottom.}
    \label{fig:apx-A0R23L25}
\end{figure}

\paragraph{$\alpha=0$.} Figures~\ref{fig:apx-A0R23L15} and~\ref{fig:apx-A0R23L25} show the labels $(-1,0)$ and $(-1,1)$ for $\alpha=0$ with $L=15$ and $L=25$, to be compared with Fig.~\ref{fig:A0regions23} for $L=20$. As there, the blue points near the Euclidean locus of the bion on the first sheet, below $|u|=u_{\rm top}$, are not reliable, since the discretized saddles deviate from the continuum solution by $\mathrm{dev}(z_\sigma;z_\sigma^{(L)})\gtrsim 0.2$, and the bion is a complex saddle with $n_\sigma=0$ (Appendix~\ref{apx:real-complex}). Elsewhere, the regions with $|n_\sigma|=1$, {\it i.e.}\ the second sheet in the left panels and the neighbourhoods of the bounce and of the Lorentzian locus of $(-1,-1)$ in the right panels, are largest for $L=20$, whereas fewer blue points are found for $L=15$ and $L=25$. In particular, near the Lorentzian locus of $(-1,-1)$, where $|n_\sigma|=1$ is guaranteed (Appendix~\ref{apx:real-complex}), most points are pink for $L=15$ and $L=25$. Since a blue point means that an upward flow line connecting the saddle to $\mathbb R^L$ was found, whereas a pink point only means that none was found, we attribute this to the limited convergence of the multiple-shooting method rather than to a change of the intersection numbers.

\begin{figure}[htbp]
    \centering
    \includegraphics[width=0.48\textwidth]{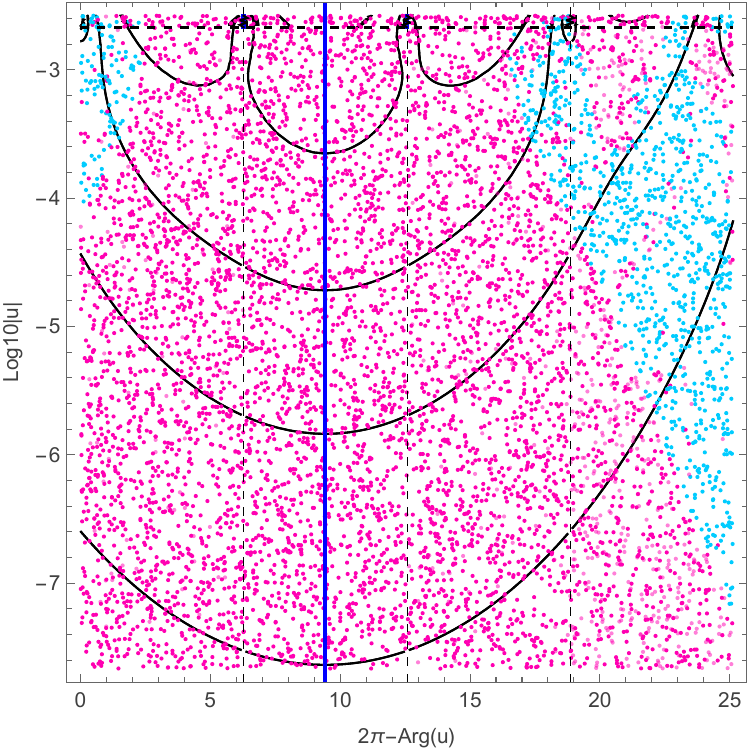}
    \caption{Intersection numbers for $\alpha=0.6$ and $L=15$, starting from the label $(-1,1)$. Each point is a sampled $u$: blue $|n_\sigma|=1$, pink $n_\sigma=0$. On the $k$-th sheet, $2\pi(k-1)<2\pi-\arg u<2\pi k$ (vertical dashed lines), the label in $|u|<u_{\rm fv}$ is $(-1,2-k)$. Horizontal dashed line: $|u|=u_{\rm fv}$. Blue lines: Euclidean loci of the bounce, $(-1,1)$ with $u>u_{\rm fv}$ approached from the first sheet ($2\pi-\arg u=2\pi$), which appears again as $(-1,-1)$ approached from the third sheet ($2\pi-\arg u=4\pi$), and of the bion, $(-1,0)$ with $u<0$ ($2\pi-\arg u=3\pi$). In $u_{\rm fv}<|u|<u_{\rm top}$, the sheets are labelled as in $|u|<u_{\rm fv}$, so that the zigzag lines are branch cuts. Black curves: constant $|\beta|=20,25,30,38$ (from top to bottom).}
    \label{fig:apx-A6R12L15}
\end{figure}

\begin{figure}[htbp]
    \centering
    \includegraphics[width=0.48\textwidth]{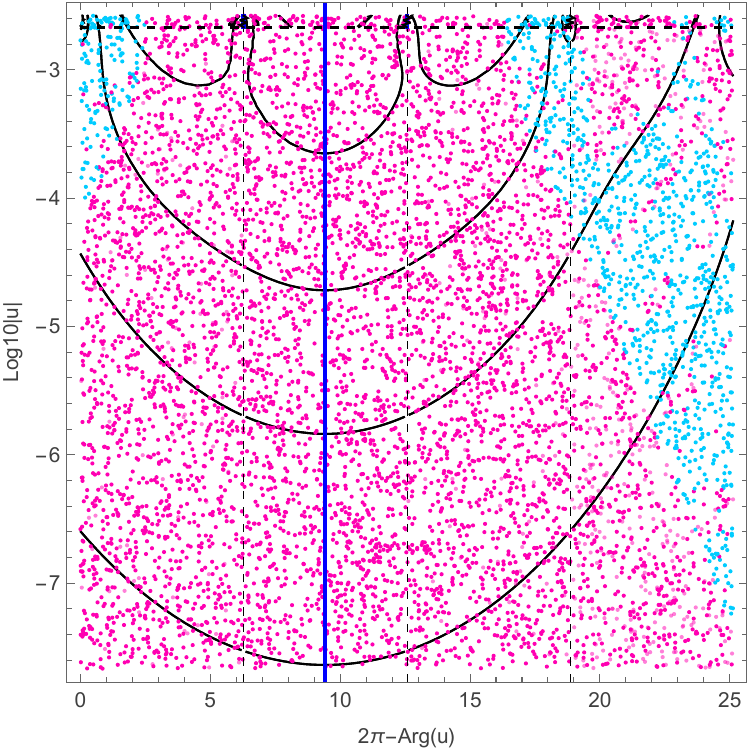}
    \caption{Intersection numbers for $\alpha=0.6$ and $L=20$, starting from the label $(-1,1)$. Each point is a sampled $u$: blue $|n_\sigma|=1$, pink $n_\sigma=0$. On the $k$-th sheet, $2\pi(k-1)<2\pi-\arg u<2\pi k$ (vertical dashed lines), the label in $|u|<u_{\rm fv}$ is $(-1,2-k)$. Horizontal dashed line: $|u|=u_{\rm fv}$. Blue lines: Euclidean loci of the bounce, $(-1,1)$ with $u>u_{\rm fv}$ approached from the first sheet ($2\pi-\arg u=2\pi$), which appears again as $(-1,-1)$ approached from the third sheet ($2\pi-\arg u=4\pi$), and of the bion, $(-1,0)$ with $u<0$ ($2\pi-\arg u=3\pi$). In $u_{\rm fv}<|u|<u_{\rm top}$, the sheets are labelled as in $|u|<u_{\rm fv}$, so that the zigzag lines are branch cuts. Black curves: constant $|\beta|=20,25,30,38$ (from top to bottom).}
    \label{fig:apx-A6R12L20}
\end{figure}

\begin{figure}[htbp]
    \centering
    \includegraphics[width=0.48\textwidth]{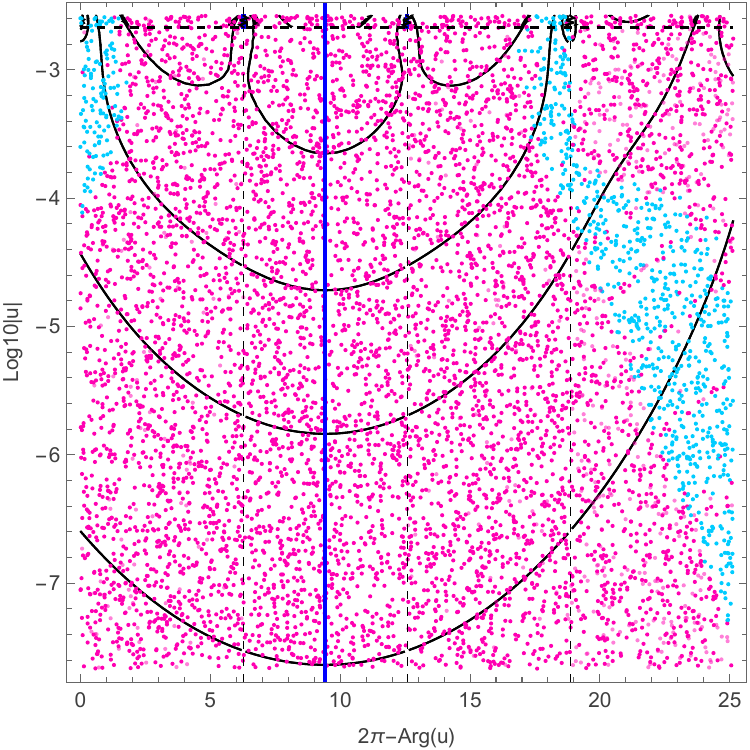}
    \caption{Intersection numbers for $\alpha=0.6$ and $L=25$, starting from the label $(-1,1)$. Each point is a sampled $u$: blue $|n_\sigma|=1$, pink $n_\sigma=0$. On the $k$-th sheet, $2\pi(k-1)<2\pi-\arg u<2\pi k$ (vertical dashed lines), the label in $|u|<u_{\rm fv}$ is $(-1,2-k)$. Horizontal dashed line: $|u|=u_{\rm fv}$. Blue lines: Euclidean loci of the bounce, $(-1,1)$ with $u>u_{\rm fv}$ approached from the first sheet ($2\pi-\arg u=2\pi$), which appears again as $(-1,-1)$ approached from the third sheet ($2\pi-\arg u=4\pi$), and of the bion, $(-1,0)$ with $u<0$ ($2\pi-\arg u=3\pi$). In $u_{\rm fv}<|u|<u_{\rm top}$, the sheets are labelled as in $|u|<u_{\rm fv}$, so that the zigzag lines are branch cuts. Black curves: constant $|\beta|=20,25,30,38$ (from top to bottom).}
    \label{fig:apx-A6R12L25}
\end{figure}

\begin{figure}[htbp]
    \centering
    \includegraphics[width=0.48\textwidth]{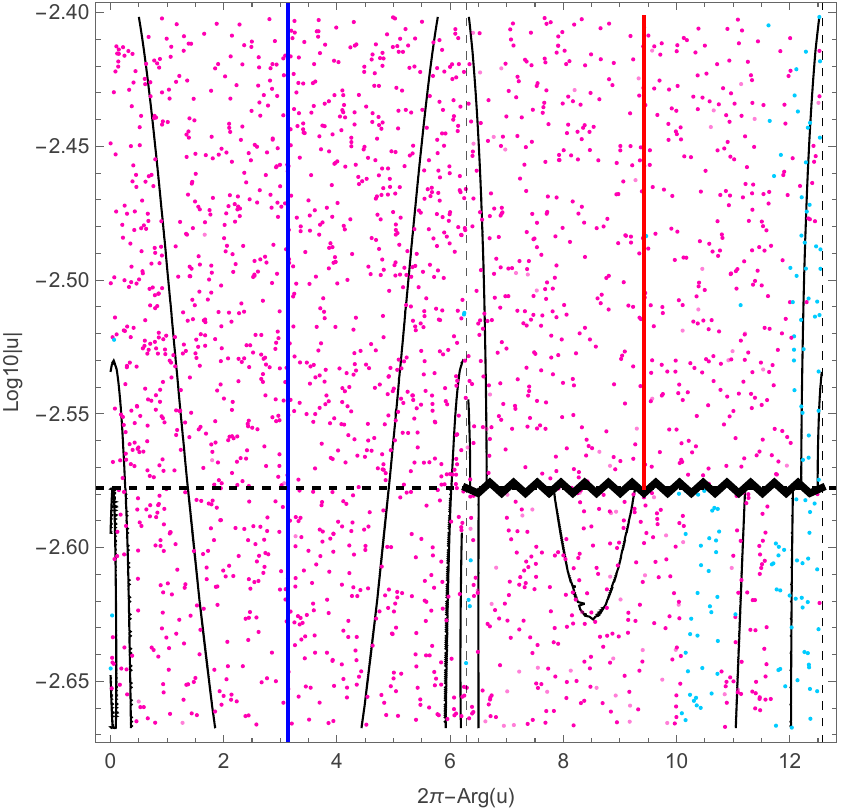}
    \hfill
    \includegraphics[width=0.48\textwidth]{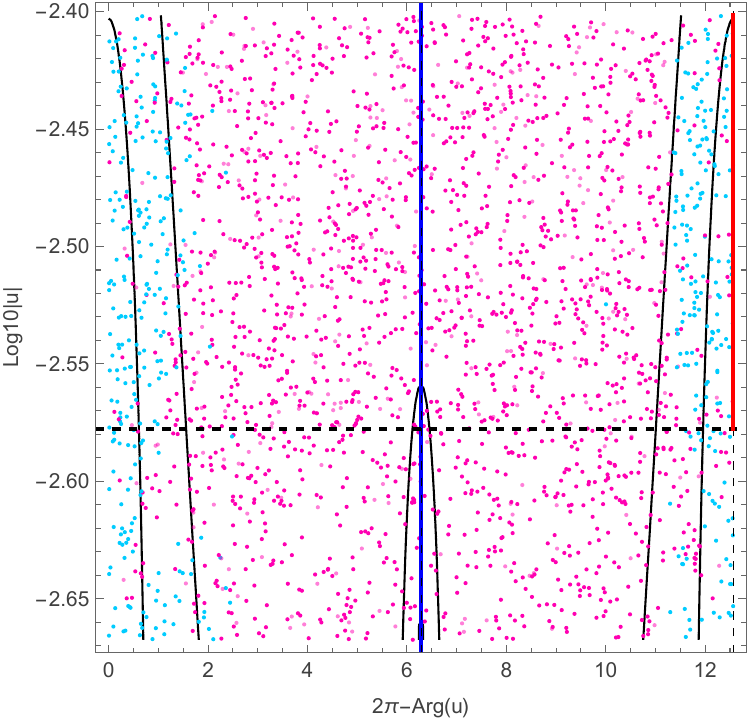}
    \caption{Intersection numbers for $\alpha=0.6$ and $L=15$ in the region $u_{\rm fv}<|u|<1.5\,u_{\rm top}$, starting from the labels $(-1,0)$ (left) and $(-1,1)$ (right) on the first sheet. Each point is a sampled $u$: blue $|n_\sigma|=1$, pink $n_\sigma=0$. Each region follows its own monodromy, so that on the second sheet the labels are $(-1,-2)$ (left) and $(-1,-1)$ (right) for $u_{\rm fv}<|u|<u_{\rm top}$, and $(0,-1)$ (left) and $(-1,-1)$ (right) for $|u|>u_{\rm top}$. Horizontal dashed line: $|u|=u_{\rm top}$; vertical dashed line: boundary between the two sheets. Blue lines: Euclidean loci of the bion ($u<0$, $2\pi-\arg u=\pi$, left) and the bounce ($u>u_{\rm fv}$, $2\pi-\arg u=2\pi$, right). Red lines: Lorentzian loci of $(0,-1)$ on $u<-u_{\rm top}$ ($2\pi-\arg u=3\pi$, left) and of $(-1,-1)$ on $u>u_{\rm top}$ ($2\pi-\arg u=4\pi$, right). Zigzag line (left): branch cut along $|u|=u_{\rm top}$. Black curves: constant $|\beta|=15,20,25,30,38$ (from top to bottom).}
    \label{fig:apx-A6R23L15}
\end{figure}

\begin{figure}[htbp]
    \centering
    \includegraphics[width=0.48\textwidth]{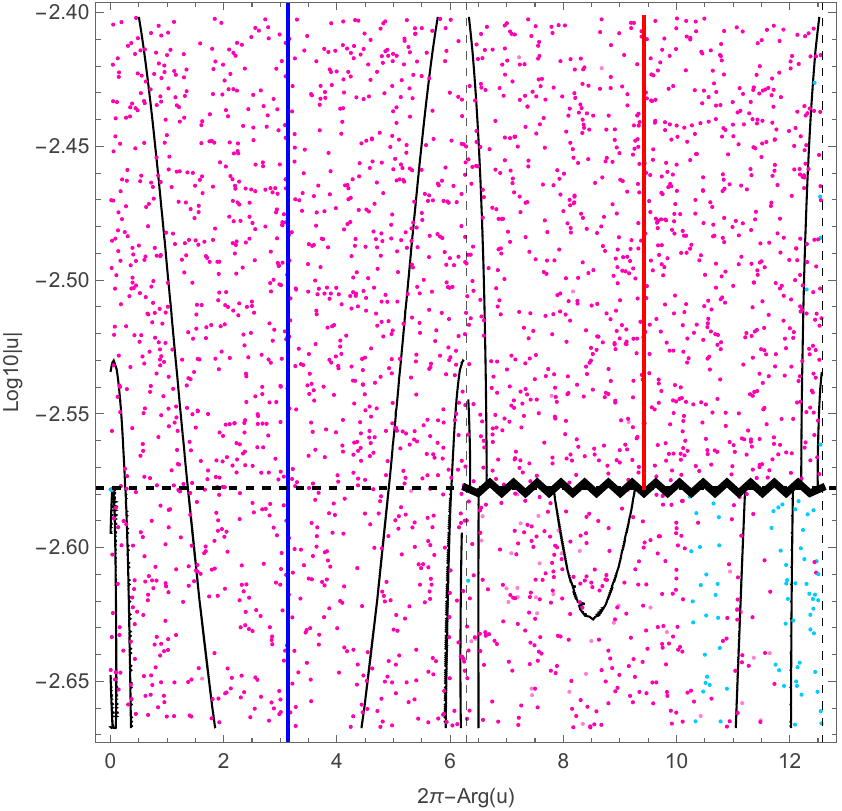}
    \hfill
    \includegraphics[width=0.48\textwidth]{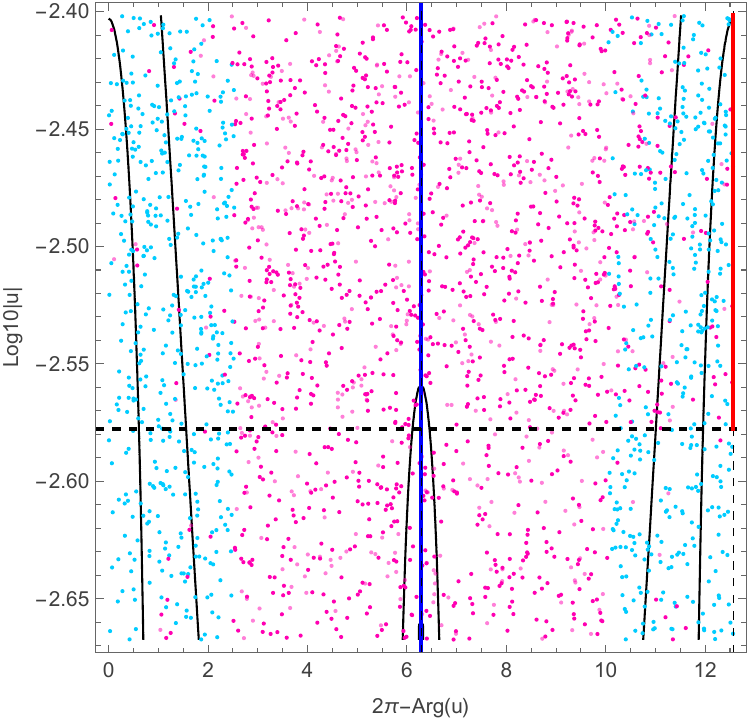}
    \caption{Intersection numbers for $\alpha=0.6$ and $L=20$ in the region $u_{\rm fv}<|u|<1.5\,u_{\rm top}$, starting from the labels $(-1,0)$ (left) and $(-1,1)$ (right) on the first sheet. Each point is a sampled $u$: blue $|n_\sigma|=1$, pink $n_\sigma=0$. Each region follows its own monodromy, so that on the second sheet the labels are $(-1,-2)$ (left) and $(-1,-1)$ (right) for $u_{\rm fv}<|u|<u_{\rm top}$, and $(0,-1)$ (left) and $(-1,-1)$ (right) for $|u|>u_{\rm top}$. Horizontal dashed line: $|u|=u_{\rm top}$; vertical dashed line: boundary between the two sheets. Blue lines: Euclidean loci of the bion ($u<0$, $2\pi-\arg u=\pi$, left) and the bounce ($u>u_{\rm fv}$, $2\pi-\arg u=2\pi$, right). Red lines: Lorentzian loci of $(0,-1)$ on $u<-u_{\rm top}$ ($2\pi-\arg u=3\pi$, left) and of $(-1,-1)$ on $u>u_{\rm top}$ ($2\pi-\arg u=4\pi$, right). Zigzag line (left): branch cut along $|u|=u_{\rm top}$. Black curves: constant $|\beta|=15,20,25,30,38$ (from top to bottom).}
    \label{fig:apx-A6R23L20}
\end{figure}

\begin{figure}[htbp]
    \centering
    \includegraphics[width=0.48\textwidth]{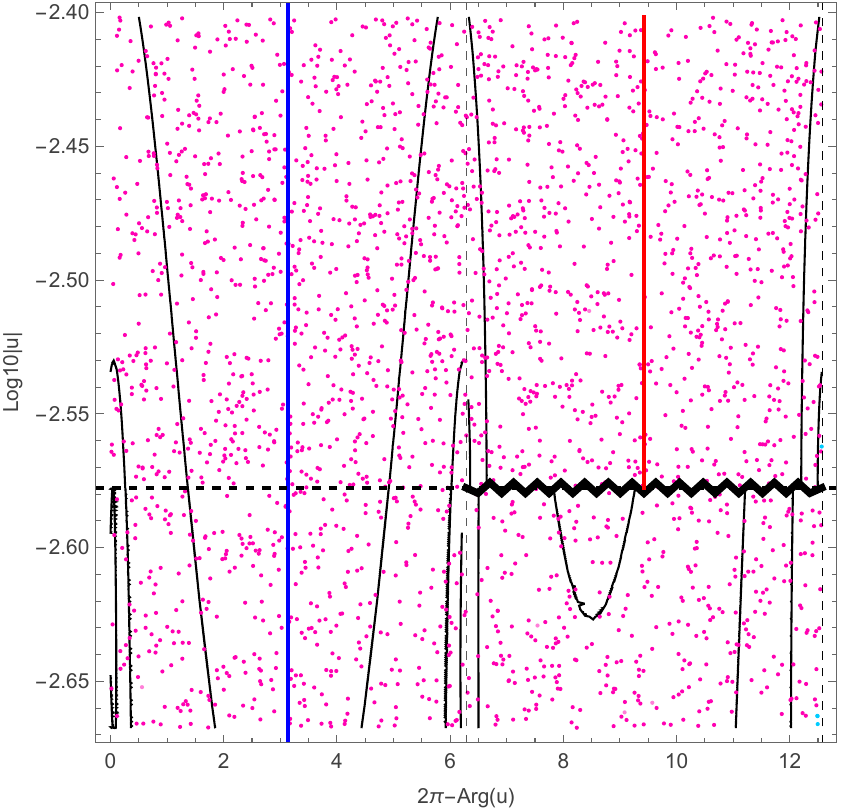}
    \hfill
    \includegraphics[width=0.48\textwidth]{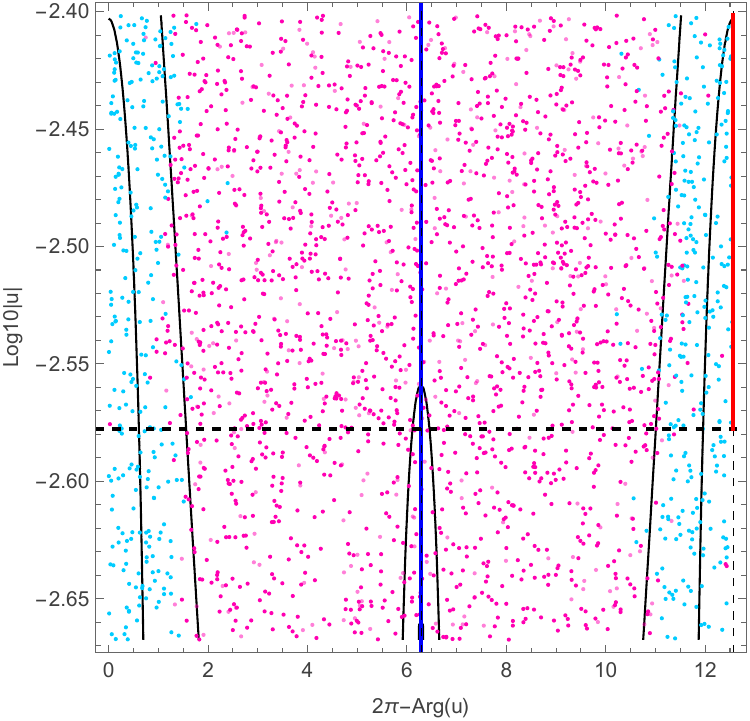}
    \caption{Intersection numbers for $\alpha=0.6$ and $L=25$ in the region $u_{\rm fv}<|u|<1.5\,u_{\rm top}$, starting from the labels $(-1,0)$ (left) and $(-1,1)$ (right) on the first sheet. Each point is a sampled $u$: blue $|n_\sigma|=1$, pink $n_\sigma=0$. Each region follows its own monodromy, so that on the second sheet the labels are $(-1,-2)$ (left) and $(-1,-1)$ (right) for $u_{\rm fv}<|u|<u_{\rm top}$, and $(0,-1)$ (left) and $(-1,-1)$ (right) for $|u|>u_{\rm top}$. Horizontal dashed line: $|u|=u_{\rm top}$; vertical dashed line: boundary between the two sheets. Blue lines: Euclidean loci of the bion ($u<0$, $2\pi-\arg u=\pi$, left) and the bounce ($u>u_{\rm fv}$, $2\pi-\arg u=2\pi$, right). Red lines: Lorentzian loci of $(0,-1)$ on $u<-u_{\rm top}$ ($2\pi-\arg u=3\pi$, left) and of $(-1,-1)$ on $u>u_{\rm top}$ ($2\pi-\arg u=4\pi$, right). Zigzag line (left): branch cut along $|u|=u_{\rm top}$. Black curves: constant $|\beta|=15,20,25,30,38$ (from top to bottom).}
    \label{fig:apx-A6R23L25}
\end{figure}

\begin{figure}[htbp]
    \centering
    \includegraphics[width=0.48\textwidth]{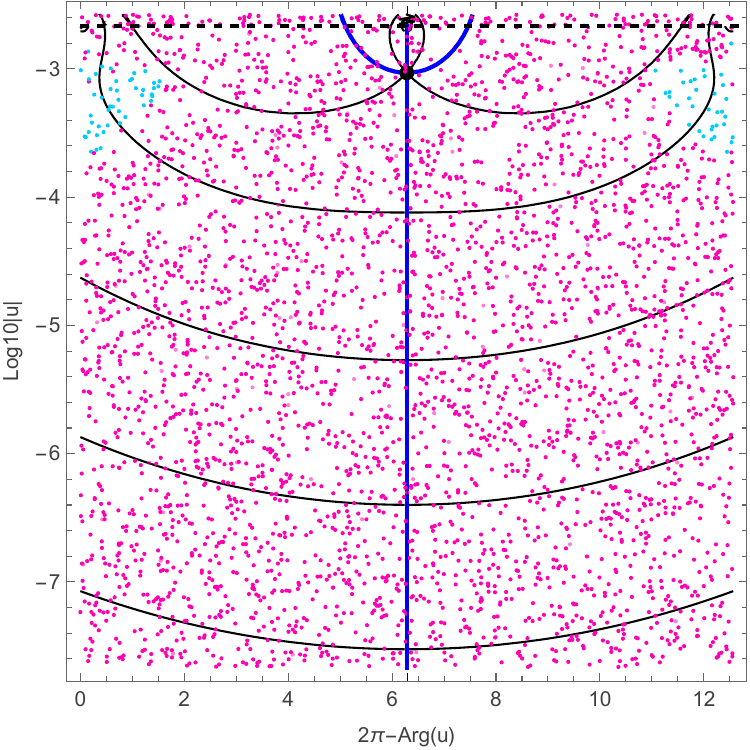}
    \caption{Intersection numbers for $\alpha=0.6$ and $L=20$, with the label $(-2,1)$ on the first sheet and $(-2,-1)$ on the second sheet in $|u|<u_{\rm fv}$. Each point is a sampled $u$: blue $|n_\sigma|=1$, pink $n_\sigma=0$. Vertical dashed line: boundary between the two sheets; horizontal dashed line: $|u|=u_{\rm fv}$. In $u_{\rm fv}<|u|<u_{\rm top}$, the sheets are labelled as in $|u|<u_{\rm fv}$, so that the zigzag lines are branch cuts. Blue lines: Euclidean loci. For $\beta<2T_E^{\rm crit}$, they are the two curves with complex-conjugate energies, of $(-2,1)$ (left) and $(-2,-1)$ (right), which meet at the black dot, where $\beta=2T_E^{\rm crit}$. For $\beta>2T_E^{\rm crit}$, the energies are real and lie on the vertical line $2\pi-\arg u=2\pi$, below and above the dot, up to $|u|=u_{\rm fv}$. Black curves: constant $|\beta|= 2T_E^{\rm crit}\approx38.12$ (through the dot), $45$, $55$, $65$, $75$ (from top to bottom).}
    \label{fig:apx-A6bcbR12L20}
\end{figure}

\begin{figure}[htbp]
    \centering
    \includegraphics[width=0.48\textwidth]{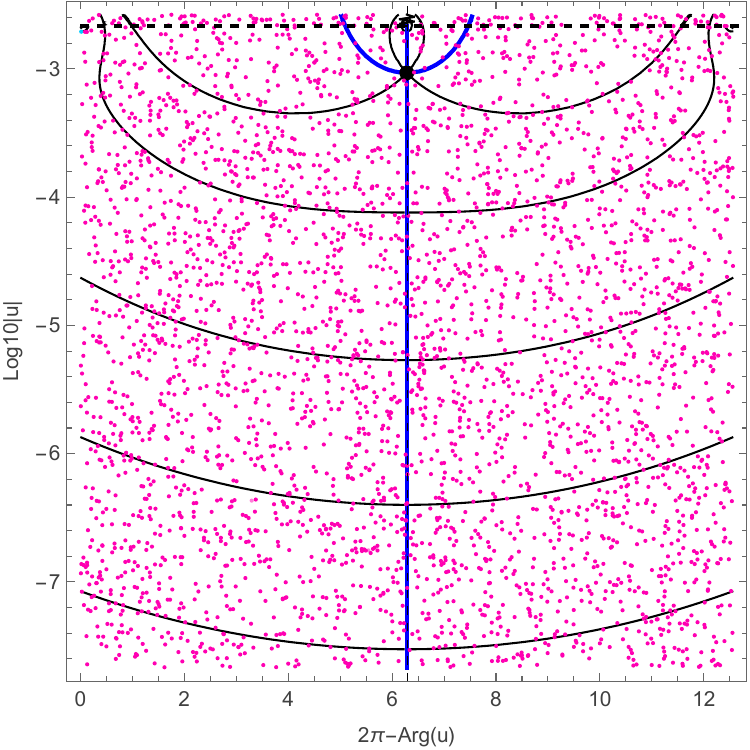}
    \caption{Intersection numbers for $\alpha=0.6$ and $L=25$, with the label $(-2,1)$ on the first sheet and $(-2,-1)$ on the second sheet in $|u|<u_{\rm fv}$. Each point is a sampled $u$: blue $|n_\sigma|=1$, pink $n_\sigma=0$. Vertical dashed line: boundary between the two sheets; horizontal dashed line: $|u|=u_{\rm fv}$. In $u_{\rm fv}<|u|<u_{\rm top}$, the sheets are labelled as in $|u|<u_{\rm fv}$, so that the zigzag lines are branch cuts. Blue lines: Euclidean loci. For $\beta<2T_E^{\rm crit}$, they are the two curves with complex-conjugate energies, of $(-2,1)$ (left) and $(-2,-1)$ (right), which meet at the black dot, where $\beta=2T_E^{\rm crit}$. For $\beta>2T_E^{\rm crit}$, the energies are real and lie on the vertical line $2\pi-\arg u=2\pi$, below and above the dot, up to $|u|=u_{\rm fv}$. Black curves: constant $|\beta|= 2T_E^{\rm crit}\approx38.12$ (through the dot), $45$, $55$, $65$, $75$ (from top to bottom).}
    \label{fig:apx-A6bcbR12L25}
\end{figure}

\begin{figure}[htbp]
    \centering
    \includegraphics[width=0.48\textwidth]{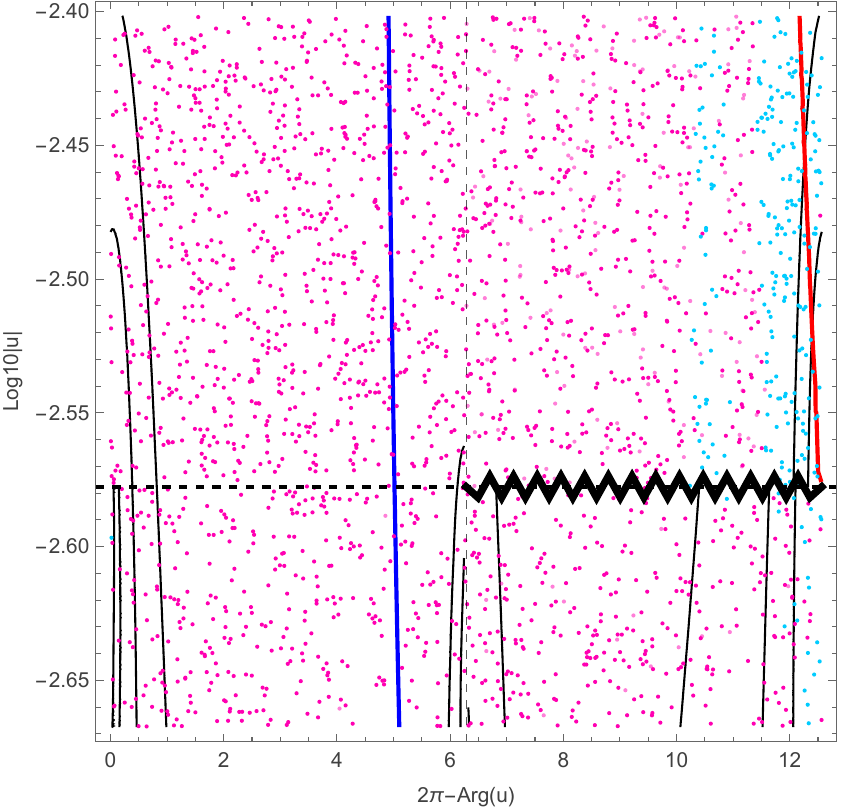}
    \hfill
    \includegraphics[width=0.48\textwidth]{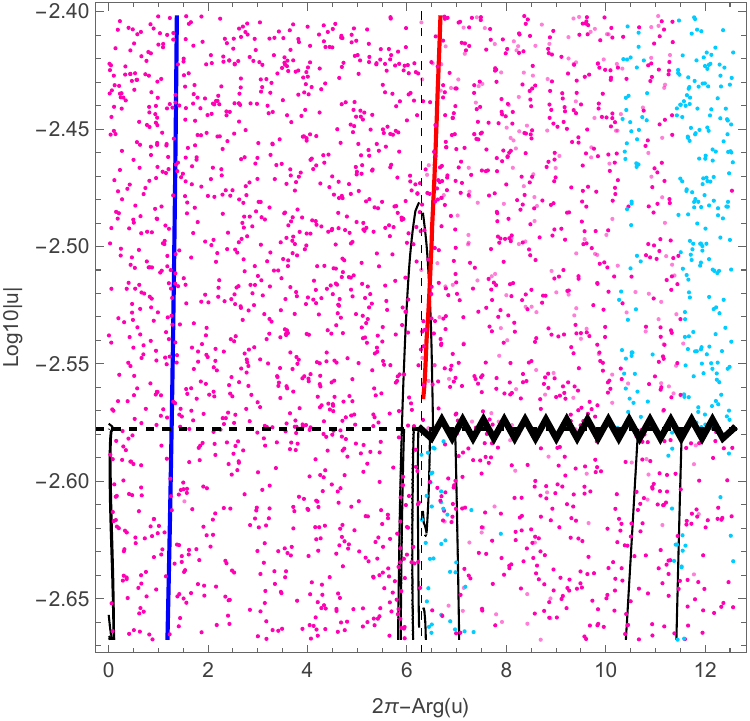}
    \caption{Intersection numbers for $\alpha=0.6$ and $L=20$ in the region $u_{\rm fv}<|u|<1.5\,u_{\rm top}$, starting from the labels $(-2,1)$ (left) and $(-2,-1)$ (right) on the first sheet. Each point is a sampled $u$: blue $|n_\sigma|=1$, pink $n_\sigma=0$. Each region follows its own monodromy, so that on the second sheet the labels are $(-2,-3)$ (left) and $(-2,-5)$ (right) for $u_{\rm fv}<|u|<u_{\rm top}$, and $(-1,-2)$ (left) and $(1,-2)$ (right) for $|u|>u_{\rm top}$. Horizontal dashed line: $|u|=u_{\rm top}$; vertical dashed line: boundary between the two sheets. Blue lines: Euclidean loci of $(-2,1)$ (left) and $(-2,-1)$ (right). Red lines: Lorentzian loci of $(-1,-2)$ (left) and $(1,-2)$ (right). Zigzag line: branch cut along $|u|=u_{\rm top}$. Black curves: constant $|\beta|= 2T_E^{\rm crit}\approx38.12$, $45$, $55$, $65$, $75$ (from top to bottom).}
    \label{fig:apx-A6bcbR23L20}
\end{figure}

\begin{figure}[htbp]
    \centering
    \includegraphics[width=0.48\textwidth]{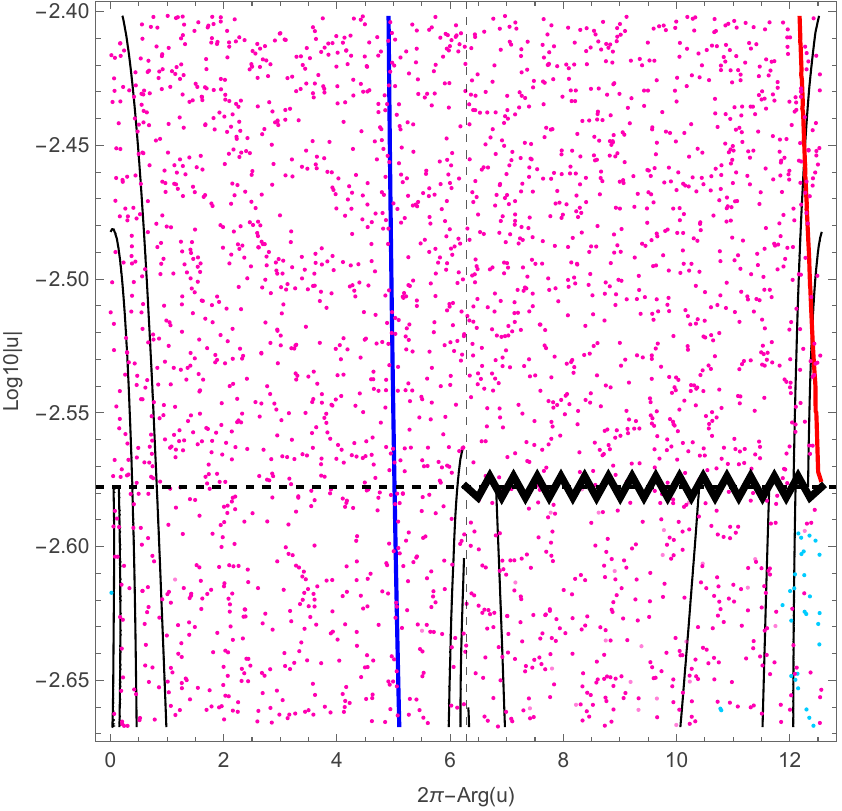}
    \hfill
    \includegraphics[width=0.48\textwidth]{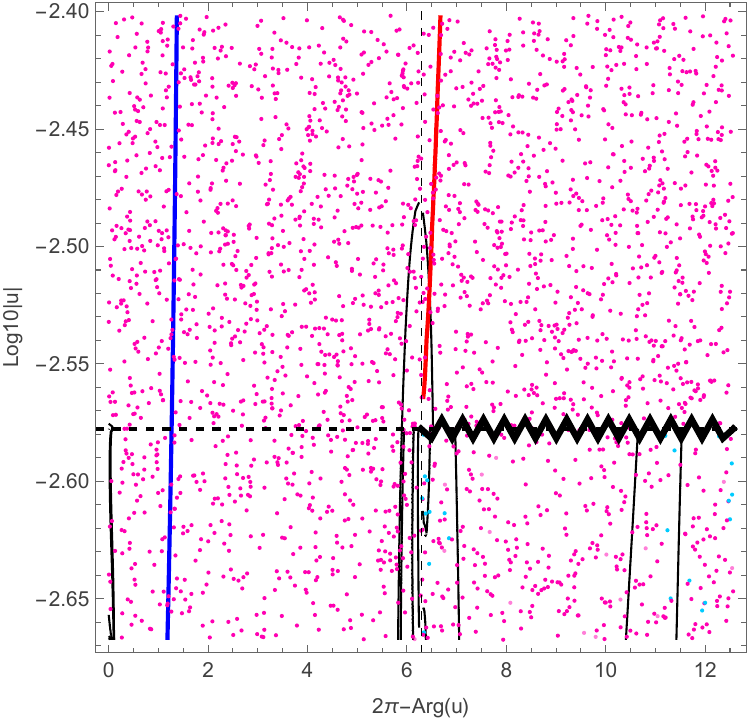}
    \caption{Intersection numbers for $\alpha=0.6$ and $L=25$ in the region $u_{\rm fv}<|u|<1.5\,u_{\rm top}$, starting from the labels $(-2,1)$ (left) and $(-2,-1)$ (right) on the first sheet. Each point is a sampled $u$: blue $|n_\sigma|=1$, pink $n_\sigma=0$. Each region follows its own monodromy, so that on the second sheet the labels are $(-2,-3)$ (left) and $(-2,-5)$ (right) for $u_{\rm fv}<|u|<u_{\rm top}$, and $(-1,-2)$ (left) and $(1,-2)$ (right) for $|u|>u_{\rm top}$. Horizontal dashed line: $|u|=u_{\rm top}$; vertical dashed line: boundary between the two sheets. Blue lines: Euclidean loci of $(-2,1)$ (left) and $(-2,-1)$ (right). Red lines: Lorentzian loci of $(-1,-2)$ (left) and $(1,-2)$ (right). Zigzag line: branch cut along $|u|=u_{\rm top}$. Black curves: constant $|\beta|= 2T_E^{\rm crit}\approx38.12$, $45$, $55$, $65$, $75$ (from top to bottom).}
    \label{fig:apx-A6bcbR23L25}
\end{figure}

\paragraph{$\alpha=0.6$.} Figures~\ref{fig:apx-A6R12L15}--\ref{fig:apx-A6bcbR23L25} show the same labels for $\alpha=0.6$, for which $T_E^{\rm crit}\approx19.06$ and $\beta_c=2\pi/\sqrt{|V''(z_{\rm top})|}\approx20.54$. In Figs.~\ref{fig:apx-A6R12L15}--\ref{fig:apx-A6R12L25}, the bion again has $n_\sigma=0$, consistent with Appendix~\ref{apx:real-complex}, and the two Stokes lines remain at approximately the same positions as $L$ increases. Compared to $\alpha=0.3$, both Stokes lines lie farther away from the Euclidean locus of the bion. The remaining figures lead to the same conclusions as for $\alpha=0.3$. As for $\alpha=0.3$ and $\alpha=0$, fewer blue points are found for other values of $L$ than for $L=20$, which again indicates a decreasing convergence of the multiple-shooting method rather than a change of the intersection numbers.

\clearpage

\bibliographystyle{unsrt}
\bibliography{bion}
\end{document}